\pdfoutput=1
\documentclass[11pt]{article}
\usepackage[margin=1in]{geometry}
\usepackage{microtype}

\usepackage{amsmath,amssymb,bm}
\usepackage{graphicx}
\usepackage{natbib}
\usepackage{url}
\usepackage{booktabs,multirow}
\usepackage{algorithm,algpseudocode}

\newtheorem{prop}{Proposition}

\newcommand{\one}[1]{\pmb{1}_{#1}}
\newcommand{\E}{\mathrm{E}}
\newcommand{\Var}{\mathrm{Var}}

\def\x{\bm{x}}
\def\uu{\bm{u}}
\def\y{\bm{y}}
\def\N{\mathrm{N}}
\def\G{\mathrm{G}}
\def\Bin{\mathrm{Bin}}
\def\Beta{\mathrm{Beta}}
\def\R{\mathbb{R}}

\begin{document}

\title{Coherent Bayesian two-sex mortality forecasts for annuities and retirement ages}
\author{Angelos Alexopoulos\\
    Department of Economics\\
    Athens University of Economics and Business\\
    \texttt{angelos@aueb.gr}}
\date{}
\maketitle

\bigskip
\begin{abstract}
We propose a Bayesian model for forecasting female and male mortality jointly, motivated by annuity pricing and pension policy. The logits of the death probabilities share a common level, modelled through an intrinsic Gaussian Markov random field on the age-year lattice, and differ by a mean-reverting gap with a damped trend. We obtain coherent forecasts using an efficient Markov chain Monte Carlo algorithm that exploits the sparse prior precision. Out-of-sample evaluations show that calibrated prediction intervals for life expectancies and annuity factors require positive dependence across ages. Our model generally forecasts death probabilities more accurately than standard methods, and at short to medium horizons it forecasts the sex gap and the transfer implied by unisex pricing better than, or as well as, competing coherent models. At long horizons, all coherent models understate uncertainty. We illustrate the model with annuity factors, unisex pricing and retirement ages for England and Wales.
\end{abstract}

\noindent%

\section{Introduction}
\label{sec:intro}

Forecasts of mortality rates are needed for long-term decisions by pension funds, life insurers and governments. The price of a life annuity, the reserves held against it and the cost of a public pension depend on how long the members of a cohort will live. The uncertainty of these quantities is as relevant to these decisions as their expected values \citep{blake2006living}. These decisions require forecasts by sex, and the difference between the life expectancies of women and men has been narrowing in most high-income populations for several decades \citep{glei2007narrowing}.

Two applications motivate the joint forecasting of female and male mortality. In the European Union insurers have been required to charge the same premium to women and men since December 2012, following the ruling of the \citet{testachats2011}. The cost of a unisex annuity and the transfer that it implies between the sexes therefore depend on the joint distribution of female and male mortality \citep{finkelstein2004adverse}. A growing number of countries also link the statutory retirement age to the life expectancy of the whole population \citep{whitehouse2007life,oecd2023pensions}. The retirement age implied by such a rule in twenty years is a non-linear function of the future death probabilities of both sexes. In both cases the object of interest is the joint predictive distribution of female and male mortality.

A common approach is to fit a stochastic mortality model, such as that of \citet{lee1992modeling}, to each sex separately. When the two fitted drifts differ, the forecasts of the two sexes move apart as the horizon increases, and they may even cross. \citet{li2005coherent} called forecasts that do not diverge in this way coherent, and they obtained them by adding sex-specific factors that revert to zero to a factor that is common to the two sexes. Related proposals include the product-ratio method of \citet{hyndman2013coherent}, the Bayesian two-population models of \citet{cairns2011bayesian}, the joint projection of female and male life expectancies of \citet{raftery2014joint} and the double-gap model of \citet{pascariu2018double}; \citet{enchev2017multi} and \citet{basellini2023thirty} review multi-population extensions of the Lee-Carter method. In most of these methods the difference between the sexes reverts to a constant level estimated from the training period. If the gap has narrowed during the training period, reversion to its historical level implies that it will widen again. In contrast, extrapolating a linear trend in the gap implies that men will eventually outlive women at some ages.

Bayesian methods for mortality, which deliver predictive distributions that take into account the uncertainty about the parameters, go back at least to \citet{dellaportas2001bayesian}, and include the Bayesian Lee-Carter models of \citet{czado2005bayesian}, the probabilistic projections of life expectancy of \citet{raftery2013bayesian} and the model ensemble of \citet{kontis2017future}. \citet{alexopoulos2019bayesian} modelled the logits of the death probabilities of a single population as a non-isotropic intrinsic Gaussian Markov random field (GMRF) on the lattice of ages and years, and found that the resulting forecasts compare well with those of standard stochastic mortality models. In this paper we extend that model to forecast female and male mortality jointly. We write the logits of the female and male death probabilities as $\ell-g/2$ and $\ell+g/2$, where $\ell$ is a common level and $g$ the gap between the sexes. The level has a free age profile, age-specific rates of improvement and a residual surface that follows the intrinsic GMRF of \citet{alexopoulos2019bayesian}. The gap has a smooth age profile, a smooth age-specific trend that is damped when it is extrapolated \citep{gardner1985forecasting}, and a residual surface that reverts to zero. Conditional on the model parameters, the forecasts of the two sexes are coherent: they share an unbounded component, while their difference has bounded mean and variance at every horizon.

We sample the latent field of the model, of dimension $2(\omega+1)T$ for $\omega+1$ ages and $T$ years, with the Gaussian invariant Metropolis adjusted Langevin algorithm (GI-MALA) of \citet{titsias2026gaussian}. The inverse of the exact negative Hessian of the log-target provides a preconditioner that uses the local curvature of the posterior. This choice was set aside by \citet{titsias2026gaussian} because, for a dense prior covariance matrix, its cost per iteration grows with the cube of the dimension. For a GMRF prior the negative Hessian is sparse, and the exact preconditioner requires a sparse Cholesky factorization whose cost grows linearly with the number of ages; our comparison shows that it is substantially more efficient than an isotropic preconditioner and than the sampler used by \citet{alexopoulos2019bayesian}.

We evaluate the forecasts with rolling origins for five populations of the \citet{hmd2026}, using proper scoring rules \citep{gneiting2007strictly}, probability integral transforms \citep{czado2009predictive} and tests of equal predictive accuracy \citep{diebold1995comparing}, against the models of \citet{lee1992modeling} and \citet{li2005coherent}, the product-ratio method, independent single-sex GMRF models, a two-sex model with the level of \citet{alexopoulos2019bayesian}, and, for life expectancy and its sex gap, the double-gap model of \citet{pascariu2018double}.

To assess the forecasts for their intended applications, we also score the aggregates on which pension and annuity decisions depend: life expectancies and annuity factors at age $65$ and, from the joint forecasts of the two sexes, the sex gap in life expectancy, the unisex annuity factor and the transfer between the sexes that unisex pricing implies. The uncertainty of these quantities depends on the dependence structure specified by each model. The age profile in our model allows the residual level to be smoothed across ages. This smoothing is needed for calibrated prediction intervals of the aggregates, even when it does not improve every age-specific forecast. The Li-Lee model, whose age-period factors move all ages together, performs similarly for annuity factors. Between the sexes, coherent models give intervals for the transfer several times narrower than independent forecasts. Up to five years ahead, our transfer intervals have interval scores $44\%$ to $86\%$ lower than those of the Li-Lee and product-ratio models, and with training windows of ten years the advantage over the product-ratio method lasts up to fifteen years. These advantages remain significant when the competing models start from the observed rates of the last year, except that the Li-Lee model then performs about as well as ours with training windows of twenty years. At longer horizons, all coherent models understate uncertainty because the sex gap narrowed faster than predicted. Two variants with stochastic trends, one specified before evaluation, do not remove this limitation.

Finally, we use the forecasts for England and Wales to obtain predictive distributions of life expectancies, annuity factors, the cost of unisex pricing and retirement ages linked to life expectancy. We compare these distributions with those of other coherent models and examine the effect of the COVID-19 pandemic on the forecasts.

Section \ref{sec:data} describes the data, Section \ref{sec:model} the model, Section \ref{sec:inference} the MCMC algorithm and Section \ref{sec:forecast} the forecasts and their coherence. Section \ref{sec:design} presents the forecast evaluation, Section \ref{sec:econ} the application to annuities and retirement ages, and Section \ref{sec:discussion} concludes. Derivations, details of the algorithms and further results are given in the supplementary material.

\section{Data}
\label{sec:data}

We use data from the \citet{hmd2026} on the numbers of deaths and the exposures to risk by sex, single year of age and calendar year. Our main population is England and Wales, analysed under the name UK-Wales by \citet{alexopoulos2019bayesian}. We also use New Zealand, the small population of that paper, and Denmark, the Netherlands and Italy, whose statutory pension ages are linked to life expectancy \citep{oecd2023pensions}. The forecast evaluation uses the years 1966--2019 of these populations, and the analysis of the pandemic years uses all the years available, which end in 2022 for England and Wales, 2021 for New Zealand, 2023 for Italy, 2024 for the Netherlands and 2025 for Denmark.

For sex $s\in\{F,M\}$, age $z=0,1,\ldots,\omega$ and year $t=1,\ldots,T$ we denote by $d^s_{zt}$ the number of deaths and by $N^s_{zt}$ the central exposure to risk. Following \citet{alexopoulos2019bayesian}, we use the initial exposed to risk $n^s_{zt}\approx N^s_{zt}+d^s_{zt}/2$, and we denote by $p^s_{zt}$ the probability that a person of sex $s$ who is aged $z$ at time $t$ dies within one year \citep{currie2016fitting}, by $x^s_{zt}=\log\{p^s_{zt}/(1-p^s_{zt})\}$ its logit and by $q^s_{zt}=d^s_{zt}/n^s_{zt}$ the empirical death probability. We use the ages $0$ to $\omega=89$ in the forecast evaluation, and the ages up to $99$, with a closure for older ages, in Section \ref{sec:econ}.

\begin{figure}[t]
\centering
\includegraphics[width=0.75\textwidth]{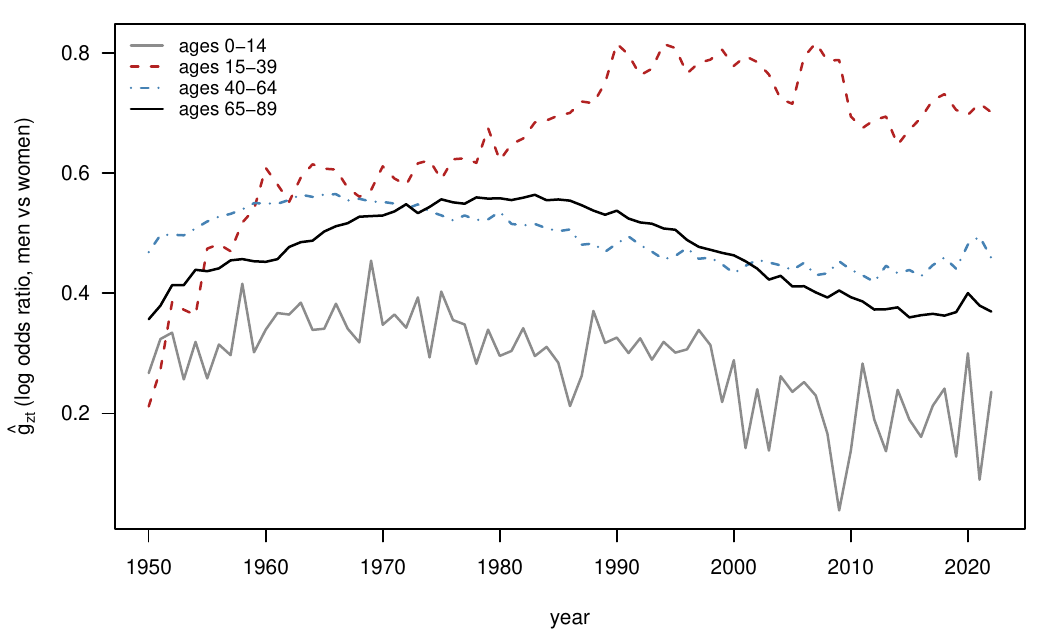}
\caption{Empirical gap between the logits of the male and female death probabilities, $\hat g_{zt}=\hat x^M_{zt}-\hat x^F_{zt}$, averaged within age groups, England and Wales, 1950--2022. Before the logit transformation, $0.5$ is added to the numbers of deaths and $1$ to the exposures.}
\label{fig:gap}
\end{figure}

Figure \ref{fig:gap} shows the empirical gap $\hat g_{zt}=\hat x^M_{zt}-\hat x^F_{zt}$ between the logits $\hat x^s_{zt}$ of the empirical death probabilities of men and women for England and Wales. The gap is positive in all age groups and in all years from 1950 to 2022, and it moves slowly and persistently, with long trends that eventually reverse. At ages 15--39 it rose from about $0.2$ in 1950 to about $0.8$ between 1990 and 2007 and has since fallen to about $0.7$, while at ages 65--89 it rose from $0.36$ in 1950 to about $0.56$ in the early 1980s and has since fallen to about $0.37$. These patterns motivate an age-specific trend for the gap, with damping when the trend is extrapolated and residual deviations that revert to zero. A common level represents period effects, such as epidemics and cold winters, that affect both sexes. Mortality in 2020 and 2021 was strongly affected by the COVID-19 pandemic \citep{schoeley2022life}, so the main evaluation uses target years up to 2019, and the pandemic years are considered in Section \ref{sec:covid}.

\section{A coherent two-sex model}
\label{sec:model}

\subsection{Likelihood, level and gap}
\label{sec:lik}
\label{sec:level}
\label{sec:gap}

Conditional on the death probabilities, we assume that the numbers of deaths are independent, with $d^s_{zt}\mid p^s_{zt}\sim\Bin(n^s_{zt},p^s_{zt})$, so that the likelihood is
\begin{equation}\label{eq:lik}
\pi(\bm{d}\mid\x)=\prod_{s\in\{F,M\}}\prod_{t=1}^{T}\prod_{z=0}^{\omega}\binom{n^s_{zt}}{d^s_{zt}}\left(p^s_{zt}\right)^{d^s_{zt}}\left(1-p^s_{zt}\right)^{n^s_{zt}-d^s_{zt}},
\end{equation}
where $\bm{d}$ is the vector of death counts for both sexes and $p^s_{zt}=\exp(x^s_{zt})/\{1+\exp(x^s_{zt})\}$. We decompose the logits of the two sexes as
\begin{equation}\label{eq:decomp}
x^F_{zt}=\ell_{zt}-\tfrac{1}{2}g_{zt},\qquad x^M_{zt}=\ell_{zt}+\tfrac{1}{2}g_{zt},
\end{equation}
so that $\ell_{zt}$ is the average of the two logits and $g_{zt}$ is the logarithm of the ratio of the odds of death of men and women. This is the analogue, for the odds of death, of the product-ratio method of \citet{hyndman2013coherent}, and it imposes no restriction on the logits. We arrange $\ell$ and $g$ on a lattice with $(\omega+1)\times T$ nodes, write $\bm{\ell}=(\bm{\ell}_0',\ldots,\bm{\ell}_\omega')'$ with $\bm{\ell}_z=(\ell_{z1},\ldots,\ell_{zT})'$, define $\bm{g}$ in the same way, and collect the latent states in $\x=(\bm{\ell}',\bm{g}')'$, of dimension $2m$ with $m=(\omega+1)T$. The logits of the two sexes are then $(\x^{F\prime},\x^{M\prime})'=\bm{J}\x$, where $\bm{J}$ has the blocks $\bm{I}_m$ and $-\frac{1}{2}\bm{I}_m$ in its first block row and $\bm{I}_m$ and $\frac{1}{2}\bm{I}_m$ in its second, and $\bm{I}_n$ is the identity matrix of order $n$.

For the common level we assume that
\begin{equation}\label{eq:level}
\ell_{zt}=\alpha_z+\beta_z(t-\bar t)+\eta_{zt},\qquad \bar t=(T+1)/2,
\end{equation}
where $\bm{\alpha}=(\alpha_0,\ldots,\alpha_\omega)'$ is an age profile that plays the role of the age parameters of the model of \citet{lee1992modeling}, $\beta_z$ is the annual rate of improvement at age $z$ and $\bm{\eta}$ is a residual surface. As in \citet{alexopoulos2019bayesian}, $\bm{\eta}$ follows an intrinsic GMRF with zero mean and precision matrix
\begin{equation}\label{eq:Ql}
\bm{Q}_\ell=\tau_\ell\left\{\rho_\ell\,\bm{R}_{\omega+1}\otimes\bm{I}_T+(2-\rho_\ell)\,\bm{I}_{\omega+1}\otimes\bm{R}_T\right\},
\end{equation}
where $\bm{R}_n$ is the structure matrix of a first-order random walk on $n$ nodes. The first term penalizes the differences between neighbouring ages and the second those between neighbouring years, so that $\rho_\ell\in(0,2)$ controls the relative strength of association across ages and years; the null space of $\bm{Q}_\ell$ is spanned by the vector of ones \citep{GMRFbook}.

The model of \citet{alexopoulos2019bayesian} used a common mean $bt$ at every age. The residual surface $\bm{\eta}$ therefore represented the entire age profile of mortality. Since the differences between neighbouring ages are then much larger than those between neighbouring years, and the two terms of \eqref{eq:Ql} share the precision $\tau_\ell$, the data favour values of $\rho_\ell$ near zero, for which the smoothing across ages is weak. For England and Wales, under a uniform prior, the posterior median of $\rho_\ell$ is $0.0024$ without $\bm{\alpha}$ and about $1.4$ with it (Section \ref{sec:posterior}). With $\bm{\alpha}$ included, the residual surface describes departures from smooth age-specific trends. The rates $\beta_z$ allow mortality to improve faster at some ages than at others \citep{bongaarts2005long,li2013extending}. We assign $\bm{\alpha}$ the prior $\N(\bm{0},10^4\bm{I}_{\omega+1})$ restricted to $\sum_z\alpha_z=0$, which separates $\bm{\alpha}$ from the null space of $\bm{Q}_\ell$, and to $\bm{\beta}=(\beta_0,\ldots,\beta_\omega)'$ the second-order random walk prior
\begin{equation}\label{eq:rw2}
\pi(\bm{\beta}\mid\kappa_\beta)\propto\kappa_\beta^{(\omega-1)/2}\exp\left(-\tfrac{1}{2}\kappa_\beta\,\bm{\beta}'\bm{S}_{\omega+1}\bm{\beta}\right),
\end{equation}
where $\bm{S}_{\omega+1}=\bm{D}_2'\bm{D}_2$ for the matrix $\bm{D}_2$ of second differences, combined with a vague prior on the constant and linear functions of age. We also consider a common drift, $\beta_z=b$ for all $z$, and in Section \ref{sec:s-clock} of the supplementary material two variants in which the trend of the level, or that of the gap introduced below, acts on a period index whose speed varies from year to year.

For the gap we assume that
\begin{equation}\label{eq:gap}
g_{zt}=\gamma_z+\delta_z(t-\bar t)+\xi_{zt},
\end{equation}
where $\bm{\gamma}$ is the age profile of the gap at the centre of the training period and $\bm{\delta}$ its annual rate of change, both with second-order random walk priors of the form \eqref{eq:rw2}, with precisions $\kappa_\gamma$ and $\kappa_\delta$. The residual surface $\bm{\xi}$ follows a GMRF with zero mean and precision matrix
\begin{equation}\label{eq:Qg}
\bm{Q}_g=\tau_g\left\{\rho_g\,\bm{R}_{\omega+1}\otimes\bm{I}_T+(2-\rho_g)\,\bm{I}_{\omega+1}\otimes(\bm{R}_T+\kappa_g\bm{I}_T)\right\},\qquad\kappa_g>0.
\end{equation}
The term $\kappa_g\bm{I}_T$ makes $\bm{Q}_g$ positive definite, so that $\bm{\xi}$ is a proper GMRF whose values are shrunk towards zero. In the time direction $\bm{R}_T+\kappa_g\bm{I}_T$ is, apart from its end terms, proportional to the precision matrix of a stationary first-order autoregression with coefficient
\begin{equation}\label{eq:ar}
r(\kappa_g)=1+\kappa_g/2-(\kappa_g+\kappa_g^2/4)^{1/2},
\end{equation}
so that $\kappa_g$ controls the speed at which $\bm{\xi}$ returns to zero.

The trend of the gap is linear within the training period. To forecast at horizon $h$ we replace $t-\bar t$ in \eqref{eq:gap} by
\begin{equation}\label{eq:damped}
D_h=(T-\bar t)+\sum_{j=1}^{h}\phi^j=(T-\bar t)+\frac{\phi(1-\phi^h)}{1-\phi},\qquad h=1,2,\ldots,
\end{equation}
where $\phi\in(0,1)$ is a damping parameter, as in the damped trend of \citet{gardner1985forecasting}. The trend of the gap continues after the end of the data, but its annual increments decline geometrically, and the forecast mean of the gap converges to the finite age profile $\gamma_z+\delta_z\{(T-\bar t)+\phi/(1-\phi)\}$. In the limiting case $\phi=1$ the sum in \eqref{eq:damped} equals $h$, and the trend continues linearly. Since $\phi$ affects only the forecasts, the data do not identify the damping parameter. The posterior distribution of $\phi$ equals its prior, which we treat as a forecasting assumption. We use $\phi\sim\Beta(18,2)$, whose mean is $0.9$; at this value the trend continues for the equivalent of $\phi/(1-\phi)=9$ further years. Under the prior, $\phi/(1-\phi)$ has median $10.5$ and mean $18$, and its variance is infinite. Proposition \ref{prop:coherent} below holds for every $\phi<1$, so every predictive draw of the gap converges. After integrating over this prior, however, the predictive variance of the gap increases without bound when $\delta_z\neq0$, although only as $\log h$. A bound that holds after integration requires $b_\phi>2$ in a $\Beta(a_\phi,b_\phi)$ prior (Section \ref{sec:s-model} of the supplementary material). Over the horizons used here the difference is small: with the prior $\Beta(27,3)$, which has the same mean, the predictive standard deviation of the gap in $e_{65}$ thirty years ahead is about $3\%$ smaller in two refits of the evaluation (Section \ref{sec:s-model}). In the forecast evaluation we also choose $\phi$ in real time (Section \ref{sec:design}).

\subsection{Prior distributions and posterior}
\label{sec:priors}

For $\tau_\ell$ and $\tau_g$ we use $\G(10^{-3},10^{-3})$ priors, for $\rho_\ell$ and $\rho_g$ uniform priors on $(0,2)$, for $\kappa_g$ the prior $\log\kappa_g\sim\N(\log 0.01,1.5^2)$, whose median corresponds to $r(\kappa_g)\approx0.9$, and for the smoothing precisions $\G(1,b_\kappa)$ priors, with $b_\kappa=10^{-5}$ for $\kappa_\beta$ and $\kappa_\delta$ and $b_\kappa=10^{-3}$ for $\kappa_\gamma$. Section \ref{sec:s-model} explains why we do not use the prior of \citet{alexopoulos2019bayesian} for $\rho_\ell$ and $\rho_g$, and relates our model to other coherent models. Let $\theta$ denote all the parameters. Given $\theta$, the latent vector $\x$ has a Gaussian prior with mean $\bm{\mu}_\theta=(\bm{\mu}_\ell',\bm{\mu}_g')'$, where $\mu_{\ell,zt}=\alpha_z+\beta_z(t-\bar t)$ and $\mu_{g,zt}=\gamma_z+\delta_z(t-\bar t)$, and precision matrix $\bm{Q}=\mathrm{diag}(\bm{Q}_\ell,\bm{Q}_g)$, and the posterior density is
\begin{equation}\label{eq:post}
\pi(\x,\theta\mid\bm{d})\propto\pi(\theta)\,\pi(\x\mid\theta)\,\pi(\bm{d}\mid\x).
\end{equation}
Although $\bm{\ell}$ and $\bm{g}$ are independent a priori given $\theta$, the logits of the two sexes are not, since they share the level; a year in which the level is high raises the death probabilities of both sexes, and the strength of this dependence is learned from the relative sizes of the two fields.

\section{Bayesian inference}
\label{sec:inference}

\subsection{The MCMC algorithm}
\label{sec:mcmc}

We sample from \eqref{eq:post} with a Metropolis-within-Gibbs algorithm that updates $\x$ jointly by the GI-MALA step of Section \ref{sec:gimala} and the elements of $\theta$ either directly or by Metropolis-Hastings (MH) steps. These updates are computationally efficient because the same orthogonal transformation diagonalizes both precision matrices. If $\bm{V}_n$ is the orthonormal basis of the discrete cosine transform of type II and $\lambda^{(n)}_k=2\{1-\cos(\pi k/n)\}$, $k=0,\ldots,n-1$, are the eigenvalues of $\bm{R}_n$ \citep{strang1999discrete}, then \eqref{eq:Ql} and \eqref{eq:Qg} are diagonalized by $\bm{V}_{\omega+1}\otimes\bm{V}_T$, with eigenvalues
\begin{equation}\label{eq:eig}
\tau_\ell\left\{\rho_\ell\lambda^{(\omega+1)}_i+(2-\rho_\ell)\lambda^{(T)}_j\right\}\quad\text{and}\quad\tau_g\left\{\rho_g\lambda^{(\omega+1)}_i+(2-\rho_g)(\lambda^{(T)}_j+\kappa_g)\right\},
\end{equation}
so that log-determinants and quadratic forms are available in $O(m)$ operations for any value of the parameters. The profiles and trends $\bm{\alpha}$, $\bm{\beta}$, $\bm{\gamma}$ and $\bm{\delta}$ have Gaussian full conditional distributions, the precisions $\tau_\ell$, $\kappa_\beta$, $\kappa_\gamma$ and $\kappa_\delta$ gamma ones, and $\rho_\ell$ is updated by a random walk MH step on $\log\{\rho_\ell/(2-\rho_\ell)\}$; $\phi$ is drawn from its prior.

We use additional moves to improve mixing. The parameters $\tau_g$, $\rho_g$ and $\kappa_g$ are strongly dependent on each other and on $\bm{\xi}$, and we update them with two moves that interweave a centred and a non-centred parameterization \citep{yu2011center}: a centred move in which $\tau_g$ is integrated out, and a non-centred move in which the standardized residual $\bm{Q}_g^{1/2}\bm{\xi}$ is held fixed while the parameters are proposed jointly. A non-centred move of the same kind follows the updates of $\tau_\ell$ and $\rho_\ell$. Finally, the precision matrix of the full conditional distribution of $\bm{\alpha}$ contains no contribution from smoothing across years. As a result, $\alpha_z$ and the average over time of $\ell_{z1},\ldots,\ell_{zT}$ are weakly identified at ages with few deaths. We therefore use a translation move that shifts them together and leaves the prior density of $\bm{\eta}$ unchanged. The random walk proposals adapt during the burn-in period \citep{haario2001adaptive}. These moves add about $30\%$ to the cost of an iteration. In the fit with the slowest convergence that we encountered, for the Netherlands with training years 1970--1989, they reduced the largest split $\hat R$ statistic \citep{gelman2013bayesian} over the parameters from $1.94$ to $1.04$. The full conditional distributions and the moves are described in Section \ref{sec:s-fc} of the supplementary material.

\subsection{Gaussian invariant MALA for the latent field}
\label{sec:gimala}

The full conditional distribution $\pi(\x\mid\theta,\bm{d})\propto\pi(\bm{d}\mid\x)\,\pi(\x\mid\theta)$ of the latent states is $2m$-dimensional and non-Gaussian, and the gradient of its logarithm is $\bm{J}'(\bm{d}-\bm{n}\circ\bm{p})-\bm{Q}(\x-\bm{\mu}_\theta)$, where $\bm{n}$ and $\bm{p}$ are the vectors of exposures and death probabilities and $\circ$ is the elementwise product. Following \citet{titsias2026gaussian}, given the current state $\x$ we propose
\begin{equation}\label{eq:gimala}
\y\sim\N\left(\x+\gamma\bm{A}_{\x}\nabla\log\pi(\x\mid\theta,\bm{d}),\,(2\gamma-\gamma^2)\bm{A}_{\x}\right),\qquad 0<\gamma<2,
\end{equation}
where $\bm{A}_{\x}$ is a symmetric positive definite preconditioning matrix, and accept $\y$ with the usual MH probability. We keep the notation $\gamma$ of \citet{titsias2026gaussian} for the step size, which should not be confused with the age profile $\gamma_z$ of the gap. The factor $2\gamma-\gamma^2$, which replaces $2\gamma$ in MALA \citep{roberts1996exponential}, makes the proposal reversible with respect to a Gaussian target with covariance matrix $\bm{A}_{\x}$, so that every proposal is accepted for such a target. For the large exposures of national populations, the target is close to Gaussian. The sampler can therefore take large steps.

We use the inverse of the exact negative Hessian,
\begin{equation}\label{eq:hessian}
\bm{A}_{\x}^{-1}=\bm{Q}+\bm{J}'\bm{W}_{\x}\bm{J},\qquad\bm{W}_{\x}=\mathrm{diag}\left\{n^s_{zt}p^s_{zt}(1-p^s_{zt})\right\},
\end{equation}
where $\bm{W}_{\x}$ contains the negative second derivatives of the binomial log-likelihood with respect to the logits. \citet[Section 4]{titsias2026gaussian} set this choice aside because, for a dense prior covariance matrix, each iteration then requires a factorization of cost $O(m^3)$. In our model the matrix \eqref{eq:hessian} is sparse, with at most six non-zero elements in each row; with the nodes ordered by age it is a band matrix with bandwidth $2T$, and its Cholesky factorization costs $O\{(\omega+1)T^3\}$ operations, linear in the number of ages \citep{rue2001fast,GMRFbook}. Two factorizations are needed in each iteration, at the current and at the proposed state, while the fill-reducing permutation is computed once. The isotropic preconditioner of \citet{titsias2026gaussian}, which replaces $\bm{W}_{\x}$ by a multiple of the identity, is diagonalized exactly by the cosine transform in our model (Section \ref{sec:s-alg}), but it cannot adapt to the curvature $n^s_{zt}p^s_{zt}(1-p^s_{zt})$ of the likelihood, which varies by about two orders of magnitude across ages. The step size is adapted during the burn-in period towards an acceptance rate of $0.8$, as recommended by \citet{titsias2026gaussian}. In a comparison for England and Wales (Section \ref{sec:s-comp}), the exact preconditioner was about $10$ times more efficient, in terms of the minimum effective sample size (ESS) per second over the latent states, than the isotropic one and about $30$ times more efficient than the sampler of \citet{alexopoulos2019bayesian}, and we use it throughout.

\subsection{Posterior inference for England and Wales}
\label{sec:posterior}

We fitted four versions of the model to the data of England and Wales for the years 1983--1992 ($T=10$, $\omega=89$), the training data of the illustration in \citet{alexopoulos2019bayesian}: a version without $\bm{\alpha}$ and with a constant gap ($\bm{\delta}=\bm{0}$); a version with $\bm{\alpha}$ and a constant gap; the full model; and a two-sex model without $\bm{\alpha}$, with a common drift and with the damped-trend gap, whose level we call the 2019-type level (Table \ref{tab:s-posterior}). Without $\bm{\alpha}$ the posterior median of $\rho_\ell$ is about $0.002$, so that $\bm{\eta}$ is smoothed almost only across years. With $\bm{\alpha}$ it is about $1.4$, and between $1.16$ and $1.52$ in the fits of the forecast evaluation to the $15$ ten-year windows from 1980--1989 to 1994--2003, which indicates that smoothing across ages is restored and remains stable over time. The trend of the gap is negative at the ages of about $55$ to $80$, where the gap narrowed, and positive at about $20$ to $45$ (Figure \ref{fig:s-profiles}). The fits to the years 2000--2019 confirm these findings (Table \ref{tab:s-posterior-recent}).

\section{Forecasting}
\label{sec:forecast}

\subsection{Posterior predictive distributions}
\label{sec:predictive}

Let $\x^*$ be the vector of the latent states of the years $T+1,\ldots,T+k$. As in \citet{alexopoulos2019bayesian}, we define its conditional distribution given $(\x,\theta)$ through the prior of the model on the extended lattice with $(\omega+1)\times(T+k)$ nodes. The future means are $\mu^*_{\ell,z,T+h}=\alpha_z+\beta_z(T+h-\bar t)$ and $\mu^*_{g,z,T+h}=\gamma_z+\delta_zD_h$, with $D_h$ given by \eqref{eq:damped}. If $\tilde{\bm{Q}}_\ell$ is the matrix \eqref{eq:Ql} with $T+k$ in place of $T$, partitioned into the blocks that correspond to the observed and to the future years, then
\begin{equation}\label{eq:condeta}
\bm{\eta}^*\mid\bm{\eta},\theta\sim\N\left(-\tilde{\bm{Q}}_{\ell,22}^{-1}\tilde{\bm{Q}}_{\ell,21}\bm{\eta},\,\tilde{\bm{Q}}_{\ell,22}^{-1}\right),
\end{equation}
and the same expression with $\tilde{\bm{Q}}_g$ gives the distribution of $\bm{\xi}^*$. Since both precision matrices link only neighbouring years, the forecasts depend on the past only through the last year of the data, and after the cosine transforms a draw requires $\omega+1$ tridiagonal solves of order $k$. For each posterior sample we draw $\phi$ from its prior, or set it as in Section \ref{sec:design}, draw $\bm{\eta}^*$ and $\bm{\xi}^*$, and obtain the logits of the two sexes from \eqref{eq:decomp}. We compute each functional of the future death probabilities, such as a life expectancy or an annuity factor, for every predictive sample. The resulting values form a sample from its posterior predictive distribution (Section \ref{sec:s-forecast}).

The forecast length is $k=\min(20,2019-T_0)$ in the forecast evaluation, the number of target years before the pandemic, and $k=55$ in the application of Section \ref{sec:econ}. Since the prior on $T+k$ years is not the marginal distribution of the same prior on a longer lattice, the conditional distribution at a fixed horizon $h$ can depend on $k$ through the last year of the lattice. For the component of $\bm{\eta}$ that is constant across ages, which is a random walk in time, it does not. For the other components of $\bm{\eta}$ and for $\bm{\xi}$, the conditional variance and the weight of the last year of the data are larger when $h=k$, and the dependence decays geometrically with $k-h$. Our forecasts are therefore defined by a finite-lattice rule, as in \citet{alexopoulos2019bayesian}, rather than as the marginal distributions of a single process on an unbounded horizon. In two refits of the evaluation, replacing $k=20$ by $k=150$ changed the widths of the $95\%$ intervals of the aggregates of Section \ref{sec:design} by at most $5\%$ and their centres by at most $0.08$ predictive standard deviations (Section \ref{sec:s-forecast}).

\subsection{Coherence of the forecasts}
\label{sec:coherence}

The following proposition, proved in Section \ref{sec:s-proof}, establishes bounds on the conditional mean and variance of the forecast gap at all horizons.

\begin{prop}\label{prop:coherent}
Let $\kappa_g>0$, $\rho_g\in(0,2)$ and $\tau_g>0$. For every forecast length $k\geq1$, horizon $h\leq k$ and age $z$,
\begin{equation*}
\Var(\xi^*_{z,T+h}\mid\bm{\xi},\theta)\leq\frac{1}{\tau_g(2-\rho_g)\kappa_g}
\qquad\text{and}\qquad
\left\|\E(\bm{\xi}^*\mid\bm{\xi},\theta)\right\|\leq\frac{\|\bm{\xi}_{\cdot T}\|}{\kappa_g},
\end{equation*}
where $\bm{\xi}_{\cdot T}=(\xi_{0T},\ldots,\xi_{\omega T})'$ and $\|\cdot\|$ is the Euclidean norm. Consequently, conditional on $(\x,\theta)$, the forecast gap $g^*_{z,T+h}=x^{M*}_{z,T+h}-x^{F*}_{z,T+h}$ has mean and variance that are bounded uniformly in $h$, and its mean converges, as $h\to\infty$ and $k\to\infty$, to $\gamma_z+\delta_z\{(T-\bar t)+\phi/(1-\phi)\}$.
\end{prop}

The proposition is conditional on $\theta$, which includes $\phi$. Section \ref{sec:s-model} gives the corresponding bound after integrating over the posterior distribution of the other parameters and the prior of $\phi$, which requires $b_\phi>2$. By contrast, the conditional variance of $\eta^*_{z,T+h}$ increases with $h$, and the mean of $\ell^*_{z,T+h}$ follows the trend $\beta_z(T+h-\bar t)$: the two sexes share a component whose uncertainty grows with the horizon, while their difference remains bounded. Independent single-sex models behave differently. If each sex has its own level $\alpha^s_z+\beta^s_z(t-\bar t)+\eta^s_{zt}$, the forecast gap has mean $(\alpha^M_z-\alpha^F_z)+(\beta^M_z-\beta^F_z)(T+h-\bar t)$, which diverges unless the improvement rates are equal, and a variance that grows with $h$. Independent models also make the year-specific deviations of the two sexes uncorrelated, which, when these deviations are positively correlated, understates the variance of a population or unisex average, such as a unisex annuity factor, and overstates that of a difference, such as the sex gap in life expectancy. These are the quantities of Section \ref{sec:econ}.

\section{Forecast evaluation}
\label{sec:design}

\subsection{Design}
\label{sec:rolling}
\label{sec:scores}

For each of the five populations, each training window $W\in\{10,20\}$ and each forecast origin $T_0=1985,\ldots,2019-h$, we fit every model to the years $T_0-W+1,\ldots,T_0$ and forecast the death probabilities of both sexes for the years $T_0+h$, with $h\in\{1,5,10,15,20\}$, so that all target years precede the pandemic and there are $n_o(h)=35-h$ origins. For each two-sex model we run two chains of $10{,}000$ iterations, with a burn-in of $3{,}333$ iterations and thinning $13$, which gives about $M=1{,}000$ predictive samples; over the fits of the full model the median of the largest split $\hat R$ statistic over the parameters was $1.015$ and its maximum $1.09$. Since $\phi$ does not enter the likelihood, the predictive samples for any value of $\phi$ are obtained from the same fit, and we choose $\phi$ in real time: at each origin we select, from the grid $\{0.5,0.7,0.8,0.85,0.9,0.95,0.98,1\}$, the value with the largest total log score over the earlier forecasts whose target years had been observed, and at the first origin we draw $\phi$ from its prior. The value $\phi=1$ gives an undamped linear trend of the gap, and forecasts made with it are not covered by Proposition \ref{prop:coherent} unless $\bm{\delta}=\bm{0}$; we include it as the limiting case of a trend that continues. For the full model it was selected at $34\%$ of the origins with $W=10$ and at $24\%$ with $W=20$, most often for Denmark with $W=10$ and for England and Wales and New Zealand with $W=20$ (Section \ref{sec:s-eval}).

Let $d$ be an observed number of deaths, $n$ its exposure and $p^{(1)},\ldots,p^{(M)}$ predictive samples of its death probability. The log score $\mathrm{LS}=\log\{M^{-1}\sum_i\binom{n}{d}(p^{(i)})^d(1-p^{(i)})^{n-d}\}$ is strictly proper \citep{gneiting2007strictly}, and larger values are better. The continuous ranked probability score (CRPS) \citep{matheson1976scoring} and the interval score of the central $95\%$ prediction interval \citep{gneiting2007strictly,bracher2021evaluating} of the death probability are evaluated at the observed rate $q=d/n$, and smaller values are better. Calibration is assessed with the randomized probability integral transform (PIT) of the deaths \citep{czado2009predictive}, $u=F_d(d-1)+\upsilon\{F_d(d)-F_d(d-1)\}$, where $\upsilon\sim\mathrm{U}(0,1)$ and $F_d$ is the predictive distribution function of the deaths; the proportion of values of $u$ in $[0.1,0.9]$ is the coverage of the central $80\%$ predictive intervals of the deaths. Since the quantities of Section \ref{sec:econ} aggregate the death probabilities over ages, we also compute from each sample, from the ages $65$--$89$ of the target year, the period life expectancy $e_{65}$, with the closure of \eqref{eq:e} applied at age $89$, and the period version of the annuity factor \eqref{eq:annuity} at age $65$, with no payments beyond age $89$, and, from the joint samples of the two sexes, the gap $e^F_{65}-e^M_{65}$, the unisex factor with $w=0.4$ and the relative transfer of Section \ref{sec:annuity}, and we report the interval scores and the coverage of their $95\%$ prediction intervals. The observed values of these quantities are computed in the same way from the empirical probabilities $q$, and the same definitions are used for every model. These period measures assess the forecasts of the death probabilities that enter the cohort quantities of Section \ref{sec:econ}, but they do not directly validate cohort annuity factors, which depend on mortality up to $35$ years ahead and above age $89$. The age-specific measures are averaged over the ages $0$--$89$ and the origins, and pooled over the populations with equal weights. The aggregate measures are averaged over origins and pooled over populations with equal weights. We compare the mean CRPS, or the mean interval score of an aggregate, of two models with the test of \citet{diebold1995comparing}, with the correction of \citet{harvey1997testing} (Section \ref{sec:s-eval}); the test is not computed at $h=20$, where the $15$ origins are too few.

\subsection{Competing models}
\label{sec:benchmarks}

We compare the full two-sex model with the Lee-Carter (LC) model fitted to each sex with a binomial likelihood and the logit link \citep{currie2016fitting,villegas2018stmomo}, the coherent model of \citet{li2005coherent} (Li-Lee) on the logit scale, the product-ratio method of \citet{hyndman2013coherent}, and two single-sex GMRF models fitted to each sex, namely the model of \citet{alexopoulos2019bayesian} and the single-sex version of the level \eqref{eq:level}. The uncertainty about the parameters of the LC and Li-Lee models is taken into account with the semiparametric bootstrap of \citet{brouhns2005bootstrapping}, and, as in their standard implementations, the Li-Lee and product-ratio forecasts start from the fitted rates of the last year; for the aggregates we also report versions that start from the observed rates, with the jump-off correction of \citet{lee2001evaluating} (Section \ref{sec:s-eval}). The comparison with the single-sex version of our level isolates the effect of modelling the two sexes jointly. We also fit the two-sex model with the 2019-type level of Section \ref{sec:posterior}, without $\bm{\alpha}$ and with a common drift, combined with the damped gap. This is the two-sex analogue of the model of \citet{alexopoulos2019bayesian}. Its comparison with that model assesses the effect of imposing coherence while retaining the same specification for the level. Other variants of our model are reported in Section \ref{sec:s-results}. For $e_{65}$ and its sex gap we also fit the double-gap model of \citet{pascariu2018double}, which forecasts female life expectancy through its gap from the record across countries and male life expectancy through the sex gap, with the R package MortalityGaps \citep{pascariu2025mortalitygaps}, to $42$ national populations of the HMD, using either all the years from 1950 or the training window (Section \ref{sec:s-eval}).

\subsection{Results}
\label{sec:oos}

\begin{figure}[!htbp]
\centering
\includegraphics[width=0.8\textwidth]{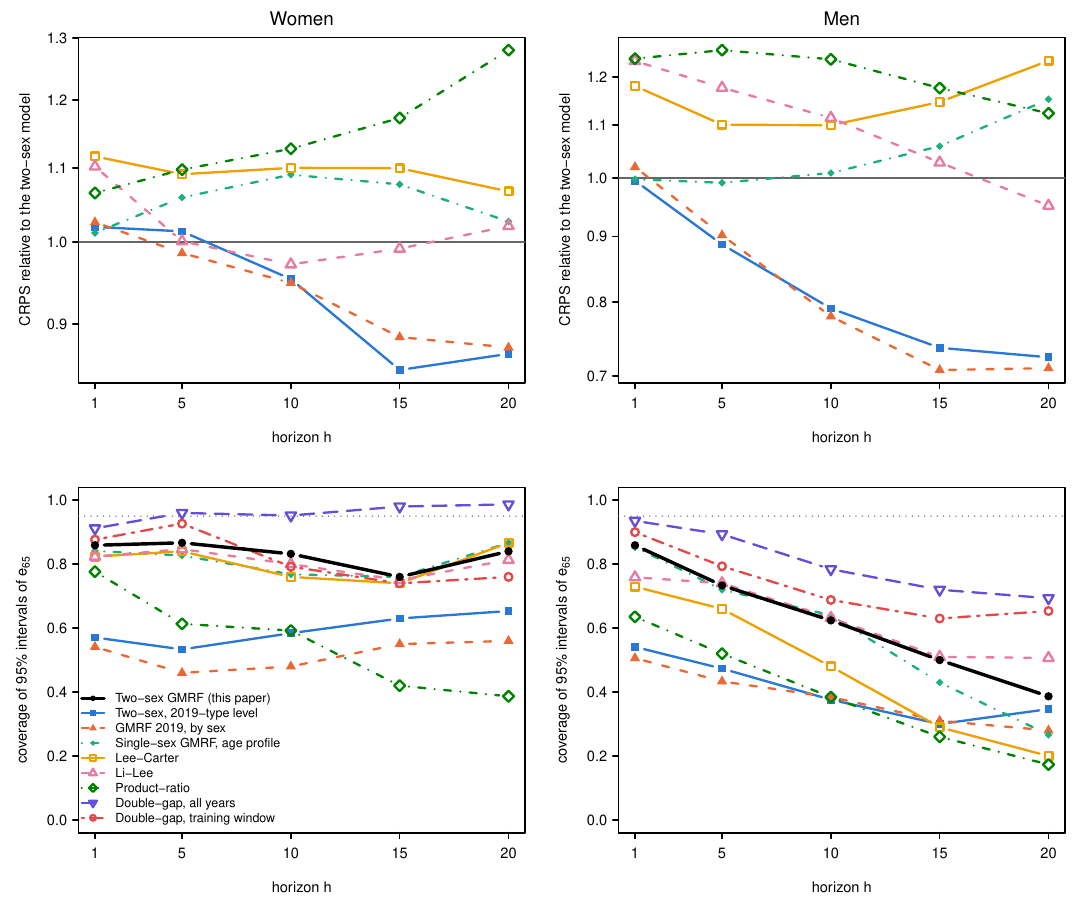}
\caption{Forecast evaluation, training windows of $20$ years, pooled over the five populations. Top: mean CRPS of each competing model relative to that of the two-sex model, by horizon (values above one favour the two-sex model; logarithmic scale). Bottom: empirical coverage of the $95\%$ prediction intervals of $e_{65}$, also for the double-gap model, which does not forecast the death probabilities; the dotted line is the nominal level.}
\label{fig:eval}
\end{figure}

Figure \ref{fig:eval} summarizes the results for $W=20$; the complete results, and the Diebold-Mariano statistics for $W=10$, are in Section \ref{sec:s-results}.

The two-sex model generally forecasts death probabilities more accurately than the standard methods, with most differences statistically significant: for $h\leq15$ its mean CRPS is lower than that of the LC model by $8\%$ to $15\%$ and than that of the product-ratio method by $6\%$ to $21\%$, and lower than that of the Li-Lee model by up to $19\%$ for men, while for women the two are about equally accurate after $h=1$. For women it is also more accurate than the single-sex version of its level, by $1\%$ to $8\%$, significantly up to $h=10$, which provides evidence of a gain from modelling the two sexes jointly; for men the two are about equally accurate. The results for $W=10$ are similar.

For men, the two-sex model with the 2019-type level forecasts the death probabilities more accurately from $h=5$ onwards, with a mean CRPS between $0.72$ and $0.89$ times that of our model, significantly with $W=20$ but not with $W=10$. It differs from the model of \citet{alexopoulos2019bayesian} fitted to each sex by at most $4\%$, which indicates no loss of accuracy from imposing coherence for this specification of the level.

The comparison of the aggregates gives a different ranking of the models. Among the models that forecast the death probabilities, the two-sex model has the lowest interval score for $e_{65}$ at every horizon for women and at three of the five horizons for men. The coverage of its $95\%$ intervals of $e_{65}$ is between $0.76$ and $0.87$ for women, and for men it falls from $0.86$ at $h=1$ to $0.39$ at $h=20$, against $0.46$ to $0.65$ for women and $0.28$ to $0.54$ for men under the two models with the 2019-type level (Figure \ref{fig:eval}).

The results for the annuity factor at age $65$ are similar (Section \ref{sec:s-joint}): at $h=10$ our intervals contain the observed value in $0.74$ of the cases for women and $0.55$ for men, against $0.42$ and $0.27$ under the two-sex model with the 2019-type level, and our interval scores are lower by $27\%$ to $54\%$ up to $h=15$ in both windows.

Without the age profile, the posterior distribution of $\rho_\ell$ concentrates near zero, so that the year-to-year innovations of the level are almost independent across ages and largely cancel in $e_{65}$ or in an annuity factor. The common drift, informed by all ages, is also estimated very precisely. Both features make the intervals of the aggregates too narrow.

The age-period factors of the Li-Lee model move all ages together. Its prediction intervals for the annuity factor are about as well calibrated as those of our model, with interval scores that differ significantly only for men at $h=1$, where ours are lower, and, when it starts from the observed rates, for women at $h=5$ with $W=20$, where its scores are lower; the intervals of the product-ratio method contain the annuity factor of men at $h=20$ in only $0.07$ of the cases.

Fitted to all the years from 1950, the double-gap model gives better calibrated intervals for $e_{65}$ at long horizons, with a coverage for men of $0.69$ at $h=20$ against $0.39$, although the differences in interval score are not significant. Its point forecasts show little improvement, with a mean error for men at $h=20$ of $-1.69$ years against $-1.88$, so that its advantage comes from wider intervals.

All models under-predicted mortality improvement between 1985 and 2019 at long horizons: at $h=20$ the PIT histograms of all models have a large peak in the lowest bin (Figure \ref{fig:s-pit}), and the $80\%$ intervals of the deaths of the two-sex model cover $0.60$ of the cells for women and $0.38$ for men, against $0.79$ and $0.76$ at $h=1$. Two variants in which the trend of the level or of the gap acts on a stochastic clock (Section \ref{sec:s-clock}), the second specified before it was evaluated, widen the long-horizon intervals somewhat, but neither they, nor the other variants of Table \ref{tab:s-variants}, nor drawing $\phi$ from its prior changes these conclusions.

Table \ref{tab:joint} compares the forecasts of the sex gap in life expectancy, $e^F_{65}-e^M_{65}$, and of the transfer. Started from the fitted rates of the last year, the Li-Lee and product-ratio models have a mean error of the gap at $h=1$ of $0.15$ to $0.19$ years, against $0.02$ with $W=10$ and $0.06$ with $W=20$ for our model, whose interval scores are lower than theirs by $58\%$ to $84\%$ up to $h=5$. Started from the observed rates, their errors at $h=1$ fall to $0.05$ and $0.13$ years, but our interval scores remain significantly lower at $h=1$, and with $W=10$ up to $h=10$; with $W=20$ the Li-Lee model is about as accurate beyond $h=1$.

\begin{table}[!htbp]
\caption{\label{tab:joint}Interval scores of the $95\%$ prediction intervals of the sex gap in $e_{65}$ and of the relative transfer implied by unisex pricing, pooled over the five populations. The first row of each panel gives the mean interval score of the two-sex model (years; percentage points). The other rows give the percentage by which this score is lower than that of the competing model named, $100(1-\mathrm{IS}_{\text{ours}}/\mathrm{IS}_{\text{competitor}})$: a positive value means that our model scores better, and a negative value that the competing model does. Jump-off: started from the observed rates of the last year. $^{**}$, $^{*}$: $p<0.01$, $p<0.05$ in the Diebold-Mariano test, not computed at $h=20$.}
\centering
\resizebox{\ifdim\width>\textwidth\textwidth\else\width\fi}{!}{\begin{tabular}{lcccccccccc}
\toprule
 & \multicolumn{5}{c}{$W=10$} & \multicolumn{5}{c}{$W=20$}\\
\cmidrule(lr){2-6}\cmidrule(lr){7-11}
Model \hfill $h=$ & $1$ & $5$ & $10$ & $15$ & $20$ & $1$ & $5$ & $10$ & $15$ & $20$\\
\midrule
\emph{Sex gap in $e_{65}$}: two-sex GMRF & 0.73 & 1.32 & 3.76 & 8.20 & 12.91 & 0.89 & 2.88 & 7.95 & 14.34 & 22.38\\
\quad \% lower than Li-Lee & $75^{**}$ & $84^{**}$ & $75^{**}$ & $61$ & $53$ & $73^{**}$ & $58^{*}$ & $37$ & $23$ & $6$\\
\quad \% lower than Li-Lee, jump-off & $33^{**}$ & $70^{**}$ & $65^{**}$ & $53$ & $47$ & $31^{**}$ & $18$ & $7$ & $0$ & $-11$\\
\quad \% lower than Product-ratio & $70^{**}$ & $83^{**}$ & $74^{**}$ & $63$ & $54$ & $65^{**}$ & $58^{**}$ & $39$ & $25$ & $7$\\
\quad \% lower than Product-ratio, jump-off & $67^{**}$ & $82^{**}$ & $74^{**}$ & $62$ & $53$ & $51^{**}$ & $48^{*}$ & $28$ & $15$ & $-1$\\
\quad \% lower than Lee-Carter, by sex & $32^{**}$ & $40^{**}$ & $-8$ & $-30$ & $-32$ & $13$ & $-30$ & $-83^{*}$ & $-60$ & $-36$\\
\midrule
\emph{Transfer}: two-sex GMRF & 0.85 & 2.91 & 10.99 & 23.39 & 36.47 & 1.40 & 8.13 & 23.07 & 42.41 & 60.76\\
\quad \% lower than Li-Lee & $86^{**}$ & $81^{**}$ & $65^{*}$ & $54$ & $48$ & $75^{**}$ & $44^{*}$ & $23$ & $9$ & $0$\\
\quad \% lower than Li-Lee, jump-off & $43^{**}$ & $64^{*}$ & $53$ & $46$ & $42$ & $7$ & $-7$ & $-6$ & $-10$ & $-14$\\
\quad \% lower than Product-ratio & $83^{**}$ & $84^{**}$ & $71^{**}$ & $63^{*}$ & $58$ & $76^{**}$ & $54^{**}$ & $36$ & $24$ & $15$\\
\quad \% lower than Product-ratio, jump-off & $81^{**}$ & $82^{**}$ & $70^{**}$ & $62^{*}$ & $57$ & $61^{**}$ & $42^{*}$ & $27$ & $17$ & $10$\\
\quad \% lower than Lee-Carter, by sex & $42^{**}$ & $7$ & $-111$ & $-126$ & $-100$ & $15$ & $-99^{*}$ & $-108^{*}$ & $-80$ & $-38$\\
\bottomrule
\end{tabular}
}
\end{table}

With $W=10$ and $h\leq5$, our model is also significantly more accurate than the two-sex model with the 2019-type level, the double-gap model fitted to all years and the LC model, with interval scores lower by $20\%$ to $48\%$, but not more accurate than the model of \citet{alexopoulos2019bayesian} by sex.

At $h\geq10$, the gap intervals of our model are too narrow, because the gap narrowed faster than any of the models predicted: their coverage at $h=20$ is $0.47$ with $W=10$ and $0.15$ with $W=20$, and the double-gap and independent models mostly score better there. Since no choice of $\phi$ removes the under-coverage, its cause appears to be the trend of the gap estimated from the window rather than its damping (Section \ref{sec:s-eval}, Tables \ref{tab:s-gap20} and \ref{tab:s-gap-err}).

We also evaluate the quantities computed from joint predictive samples (Table \ref{tab:s-joint20} and Section \ref{sec:s-joint}). For the unisex annuity factor, our model and the Li-Lee model, with or without the jump-off correction, are about equally accurate, and both are better than the product-ratio method, the 2019-type level and the independent LC forecasts.

For the transfer, the coherent models give intervals several times narrower than the independent forecasts, although their calibration differs: at $h=1$ our intervals contain the observed transfer in $0.90$ of the cases with $W=10$ and $0.77$ with $W=20$, against $0.41$ to $0.50$ for the Li-Lee and product-ratio models and $0.85$ and $0.84$ for the Li-Lee model started from the observed rates. Our interval scores are lower than those of the Li-Lee and product-ratio models at short horizons, except against the Li-Lee model with the jump-off correction and $W=20$ (Table \ref{tab:joint}). At $h=20$, the transfer intervals of all coherent models contain the observed value in at most $0.44$ of the cases with $W=10$ and $0.19$ with $W=20$, since all models over-predicted the gap, and the independent LC forecasts, whose wide intervals absorb this error, score better than ours from $h=5$ with $W=20$.

\section{Application to annuities and retirement ages}
\label{sec:econ}

\subsection{Life expectancies, annuity factors and retirement ages}
\label{sec:lifeexp}
\label{sec:annuity}
\label{sec:retirement}

The predictive distribution of any functional of the future death probabilities is obtained by computing it for each predictive sample. The period life expectancy at age $z$ in year $t$ is
\begin{equation}\label{eq:e}
e^s_{z,t}=\sum_{j=0}^{\omega'-z}{}_jp^s_{z,t}\left(1-\tfrac{1}{2}p^s_{z+j,t}\right)-\frac{{}_{\omega'-z+1}p^s_{z,t}}{\log(1-p^s_{\omega',t})},\qquad{}_jp^s_{z,t}=\prod_{i=0}^{j-1}(1-p^s_{z+i,t}),
\end{equation}
where deaths occur in the middle of each year of age, $\omega'=99$, and the last term assumes a constant force of mortality, $-\log(1-p^s_{\omega',t})$, beyond age $\omega'$. The cohort life expectancy $\tilde e^s_{z,t}$ and the cohort survival probability ${}_j\tilde p^s_{z,t}$ replace $p^s_{z+i,t}$ by $p^s_{z+i,t+i}$. The expected present value of an annuity-due of one unit per year, bought by a person of sex $s$ aged $65$ in year $t$, is
\begin{equation}\label{eq:annuity}
\ddot a^s_{65,t}=\sum_{j=0}^{\omega'-65}v^j\,{}_j\tilde p^s_{65,t},\qquad v=(1+i)^{-1},
\end{equation}
where the interest rate is $i=2\%$ and payments cease at ages $100$ and over. If a proportion $w$ of the annuitants are women, the unisex annuity factor is $\ddot a^U_{65,t}(w)=w\,\ddot a^F_{65,t}+(1-w)\,\ddot a^M_{65,t}$, and unisex pricing implies a relative transfer from men to women equal to $\{\ddot a^U_{65,t}(w)-\ddot a^M_{65,t}\}/\ddot a^M_{65,t}$ \citep{finkelstein2004adverse}. The predictive distribution of $\ddot a^U_{65,t}(w)$ depends on the correlation between $\ddot a^F_{65,t}$ and $\ddot a^M_{65,t}$, which is positive in our model, because the two sexes share the level, and zero when they are forecast independently.

We also consider two stylized rules that link the retirement age to the period life expectancy of the population, $e_{z,t}=f_ze^F_{z,t}+(1-f_z)e^M_{z,t}$, where $f_z$ is the female share of the exposure at age $z$ in the base year $t_0$ \citep{whitehouse2007life}. The first rule keeps the expected duration of retirement constant, so that the retirement age $R_t$ solves $e_{R_t,t}=e_{R_0,t_0}$ for a base age $R_0$. The second fixes the expected time in retirement at one third of adult life, counted from age $20$, as in the review of the state pension age in the United Kingdom by \citet{cridland2017independent}, so that $e_{R_t,t}=(R_t-20)/2$. In both cases $e_{z,t}$ is interpolated linearly between integer ages.

\subsection{Results for England and Wales}
\label{sec:econresults}

We use forecasts made at the end of 2019 from the years 2000--2019 ($T=20$) and the ages $0$--$99$, for the years 2020--2074, from four chains of the full model with the damping parameter drawn from its prior (Section \ref{sec:s-results}). For comparison, we fitted the single-sex version of the level to each sex and paired the samples of the two sexes independently, and we computed the same quantities from the Li-Lee, product-ratio and LC models fitted to the same data (Table \ref{tab:annuity}).

\begin{figure}[!htbp]
\centering
\includegraphics[width=0.8\textwidth]{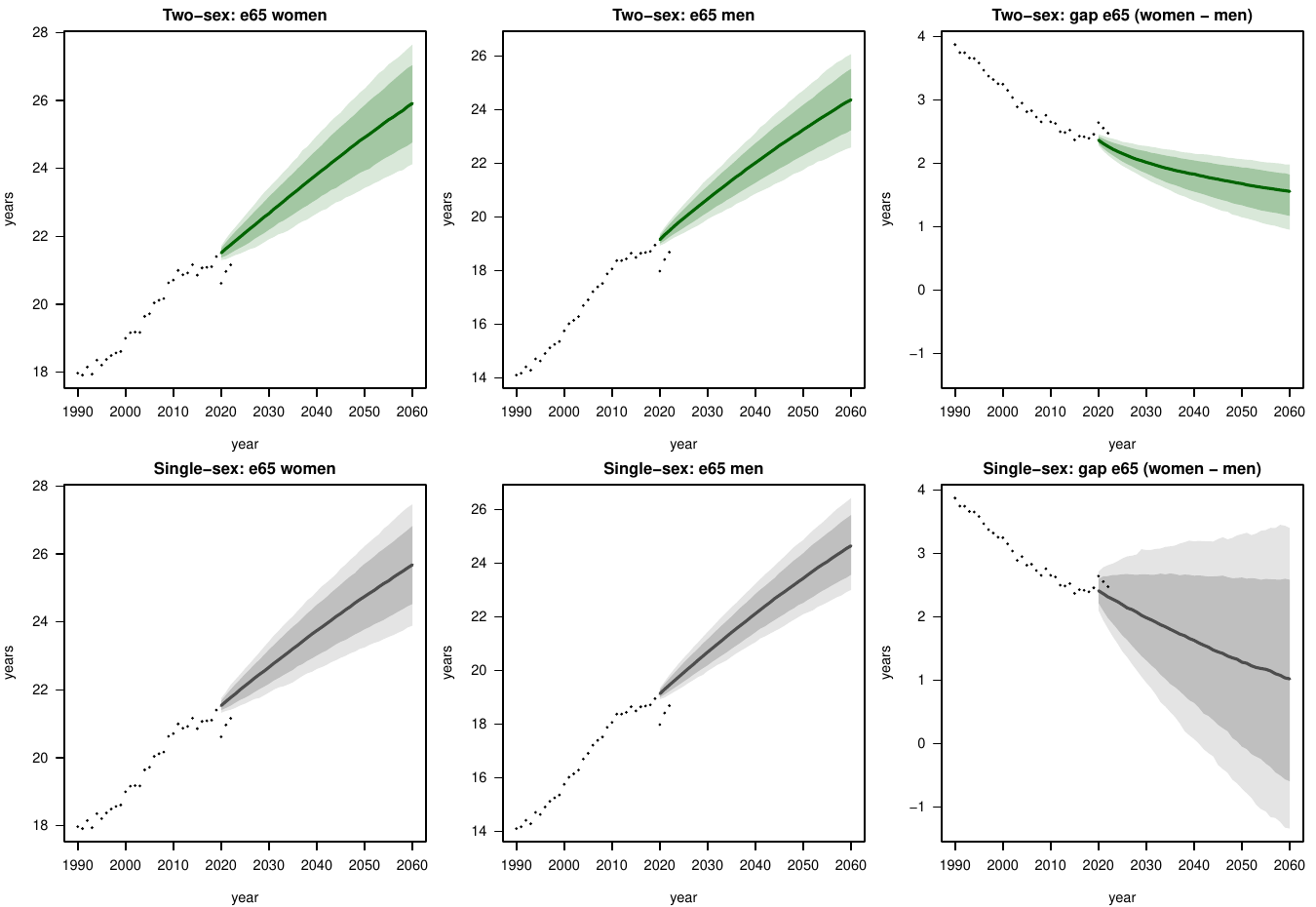}
\caption{Posterior predictive medians (lines) and $80\%$ and $95\%$ prediction intervals (shaded) of the period life expectancy at age $65$ of women and men and of the sex gap, for the two-sex model (top) and for independent single-sex models (bottom). England and Wales, forecasts made in 2019 from the years 2000--2019; the points are the observed values for 1990--2022, those after 2019 affected by the pandemic (Section \ref{sec:covid}).}
\label{fig:lifeexp}
\end{figure}

Figure \ref{fig:lifeexp} compares the joint and independent forecasts. The marginal predictive distributions of $e^F_{65,t}$ and $e^M_{65,t}$ are very similar under the two approaches, but the predictive distributions of the gap differ. In 2050 the median gap is $1.68$ years, with $95\%$ interval $(1.15,2.06)$, under the two-sex model, and $1.28$ years, with interval $(-0.71,3.30)$, under the single-sex models, which thus assign a non-negligible probability to men outliving women at age $65$. The Li-Lee and product-ratio models give a larger gap in 2050, $2.07$ and $2.19$ years, because their sex-specific components revert to the average difference of the training window, while our damped trend continues the recent narrowing for some years, in the direction suggested by the historical forecast errors of all the models. The cohort life expectancies show the same contrast between joint and independent forecasts, and the double-gap model gives intervals for the gap six to seven times wider than ours (Section \ref{sec:s-results}). Since our gap intervals were too narrow out of sample at long horizons (Section \ref{sec:oos}), these intervals understate the uncertainty about a change in the trend of the gap.

For the cohorts aged $65$ in 2020, with $w=0.4$, the predictive means of the annuity factors are almost the same under our model and the independent single-sex models (Table \ref{tab:s-annuity}), but under the two-sex model the predictive correlation between $\ddot a^F_{65,t}$ and $\ddot a^M_{65,t}$ is $0.95$, so that the $95\%$ interval of the unisex factor is wider, $(17.11,18.20)$ against $(17.29,18.09)$, and that of the relative transfer much narrower, $(2.7\%,3.6\%)$ against $(1.2\%,4.9\%)$. In this comparison, independent forecasts understate the aggregate longevity risk of a unisex annuity pool. The out-of-sample results for the unisex factor support this finding.

Narrow transfer intervals are a common feature of the coherent models: the Li-Lee and product-ratio models give correlations of $0.96$ and $0.98$ and transfer intervals $1.1$ and $0.6$ percentage points wide, against $0.9$ for our model and $3.9$ for the LC model by sex, although only the Li-Lee model also widens the unisex interval (Table \ref{tab:annuity}). The coherent models differ in the level of the transfer, with a mean of $3.2\%$ under our model against $3.7\%$ and $3.9\%$, as their forecasts of the gap differ; started from the observed rates of 2019, these two models give almost the same values (Section \ref{sec:s-results}). The same holds for the cohorts aged $65$ in 2040 and for other values of $i$ and $w$ (Section \ref{sec:s-results}). Since a cohort annuity factor depends on mortality up to $35$ years ahead, and all coherent models were too confident out of sample beyond five to ten years, these transfer intervals should be interpreted as conditional projections under the forecast trend of the gap. The historical evaluation does not support treating them as calibrated long-horizon intervals.

\begin{table}[!htbp]
\caption{\label{tab:annuity}England and Wales, forecasts made in 2019 from the years 2000--2019 under five models: predictive median and $95\%$ prediction interval of the sex gap in the period life expectancy at age $65$ in 2050; $95\%$ interval of the unisex annuity factor for the cohort aged $65$ in 2020, with $i=2\%$ and $w=0.4$; predictive mean and $95\%$ interval of the relative transfer implied by unisex pricing; predictive correlation of the female and male annuity factors; and predictive median and $95\%$ interval of the retirement age in 2060 under the rule of constant expected duration. The last two models forecast the two sexes independently.}
\centering
\resizebox{\textwidth}{!}{\begin{tabular}{lccccc}
\toprule
 & Gap in $e_{65}$, 2050 & $\ddot a^U_{65,2020}(0.4)$ & Transfer, 2020 (\%) & Corr$(\ddot a^F,\ddot a^M)$ & Retirement age, 2060\\
\midrule
Two-sex GMRF (this paper) & 1.68 (1.15, 2.06) & (17.11, 18.20) & 3.17 (2.70, 3.59) & 0.95 & 71.5 (69.6, 73.3)\\
Li-Lee & 2.07 (1.61, 2.47) & (17.01, 18.12) & 3.72 (3.17, 4.26) & 0.96 & 71.1 (69.7, 72.3)\\
Product-ratio & 2.19 (1.97, 2.44) & (17.13, 17.91) & 3.91 (3.62, 4.19) & 0.98 & 71.1 (70.0, 72.1)\\
Single-sex GMRF, independent & 1.28 (-0.71, 3.30) & (17.29, 18.09) & 3.02 (1.21, 4.91) & 0.03 & 71.5 (70.1, 72.8)\\
Lee-Carter by sex, independent & 1.24 (-0.66, 3.18) & (17.28, 18.08) & 3.06 (1.08, 4.94) & 0.03 & 71.5 (70.3, 72.5)\\
\bottomrule
\end{tabular}
}
\end{table}

\begin{figure}[!htbp]
\centering
\includegraphics[width=0.75\textwidth]{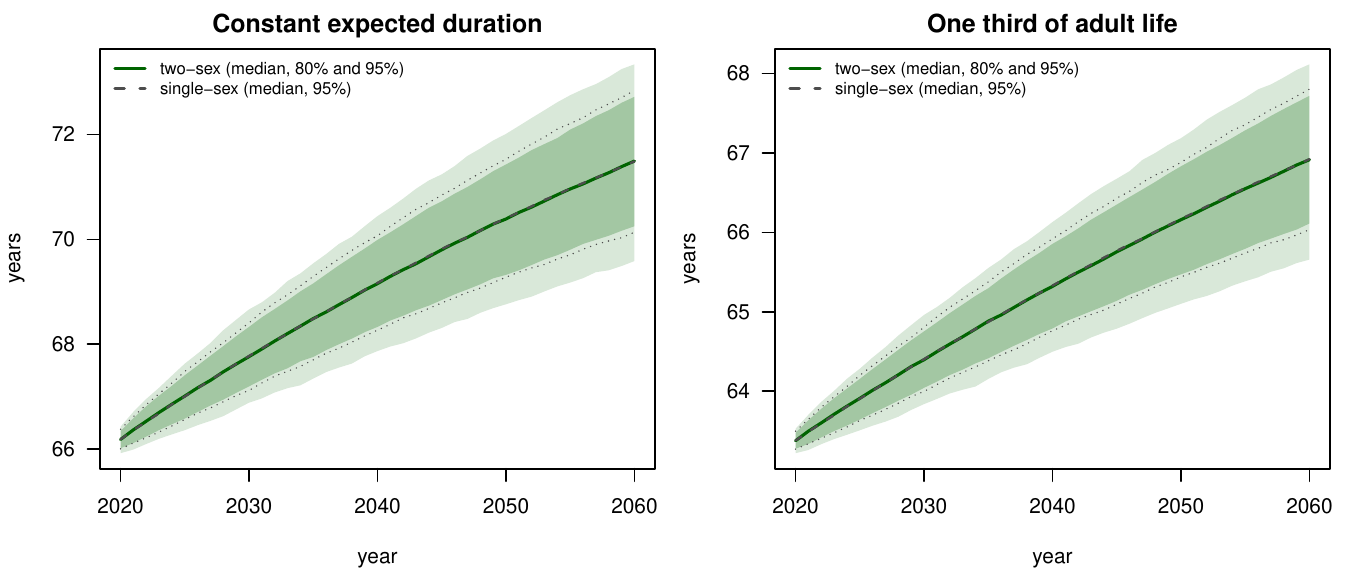}
\caption{Posterior predictive distributions of the retirement age under the rule of constant expected duration (left) and the one-third rule (right), England and Wales, base year 2019 and base age $66$. Two-sex model: median (solid line) and $80\%$ and $95\%$ prediction intervals (shaded); independent single-sex models: median (dashed line) and $95\%$ prediction intervals (dotted lines).}
\label{fig:retire}
\end{figure}

Figure \ref{fig:retire} shows the retirement ages implied by the two rules, with base year $t_0=2019$, the last year before the pandemic, and base age $R_0=66$, the state pension age in the United Kingdom from 2020. Under the rule of constant expected duration the predictive median rises to $67.8$ years in 2030 and $71.5$ in 2060, with $95\%$ intervals $(66.9,68.7)$ and $(69.6,73.3)$. The one-third rule gives lower ages, with medians $64.4$ and $66.9$ years, since the mortality of 2019 already implies an age of $63.3$ under this rule. The single-sex models give the same medians but narrower intervals, because the positive dependence between the sexes widens the uncertainty of averages over the sexes, and the Li-Lee and product-ratio models give narrower intervals still, $(69.7,72.3)$ and $(70.0,72.1)$ in 2060.

A rule that fixes the expected duration of retirement for the population does not fix the duration for each sex: under the two-sex model the difference between women and men falls from $1.88$ years in 2030 to $1.35$ years in 2060 (Table \ref{tab:s-retire}), against $1.71$ and $1.81$ years in 2060 under the Li-Lee and product-ratio models. These retirement ages are scenarios under stylized indexation rules, not forecasts of statutory pension ages, and their intervals forty years ahead inherit the under-coverage of the life expectancies found in Section \ref{sec:design}.

\subsection{Sensitivity to the COVID-19 period}
\label{sec:covid}

We first scored the forecasts made at origin 2019, from training windows of $20$ years, on the years from 2020 to the last year available (Table \ref{tab:s-covid-check20}). None of the models anticipated the pandemic. The largest discrepancy occurs in 2022, when the mean PIT of the deaths at the ages $65$--$89$, which is $0.5$ for calibrated forecasts, reached $0.94$ for women and $0.96$ for men under the two-sex model, because the forecasts continued the pre-pandemic improvement while excess mortality persisted.

We then refitted the full model to the $20$ years that end with the last year available, with the years 2020 and 2021 included, excluded (treated as missing), or included with a heavy-tailed level, in which $\bm{R}_T$ in \eqref{eq:Ql} is replaced by $\bm{D}_1'\mathrm{diag}(\lambda_2,\ldots,\lambda_T)\bm{D}_1$, with $\bm{D}_1$ the matrix of first differences and $\lambda_t\sim\G(2,2)$, so that a small $\lambda_t$ allows a large change of the level from year $t-1$ to $t$. For four of the five populations the refits lower the forecasts of $e_{65}$ in 2030 by $0.6$ to $2.0$ years under every treatment (Table \ref{tab:s-covid-refit}). This suggests that the revision is due mainly to mortality observed after 2021 and to the more recent training window. Including the pandemic years widens the intervals, while the heavy-tailed level downweights the change from 2019 to 2020 and gives intervals close to those obtained with these years excluded and the highest medians in all five populations; the forecasts of the gap hardly depend on the treatment. Refitted at origin 2022, the heavy-tailed level had the lowest CRPS in five of the six combinations of population and sex (Table \ref{tab:s-covid-oos}).

\section{Discussion}
\label{sec:discussion}

We have proposed a model for the coherent forecasting of female and male mortality, which extends the GMRF model of \citet{alexopoulos2019bayesian} with a common level and a gap that reverts to a smooth age profile with a damped trend, and for which GI-MALA with the exact Hessian preconditioner is practical because the prior precision is sparse. In a rolling-origin evaluation, the proposed model forecasts death probabilities more accurately than the LC and product-ratio methods, and than the Li-Lee model for men. Its prediction intervals for life expectancies and annuity factors are better calibrated than those of a two-sex model with the level of \citet{alexopoulos2019bayesian}. Its forecasts of the sex gap and of the transfer implied by unisex pricing are more accurate than those of the Li-Lee and product-ratio models at short horizons, and the Li-Lee model is about as accurate only when it starts from the observed rates of the last year and is fitted to windows of twenty years. At long horizons the double-gap model of \citet{pascariu2018double} and independent forecasts give better calibrated intervals for the gap and the transfer, mainly because they are wider.

The results demonstrate the importance of predictive dependence for the measurement of longevity risk. The dependence that a model assumes between the sexes determines the uncertainty of their differences and of their weighted averages, such as the gap in life expectancy, the transfer implied by unisex pricing and the durations of retirement under an indexation rule. Dependence across ages determines the uncertainty of aggregates such as life expectancies and annuity factors. A model can forecast age-specific death probabilities as accurately as another model, or more accurately, while giving substantially less well calibrated intervals for these quantities. In our application, all coherent models give narrow transfer intervals, but their forecasts of the level of the transfer differ. The starting point matters as well: starting the Li-Lee forecasts from the observed rates of the last year removes most of their short-horizon bias for the gap but worsens their forecasts of single death probabilities. Our model needs no such correction. Where the corrected Li-Lee model forecasts the gap and the transfer about as well, the two models still differ in what they assume about the future: our forecast gap continues its recent trend with damping, while that of the Li-Lee model reverts to a level estimated from the training window, so that after a period of narrowing it is forecast to widen again. Evaluations of mortality forecasts intended for actuarial or economic use should therefore score the aggregates on which decisions depend, and long-horizon intervals for the gap and the transfer should be reported as conditional on the forecast trend of the gap.

The evaluation also identifies limitations of the proposed approach. All models considered, including ours, under-predicted mortality improvement between 1985 and 2019 at long horizons, for men especially. A time-varying age pattern of improvement, such as the rotation of \citet{li2013extending}, could reduce this bias, for example by letting the rates $\beta_z$ change smoothly over time. Similarly, the sex gap narrowed faster than any of the models predicted. The resulting under-coverage of all coherent models beyond five to ten years is a substantive limitation for long-term annuity and pension projections, whose horizons are longer still. Letting the trend of the level or that of the gap act on a stochastic clock widened the long-horizon intervals only slightly, and the clock of the gap is weakly identified from windows of ten or twenty years. The better calibration of the double-gap model at long horizons suggests borrowing long-run and cross-country information instead, for example through a prior for the improvement rates that is anchored to the trend of the record life expectancy, and for the trend of the gap one informed by the gaps of other countries.

The model contains no cohort effects \citep{renshaw2006cohort}, which could be included through a further GMRF on the diagonals of the lattice. The damping parameter is not identified by the data, so its prior expresses a judgement about how long the convergence of the sexes will continue. Finally, the decomposition \eqref{eq:decomp} extends naturally to more than two populations, for example to the two sexes of several countries, by adding population-specific gaps that revert to zero \citep{cairns2011bayesian}.

\section*{Supplementary material}

The supplementary material, which follows the references, contains the following sections: \ref{sec:s-gmrf}, the GMRF priors and their spectral decomposition; \ref{sec:s-model}, further details of the model and its relation to other coherent models; \ref{sec:s-fc}, the full conditional distributions and the moves of the MCMC algorithm; \ref{sec:s-alg}, the algorithms for the latent field and the checks of their implementation; \ref{sec:s-comp}, the comparison of the samplers; \ref{sec:s-forecast}, the algorithm for drawing from the predictive distribution; \ref{sec:s-proof}, the proof of Proposition \ref{prop:coherent}; \ref{sec:s-clock}, the variants with stochastic clocks for the level and the gap; \ref{sec:s-eval}, details of the forecast evaluation; and \ref{sec:s-results}, additional results. The R code that reproduces all results is available from the author. The data are freely available from the \citet{hmd2026} after registration, and the code contains instructions for downloading them.

\bibliographystyle{Chicago}
\bibliography{refs}

\clearpage
\setcounter{section}{0}\setcounter{equation}{0}\setcounter{table}{0}\setcounter{figure}{0}\setcounter{footnote}{0}
\renewcommand{\thesection}{S\arabic{section}}
\renewcommand{\theequation}{S\arabic{equation}}
\renewcommand{\thetable}{S\arabic{table}}
\renewcommand{\thefigure}{S\arabic{figure}}
\renewcommand{\bottomfraction}{0.6}

\begin{center}
{\LARGE Supplementary material for ``Coherent Bayesian two-sex mortality forecasts for annuities and retirement ages''}
\end{center}

\bigskip
Equation, section and proposition numbers without the prefix S refer to the main paper.

\section{The GMRF priors and their spectral decomposition}
\label{sec:s-gmrf}

A vector $\x=(x_1,\ldots,x_n)'$ follows a GMRF with mean $\bm{\mu}$ and precision matrix $\bm{Q}$ if its density is $(2\pi)^{-n/2}|\bm{Q}|^{1/2}\exp\{-\frac{1}{2}(\x-\bm{\mu})'\bm{Q}(\x-\bm{\mu})\}$, where the element $Q_{ij}$ is zero if and only if $x_i$ and $x_j$ are independent given the remaining elements of $\x$. When $\bm{Q}$ is singular the GMRF is called intrinsic, the determinant is replaced by the generalized determinant $|\bm{Q}|_g$, the product of the non-zero eigenvalues of $\bm{Q}$, and the density is improper \citep{GMRFbook}. In the main paper the level $\bm{\eta}$ is an intrinsic GMRF and the gap $\bm{\xi}$ a proper GMRF.

Throughout, $A=\omega+1$ denotes the number of ages, $m=AT$ the number of nodes of the lattice, and vectors on the lattice are ordered with the years running fastest, so that $\bm{v}=(\bm{v}_0',\ldots,\bm{v}_\omega')'$ with $\bm{v}_z=(v_{z1},\ldots,v_{zT})'$. The structure matrix $\bm{R}_n$ of a first-order random walk is the Laplacian of a path graph with $n$ nodes, with free (Neumann) boundary conditions, and its eigenvectors are the vectors of the discrete cosine transform of type II \citep{strang1999discrete},
\begin{equation*}
(\bm{V}_n)_{ik}=c_k\cos\left\{\frac{\pi k(i-1/2)}{n}\right\},\qquad c_0=n^{-1/2},\quad c_k=(2/n)^{1/2}\ (k\geq1),
\end{equation*}
with eigenvalues $\lambda^{(n)}_k=2\{1-\cos(\pi k/n)\}$, $k=0,\ldots,n-1$. Since $\bm{R}_A\otimes\bm{I}_T$ and $\bm{I}_A\otimes\bm{R}_T$ are both diagonalized by $\bm{V}_A\otimes\bm{V}_T$, we have
\begin{align*}
\bm{K}_\ell&=\rho_\ell\bm{R}_A\otimes\bm{I}_T+(2-\rho_\ell)\bm{I}_A\otimes\bm{R}_T\\
&=(\bm{V}_A\otimes\bm{V}_T)\,\mathrm{diag}\{\rho_\ell\lambda^{(A)}_i+(2-\rho_\ell)\lambda^{(T)}_j\}\,(\bm{V}_A\otimes\bm{V}_T)',\\
\bm{K}_g&=\rho_g\bm{R}_A\otimes\bm{I}_T+(2-\rho_g)\bm{I}_A\otimes(\bm{R}_T+\kappa_g\bm{I}_T)\\
&=(\bm{V}_A\otimes\bm{V}_T)\,\mathrm{diag}\{\rho_g\lambda^{(A)}_i+(2-\rho_g)(\lambda^{(T)}_j+\kappa_g)\}\,(\bm{V}_A\otimes\bm{V}_T)',
\end{align*}
where $\bm{Q}_\ell=\tau_\ell\bm{K}_\ell$ and $\bm{Q}_g=\tau_g\bm{K}_g$. Only the eigenvalue with $i=j=0$ of $\bm{K}_\ell$ is zero, so that
\begin{equation}\label{eq:s-logdet}
\begin{aligned}
\log|\bm{Q}_\ell|_g&=(m-1)\log\tau_\ell+\sum_{(i,j)\neq(0,0)}\log\{\rho_\ell\lambda^{(A)}_i+(2-\rho_\ell)\lambda^{(T)}_j\},\\
\log|\bm{Q}_g|&=m\log\tau_g+\sum_{i,j}\log\{\rho_g\lambda^{(A)}_i+(2-\rho_g)(\lambda^{(T)}_j+\kappa_g)\}.
\end{aligned}
\end{equation}
Moreover, if $\hat{\bm{\eta}}=(\bm{V}_A\otimes\bm{V}_T)'\bm{\eta}$, then $\bm{\eta}'\bm{K}_\ell\bm{\eta}=\rho_\ell S^A_\eta+(2-\rho_\ell)S^T_\eta$ with $S^A_\eta=\sum_{i,j}\lambda^{(A)}_i\hat\eta^2_{ij}$ and $S^T_\eta=\sum_{i,j}\lambda^{(T)}_j\hat\eta^2_{ij}$, and similarly $\bm{\xi}'\bm{K}_g\bm{\xi}=\rho_gS^A_\xi+(2-\rho_g)(S^T_\xi+\kappa_g\bm{\xi}'\bm{\xi})$. Thus, once $\bm{\eta}$ and $\bm{\xi}$ have been transformed, the quadratic forms are available for any value of $(\rho_\ell,\rho_g,\kappa_g)$ at no further cost, and the log-determinants \eqref{eq:s-logdet} require $O(m)$ operations.

\section{Further details of the model}
\label{sec:s-model}

\subsection*{Full conditional distributions of the residual surfaces}
For a node $(z,t)$ in the interior of the lattice, the full conditional distribution of $\eta_{zt}$ under the prior \eqref{eq:Ql} of the main paper is Gaussian with mean
\begin{equation*}
\tfrac{1}{4}\left\{\rho_\ell(\eta_{z-1,t}+\eta_{z+1,t})+(2-\rho_\ell)(\eta_{z,t-1}+\eta_{z,t+1})\right\}
\end{equation*}
and variance $1/(4\tau_\ell)$, so that $\rho_\ell\in(0,2)$ weighs the association across ages against the association across years. This is the parameterization of \citet{alexopoulos2019bayesian}, with $\rho_{age}=\rho_\ell$ and $\rho_{year}=2-\rho_\ell$. Under the prior \eqref{eq:Qg} the full conditional distribution of $\xi_{zt}$ has mean
\begin{equation*}
\frac{\rho_g(\xi_{z-1,t}+\xi_{z+1,t})+(2-\rho_g)(\xi_{z,t-1}+\xi_{z,t+1})}{4+(2-\rho_g)\kappa_g}
\end{equation*}
and variance $[\tau_g\{4+(2-\rho_g)\kappa_g\}]^{-1}$, which shows that the values at the neighbouring nodes are shrunk towards zero.

\subsection*{The prior of the association parameters}
\citet{alexopoulos2019bayesian} assigned a Gaussian prior $\N(0,100)$ to $\psi=\log\{\rho/(2-\rho)\}$. This prior is U-shaped on the scale of $\rho$, with about half of its mass below $0.0025$ or above $1.9975$, and with the damped-trend gap it allowed the posterior distribution to place mass near $\rho_g=0$, where the residual surface $\bm{\xi}$ is not smoothed across ages, a region which the MCMC algorithm entered and left slowly. We therefore use uniform priors on $(0,2)$, under which $\psi$ has the standard logistic density $e^\psi/(1+e^\psi)^2$. Under this prior the collapse of $\rho_\ell$ towards zero in the model without $\bm{\alpha}$ (Section \ref{sec:posterior} of the main paper) is due to the likelihood and not to the prior.

\subsection*{The prior of the damping parameter}
Even if the trend of the gap were damped within the training period, a window of ten or twenty years would carry little information about its curvature, and we therefore treat the prior of $\phi$ as a forecasting assumption. The limiting cases $\phi\to1$ and $\phi\to0$ correspond to a linear trend that continues indefinitely and to a trend that stops at the last year of the data. Let $S_h=\sum_{j=1}^h\phi^j$, so that the forecast index of equation \eqref{eq:damped} of the main paper is $D_h=(T-\bar t)+S_h$, and $S_h$ increases to $\phi/(1-\phi)$ as $h\to\infty$. Under the prior $\Beta(a_\phi,b_\phi)$,
\begin{equation*}
\E\left(\frac{\phi}{1-\phi}\right)=\frac{a_\phi}{b_\phi-1},\qquad\E\left\{\left(\frac{\phi}{1-\phi}\right)^2\right\}=\frac{a_\phi(a_\phi+1)}{(b_\phi-1)(b_\phi-2)},
\end{equation*}
so the mean of $\phi/(1-\phi)$ is finite only if $b_\phi>1$ and its variance only if $b_\phi>2$. For $a_\phi=18$ and $b_\phi=2$ the prior median of $\phi/(1-\phi)$ is $10.5$ years and its mean is $18$ years, twice the value $9$ at the prior mean of $\phi$, and its variance is infinite.

Proposition \ref{prop:coherent} of the main paper is conditional on $\theta$, which includes $\phi$. Since $\phi$ does not enter the likelihood, its posterior distribution is its prior, independently of the other parameters. Integrating over the posterior distribution, the forecast gap $g^*_{z,T+h}=\gamma_z+\delta_zD_h+\xi^*_{z,T+h}$ has the following properties. Suppose that the posterior expectations of $\gamma_z^2$, $\delta_z^2$, $1/\{\tau_g(2-\rho_g)\kappa_g\}$ and $\|\bm{\xi}_{\cdot T}\|^2/\kappa_g^2$ are finite. If $b_\phi>2$, then for every $k\geq h$,
\begin{align*}
\Var(g^*_{z,T+h}\mid\bm{d})\leq{}&3\E(\gamma_z^2\mid\bm{d})+6\E(\delta_z^2\mid\bm{d})\left[(T-\bar t)^2+\E\left\{\left(\frac{\phi}{1-\phi}\right)^2\right\}\right]\\
&+3\E\left\{\frac{1}{\tau_g(2-\rho_g)\kappa_g}+\frac{\|\bm{\xi}_{\cdot T}\|^2}{\kappa_g^2}\,\bigg|\,\bm{d}\right\},
\end{align*}
a bound that does not depend on $h$. If $b_\phi=2$ and $\E(\delta_z^2\mid\bm{d})>0$, then $\Var(g^*_{z,T+h}\mid\bm{d})\to\infty$ as $h\to\infty$, at a logarithmic rate. For the first statement, $\Var(g^*_{z,T+h}\mid\bm{d})\leq\E\{(g^*_{z,T+h})^2\mid\bm{d}\}$, $(a+b+c)^2\leq3(a^2+b^2+c^2)$, $D_h^2\leq2(T-\bar t)^2+2\{\phi/(1-\phi)\}^2$, $\phi$ is independent of $\delta_z$, and, by Proposition \ref{prop:coherent}, $\E\{(\xi^*_{z,T+h})^2\mid\bm{\xi},\theta\}\leq1/\{\tau_g(2-\rho_g)\kappa_g\}+\|\bm{\xi}_{\cdot T}\|^2/\kappa_g^2$. For the second, given all the other quantities $g^*_{z,T+h}$ is an affine function of $S_h$ with slope $\delta_z$, so that $\Var(g^*_{z,T+h}\mid\bm{d})\geq\E(\delta_z^2\mid\bm{d})\Var(S_h)$. Moreover, $\E(S_h)\to a_\phi/(b_\phi-1)$, while, since the prior density is approximately $a_\phi(a_\phi+1)(1-\phi)$ near $\phi=1$ when $b_\phi=2$, $\E(S_h^2)=a_\phi(a_\phi+1)\log h+O(1)$. The same order bounds the variance from above.

Thus with $\Beta(18,2)$ every draw of the forecast gap converges, but its predictive variance increases slowly with the horizon whenever $\delta_z\neq0$. Table \ref{tab:s-phi-prior} shows that the difference from priors with $b_\phi>2$ is small over the horizons that we use. It gives the prior mean and standard deviation of $S_h$ under three priors with mean $0.9$, and the predictive standard deviation of the gap in $e_{65}$ in two refits of the forecast evaluation, described in Section \ref{sec:s-forecast}, under these priors and with $\phi=0.9$. In both refits, the uncertainty about $\phi$ under $\Beta(18,2)$ raises the predictive standard deviation of the gap by $5\%$ to $13\%$ relative to $\phi=0.9$ at horizons of $10$ to $55$ years. Replacing $\Beta(18,2)$ by $\Beta(27,3)$ or $\Beta(36,4)$ reduces it by at most $4\%$ and $6\%$, and moves its predictive mean by at most $0.03$ and $0.08$ years.

\begin{table}[!htbp]
\centering
\caption{\label{tab:s-phi-prior}The damping parameter. Top: prior mean and standard deviation of $S_h=\sum_{j\leq h}\phi^j$, the increment of $D_h$ after the last year of the data, under three priors with mean $0.9$. Bottom: predictive standard deviation of the gap $e^F_{65}-e^M_{65}$ (years; ages $65$--$89$, forecast length $150$) under these priors and with $\phi=0.9$, from refits of the full model at origin 1999 with the data, settings and seeds of the evaluation.}
\resizebox{\textwidth}{!}{\begin{tabular}{l*{6}{c}}
\toprule
 & $h=10$ & $h=20$ & $h=31$ & $h=41$ & $h=55$ & $h\to\infty$\\
\midrule
\multicolumn{7}{l}{\emph{Prior mean (standard deviation) of $S_h$}}\\
$\Beta(18,2)$ & 6.21 (1.79) & 9.23 (4.01) & 11.16 (6.10) & 12.30 (7.68) & 13.38 (9.50) & 18.0 ($\infty$)\\
$\Beta(27,3)$ & 6.10 (1.52) & 8.84 (3.36) & 10.40 (4.98) & 11.23 (6.12) & 11.93 (7.32) & 13.5 (14.0)\\
$\Beta(36,4)$ & 6.05 (1.34) & 8.63 (2.95) & 10.00 (4.29) & 10.67 (5.18) & 11.18 (6.05) & 12.0 (8.8)\\
\midrule
\multicolumn{7}{l}{\emph{Predictive standard deviation of the gap in $e_{65}$, England and Wales, $W=20$}}\\
$\Beta(18,2)$ & 0.210 & 0.353 & 0.514 & 0.686 & 0.980 & --\\
$\Beta(27,3)$ & 0.205 & 0.341 & 0.499 & 0.668 & 0.957 & --\\
$\Beta(36,4)$ & 0.206 & 0.337 & 0.492 & 0.663 & 0.950 & --\\
$\phi=0.9$ & 0.199 & 0.323 & 0.473 & 0.645 & 0.935 & --\\
\midrule
\multicolumn{7}{l}{\emph{Predictive standard deviation of the gap in $e_{65}$, Denmark, $W=10$}}\\
$\Beta(18,2)$ & 0.339 & 0.600 & 0.967 & 1.411 & 2.309 & --\\
$\Beta(27,3)$ & 0.340 & 0.601 & 0.954 & 1.381 & 2.228 & --\\
$\Beta(36,4)$ & 0.333 & 0.577 & 0.920 & 1.335 & 2.173 & --\\
$\phi=0.9$ & 0.318 & 0.537 & 0.860 & 1.262 & 2.072 & --\\
\bottomrule
\end{tabular}
}
\end{table}

\subsection*{Relation to other coherent models}
The model of \citet{li2005coherent} writes the logarithm of the central death rate of sex $s$ as $a^s_z+B_zK_t+b^s_zk^s_t$, where $K_t$ is a random walk with drift that is common to the two sexes and the sex-specific indices $k^s_t$ follow stationary autoregressions. In our model the level $\bm{\ell}$ plays the role of the common component and the gap $\bm{g}$ the role of the sex-specific deviations, with $\bm{\xi}$ reverting to zero in the same way as $k^s_t$. There are, however, four differences. First, our model is estimated jointly through the binomial likelihood \eqref{eq:lik} of the main paper, rather than in stages. Second, the smoothness across ages and years is imposed through the GMRF priors rather than through bilinear terms, so the age patterns of the level and of the gap need not be proportional to a single age profile. Third, the trend of the gap is damped rather than absent, so the gap may continue to change after the end of the data. Finally, the uncertainty about all the components of the model is propagated to the forecasts. The product-ratio method of \citet{hyndman2013coherent} follows the same logic with functional time series models for the product and the ratio of the death rates, and \citet{raftery2014joint} model the gap in life expectancy directly as a function of female life expectancy.

\section{Full conditional distributions}
\label{sec:s-fc}

Let $\bm{c}=(1-\bar t,\ldots,T-\bar t)'$ and define the $m\times A$ matrices $\bm{B}_0=\bm{I}_A\otimes\one{T}$ and $\bm{B}_1=\bm{I}_A\otimes\bm{c}$, so that the means of the level and of the gap in the training period are $\bm{\mu}_\ell=\bm{B}_0\bm{\alpha}+\bm{B}_1\bm{\beta}$ and $\bm{\mu}_g=\bm{B}_0\bm{\gamma}+\bm{B}_1\bm{\delta}$. Since $\one{T}'\bm{c}=0$ and $\bm{R}_T\one{T}=\bm{0}$, we have $\bm{B}_0'\bm{K}_\ell\bm{B}_1=\bm{0}$ and $\bm{B}_0'\bm{K}_g\bm{B}_1=\bm{0}$, and also
\begin{align*}
\bm{B}_0'\bm{K}_\ell\bm{B}_0&=\rho_\ell T\bm{R}_A,\\
\bm{B}_1'\bm{K}_\ell\bm{B}_1&=\rho_\ell(\bm{c}'\bm{c})\bm{R}_A+(2-\rho_\ell)(T-1)\bm{I}_A,\\
\bm{B}_0'\bm{K}_g\bm{B}_0&=\rho_gT\bm{R}_A+(2-\rho_g)\kappa_gT\bm{I}_A,\\
\bm{B}_1'\bm{K}_g\bm{B}_1&=\rho_g(\bm{c}'\bm{c})\bm{R}_A+(2-\rho_g)\{(T-1)+\kappa_g\bm{c}'\bm{c}\}\bm{I}_A,
\end{align*}
with $\bm{c}'\bm{c}=T(T^2-1)/12$ and $\bm{c}'\bm{R}_T\bm{c}=T-1$. Because of the orthogonality, the full conditional distribution of $\bm{\alpha}$ does not depend on $\bm{\beta}$ and vice versa, and the same holds for $\bm{\gamma}$ and $\bm{\delta}$. Let $\bm{S}_A$ be the structure matrix of the second-order random walk and $\bm{H}_0$ the orthogonal projection on its null space, the space spanned by the constant and linear functions of age.

\subsection*{Age profile}
The full conditional distribution of $\bm{\alpha}$ is Gaussian with precision matrix $\bm{P}_\alpha=\tau_\ell\rho_\ell T\bm{R}_A+10^{-4}\bm{I}_A$ and mean $\bm{P}_\alpha^{-1}\tau_\ell\bm{B}_0'\bm{K}_\ell\bm{\ell}$, restricted to $\one{A}'\bm{\alpha}=0$. In the basis $\bm{V}_A$ the precision matrix is diagonal, and the constraint is imposed by setting to zero the coefficient of the constant basis vector, which is the first column of $\bm{V}_A$. The remaining coefficients are drawn independently from $\N(\hat b_k/P_{\alpha,k},1/P_{\alpha,k})$ with $P_{\alpha,k}=\tau_\ell\rho_\ell T\lambda^{(A)}_k+10^{-4}$ and $\hat{\bm{b}}=\bm{V}_A'\tau_\ell\bm{B}_0'\bm{K}_\ell\bm{\ell}$.

\subsection*{Translation of the age profile}
The precisions $P_{\alpha,k}$ contain no term from the smoothing across years, because $\bm{R}_T\one{T}=\bm{0}$. At the ages with few deaths, $\alpha_z$ and the average over time of $\ell_{z1},\ldots,\ell_{zT}$ are then both weakly identified, and the alternation between the update of $\bm{\ell}$ given $\bm{\alpha}$ and the draw of $\bm{\alpha}$ given $\bm{\ell}$ is slow. After the draws of $\bm{\alpha}$ and $\bm{\beta}$ we therefore apply to each age $z$ an MH step that proposes
\begin{equation*}
\ell_{zt}\to\ell_{zt}+\varepsilon\quad(t=1,\ldots,T),\qquad\bm{\alpha}\to\bm{\alpha}+\varepsilon\left(\bm{e}_z-A^{-1}\one{A}\right),
\end{equation*}
where $\bm{e}_z$ is the column of $\bm{I}_A$ that corresponds to age $z$, with the gap and the other elements of $\bm{\ell}$ held fixed. The constraint $\one{A}'\bm{\alpha}=0$ is preserved, and $\bm{\eta}=\bm{\ell}-\bm{B}_0\bm{\alpha}-\bm{B}_1\bm{\beta}$ changes by $(\varepsilon/A)\one{m}$. Since $\bm{K}_\ell\one{m}=\bm{0}$, the prior density of $\bm{\eta}$ is unchanged, and the same holds for the heavy-tailed level of Section \ref{sec:covid} of the main paper, whose precision matrix has the same null space. Both logits $x^F_{zt}$ and $x^M_{zt}$ increase by $\varepsilon$, and with
\begin{equation*}
L_z(\varepsilon)=\sum_{s\in\{F,M\}}\sum_{t=1}^T\left[d^s_{zt}(x^s_{zt}+\varepsilon)-n^s_{zt}\log\{1+\exp(x^s_{zt}+\varepsilon)\}\right]
\end{equation*}
the target density of $\varepsilon$ is
\begin{equation*}
\pi(\varepsilon)\propto\exp\left[L_z(\varepsilon)-\frac{10^{-4}}{2}\left\{2\varepsilon\alpha_z+\varepsilon^2(1-A^{-1})\right\}\right],
\end{equation*}
where the second term is the change in the logarithm of the prior density of $\bm{\alpha}$. We propose $\varepsilon$ from $\N(\dot L_z/\mathcal{I}_z,1/\mathcal{I}_z)$, where $\dot L_z=L_z'(0)=\sum_{s,t}(d^s_{zt}-n^s_{zt}p^s_{zt})$ and $\mathcal{I}_z=-L_z''(0)=\sum_{s,t}n^s_{zt}p^s_{zt}(1-p^s_{zt})$ are the score and the information at the current state, so that the mean of the proposal is one Newton step for the likelihood of age $z$. The reverse proposal is the same construction at the proposed state, that is the density of $-\varepsilon$ under $\N(\dot L^*_z/\mathcal{I}^*_z,1/\mathcal{I}^*_z)$, where $\dot L^*_z$ and $\mathcal{I}^*_z$ are computed with the logits $x^s_{zt}+\varepsilon$. The proposals and the likelihood terms of different ages involve disjoint sets of cells, so they are computed for all ages at once; the proposals are then accepted or rejected age by age, each with the prior term evaluated at the current value of $\bm{\alpha}$, and a sweep is therefore a composition of $A$ exact MH steps. In our applications about $99\%$ of the proposals are accepted.

\subsection*{Improvement rates}
The full conditional distribution of $\bm{\beta}$ is Gaussian with precision matrix and mean
\begin{equation*}
\bm{P}_\beta=\tau_\ell\bm{B}_1'\bm{K}_\ell\bm{B}_1+\kappa_\beta\bm{S}_A+10^{-4}\bm{H}_0,\qquad\bm{P}_\beta^{-1}\tau_\ell\bm{B}_1'\bm{K}_\ell\bm{\ell}.
\end{equation*}
In the common-drift variant $\beta_z=b$, the full conditional distribution of $b$ is $\N\big(\tau_\ell(\one{A}\otimes\bm{c})'\bm{K}_\ell\bm{\ell}/P_b,\,1/P_b\big)$ with $P_b=\tau_\ell(2-\rho_\ell)A(T-1)+10^{-3}$.

\subsection*{Gap profile and trend}
The full conditional distributions of $\bm{\gamma}$ and $\bm{\delta}$ are Gaussian with precision matrices
\begin{equation*}
\bm{P}_\gamma=\tau_g\bm{B}_0'\bm{K}_g\bm{B}_0+\kappa_\gamma\bm{S}_A+10^{-4}\bm{H}_0,\qquad\bm{P}_\delta=\tau_g\bm{B}_1'\bm{K}_g\bm{B}_1+\kappa_\delta\bm{S}_A+10^{-4}\bm{H}_0,
\end{equation*}
and means $\bm{P}_\gamma^{-1}\tau_g\bm{B}_0'\bm{K}_g\bm{g}$ and $\bm{P}_\delta^{-1}\tau_g\bm{B}_1'\bm{K}_g\bm{g}$. These are $A\times A$ matrices and we sample from these distributions through their Cholesky factors. When the gap is constant ($\bm{\delta}=\bm{0}$) the update of $\bm{\delta}$ is omitted.

\subsection*{Precisions}
With $\bm{\eta}=\bm{\ell}-\bm{\mu}_\ell$, $\bm{\xi}=\bm{g}-\bm{\mu}_g$ and the priors $\G(a_\tau,b_\tau)$ with $a_\tau=b_\tau=10^{-3}$,
\begin{equation*}
\tau_\ell\mid\cdot\sim\G\left(a_\tau+\frac{m-1}{2},\,b_\tau+\frac{1}{2}\bm{\eta}'\bm{K}_\ell\bm{\eta}\right),\qquad
\tau_g\mid\cdot\sim\G\left(a_\tau+\frac{m}{2},\,b_\tau+\frac{1}{2}\bm{\xi}'\bm{K}_g\bm{\xi}\right),
\end{equation*}
where the shape parameter of the first distribution reflects the rank $m-1$ of $\bm{K}_\ell$. The precision $\tau_\ell$ is drawn from its full conditional distribution and is then updated jointly with $\rho_\ell$ by the non-centred move described below, while $\tau_g$ is drawn from its full conditional distribution after the collapsed update of $(\rho_g,\kappa_g)$. For the smoothing precisions, with priors $\G(1,b_\kappa)$,
\begin{equation*}
\kappa_\beta\mid\cdot\sim\G\left(1+\frac{\omega-1}{2},\,b_\kappa+\frac{1}{2}\bm{\beta}'\bm{S}_A\bm{\beta}\right),
\end{equation*}
and similarly for $\kappa_\gamma$ and $\kappa_\delta$.

\subsection*{Association parameters of the level}
Let $\psi_\ell=\log\{\rho_\ell/(2-\rho_\ell)\}$. Under the uniform prior of $\rho_\ell$ on $(0,2)$, $\psi_\ell$ has the standard logistic density $f_L(\psi)=e^\psi/(1+e^\psi)^2$, and its full conditional density is
\begin{equation*}
\pi(\psi_\ell\mid\cdot)\propto|\bm{Q}_\ell|_g^{1/2}\exp\left\{-\frac{\tau_\ell}{2}\left(\rho_\ell S^A_\eta+(2-\rho_\ell)S^T_\eta\right)\right\}f_L(\psi_\ell).
\end{equation*}
We sample from it with a random walk MH step on $\psi_\ell$. During the burn-in period only, the scale $\sigma_\psi$ of this random walk is updated as $\sigma_\psi\leftarrow\sigma_\psi\exp\{0.05(a-0.4)\}$, where $a$ is the MH acceptance probability of the current iteration. The scale starts at $0.1$ and is kept fixed after the burn-in period.

These centred updates of $\tau_\ell$ and $\psi_\ell$ are followed by a non-centred move, which is constructed as the second move for the gap below. Let $\lambda^\ell_{ij}=\rho_\ell\lambda^{(A)}_i+(2-\rho_\ell)\lambda^{(T)}_j$ and define $\uu_\ell$ through its coefficients in the cosine basis, $\hat u_{\ell,ij}=(\tau_\ell\lambda^\ell_{ij})^{1/2}\hat\eta_{ij}$ for $(i,j)\neq(0,0)$ and $\hat u_{\ell,00}=\hat\eta_{00}$. The coefficient $\hat\eta_{00}$ corresponds to the null space of $\bm{K}_\ell$, where the prior is flat, and it is left unscaled. We hold $\uu_\ell$ fixed and propose new values of $(\log\tau_\ell,\psi_\ell)$ jointly by a random walk, so that $\bm{\eta}$, and with it $\bm{\ell}=\bm{\mu}_\ell+\bm{\eta}$, moves with the parameters. The prior distribution of $\uu_\ell$ does not depend on $(\tau_\ell,\rho_\ell)$. The MH acceptance ratio is therefore the ratio of the likelihoods \eqref{eq:lik} at the proposed and current values of $\bm{\ell}$, with the gap held fixed, times the ratio of the prior densities of $(\log\tau_\ell,\psi_\ell)$, which are proportional to $\tau_\ell^{a_\tau}e^{-b_\tau\tau_\ell}f_L(\psi_\ell)$. During the burn-in period the random walk adapts as described for the gap below, with target acceptance rate $0.25$. The move requires $\bm{K}_\ell$ to be diagonalized by the cosine transform. With the year-specific weights of the heavy-tailed level of Section \ref{sec:covid} of the main paper this is no longer the case, and for that version only the centred updates are used.

The translation of the age profile and the non-centred move of the level together add about $30\%$ to the cost of an iteration. In the fit with the slowest convergence that we encountered, for the Netherlands with training years 1970--1989, two chains of $10{,}000$ iterations without the two moves gave a largest split $\hat R$ statistic of $1.34$ over the latent states, $1.39$ over the elements of $\bm{\alpha}$ and $1.94$ over the parameters, the last for $\tau_\ell$, whose effective sample size was $4$. With the two moves these values became $1.01$, $1.005$ and $1.04$, the split $\hat R$ statistic of $\tau_\ell$ became $1.00$ and its effective sample size $329$, and the effective sample size of $\rho_\ell$ increased from $23$ to $516$. The posterior means were unchanged.

\subsection*{Parameters of the gap}
Let $\psi_g=\log\{\rho_g/(2-\rho_g)\}$. The parameters $\tau_g$, $\rho_g$ and $\kappa_g$ are strongly dependent on each other and on the residual surface $\bm{\xi}$. In our first implementation, $\tau_g$ was drawn from its gamma full conditional distribution and $(\psi_g,\log\kappa_g)$ was then updated given $\tau_g$ and $\bm{\xi}$ by a joint random walk MH step, and this update mixed slowly. We therefore combine two moves in each iteration, a centred move in which $\bm{\xi}$ is held fixed and a non-centred move in which the parameters and $\bm{\xi}$ move together. The combination of the two parameterizations is an interweaving strategy in the sense of \citet{yu2011center}.

In the first move, $\tau_g$ is integrated out of the conditional distribution of $(\psi_g,\log\kappa_g)$ given $\bm{\xi}$, which is possible because its gamma prior is conjugate. The resulting density is
\begin{equation*}
\pi(\psi_g,\log\kappa_g\mid\bm{\xi})\propto|\bm{K}_g|^{1/2}\left(b_\tau+\tfrac{1}{2}\bm{\xi}'\bm{K}_g\bm{\xi}\right)^{-(a_\tau+m/2)}f_L(\psi_g)\,\N(\log\kappa_g;\log0.01,1.5^2),
\end{equation*}
and we update $(\psi_g,\log\kappa_g)$ by a random walk MH step with this target, after which $\tau_g$ is drawn from its gamma full conditional distribution given in the previous paragraphs. In the second move, let $\uu_g=\bm{Q}_g^{1/2}\bm{\xi}$. In the cosine basis of Section \ref{sec:s-gmrf} this is $\hat u_{g,ij}=(\tau_g\lambda^g_{ij})^{1/2}\hat\xi_{ij}$, with $\lambda^g_{ij}=\rho_g\lambda^{(A)}_i+(2-\rho_g)(\lambda^{(T)}_j+\kappa_g)$. We hold $\uu_g$ fixed and propose new values of $(\log\tau_g,\psi_g,\log\kappa_g)$ jointly by a random walk, and the residual surface moves with them as $\bm{\xi}=\bm{Q}_g^{-1/2}\uu_g$. Since the prior distribution of $\uu_g$ is $\N(\bm{0},\bm{I}_m)$ whatever the values of the parameters, the MH acceptance ratio is the ratio of the likelihoods \eqref{eq:lik} at the proposed and current values of $\bm{g}=\bm{\mu}_g+\bm{\xi}$, with the level held fixed, times the ratio of the prior densities of $(\log\tau_g,\psi_g,\log\kappa_g)$, and no Jacobian term is needed. By Section \ref{sec:s-gmrf} each evaluation of the target densities of the two moves costs $O(m)$ operations, and the transformation between $\uu_g$ and $\bm{\xi}$ requires two small matrix products, by $\bm{V}_A$ and by $\bm{V}_T$. In our implementation the two moves together cost about $4\%$ more per iteration than the single random walk step that they replace.

During the burn-in period only, the random walk proposals of the two moves are adaptive. Their covariance matrices are proportional to the empirical covariance matrices of the values visited so far, as in the adaptive Metropolis algorithm of \citet{haario2001adaptive}, and their scales are updated with the rule used for $\psi_\ell$, with target acceptance rates $0.3$ for the first move and $0.25$ for the second. The proposals are kept fixed after the burn-in period.

\subsection*{Damping parameter}
Since $\phi$ does not enter the likelihood, its full conditional distribution is its prior $\Beta(a_\phi,b_\phi)$, from which it is drawn directly.

\section{Algorithms for the latent field}
\label{sec:s-alg}

\subsection*{Preconditioners}
The proposal \eqref{eq:gimala} of the main paper differs from the proposal of MALA \citep{roberts1996exponential} with preconditioning matrix $\bm{A}_{\x}$ only through the factor $2\gamma-\gamma^2$, which replaces $2\gamma$ in the covariance matrix. If the target is Gaussian with covariance matrix $\bm{\Sigma}$ and $\bm{A}_{\x}=\bm{\Sigma}$, the proposal is reversible with respect to the target and every proposed value is accepted, while for $\gamma=1$ it produces independent draws from the target \citep{titsias2026gaussian}. In common with the auxiliary gradient-based sampler used by \citet{alexopoulos2019bayesian}, the proposal is informed both by the likelihood and by the Gaussian prior, which is the property recognized by \citet{cotter2013mcmc} as necessary for efficient sampling in latent Gaussian models. The exact preconditioner \eqref{eq:hessian} is the Gaussian optimal preconditioner of \citet{titsias2026gaussian}, and the corresponding proposal is related to the stochastic Newton sampler of \citet{petra2014computational}, which is obtained for $\gamma=1$.

The isotropic preconditioner of \citet[equation 26]{titsias2026gaussian} replaces the diagonal matrix $\bm{W}_{\x}$ of likelihood curvatures by its mean $\bar w_{\x}$ times the identity matrix. That construction assumes a likelihood that factorizes over the coordinates of the latent vector, which in our model holds for the logits $(\x^{F\prime},\x^{M\prime})'$ of the two sexes rather than for $\x=(\bm{\ell}',\bm{g}')'$. Applying it in the coordinates of the two sexes and transforming back gives
\begin{equation}\label{eq:s-spectral}
\bm{A}_{\x}^{-1}=\bm{Q}+\bar w_{\x}\bm{J}'\bm{J},\qquad\bm{J}'\bm{J}=\mathrm{diag}\left(2\bm{I}_m,\tfrac{1}{2}\bm{I}_m\right),\qquad\bar w_{\x}=\frac{1}{2m}\sum_{s,z,t}n^s_{zt}p^s_{zt}(1-p^s_{zt}).
\end{equation}
By equation \eqref{eq:eig} of the main paper, the two diagonal blocks of \eqref{eq:s-spectral} are diagonalized by $\bm{V}_A\otimes\bm{V}_T$, with eigenvalues increased by $2\bar w_{\x}$ and $\bar w_{\x}/2$ respectively, so that sampling, solving and computing log-determinants require only two-dimensional discrete cosine transforms, with $O(m\log m)$ operations. The curvature $n^s_{zt}p^s_{zt}(1-p^s_{zt})$ is small at the ages of childhood, where deaths are rare, and large at old ages, and it varies by about two orders of magnitude across ages. The isotropic preconditioner therefore overstates the curvature at some nodes and understates it at others, so that the step size has to be small enough for the worst scaled coordinates, while the exact preconditioner adapts to the curvature at every node.

During the burn-in period the step size is adapted as in step 5 of Algorithm \ref{alg:gimala}. The target acceptance rate $0.8$ lies in the range of $75\%$ to $85\%$ recommended by \citet{titsias2026gaussian}, whose analysis of optimal scaling shows that the optimal acceptance rate of GI-MALA depends on the target and is typically higher than the value $0.574$ of MALA \citep{roberts1998optimal}. After the burn-in period the step size is kept fixed.

\subsection*{GI-MALA}
Let $\bm{G}(\x)=\nabla\log\pi(\x\mid\theta,\bm{d})=\bm{J}'(\bm{d}-\bm{n}\circ\bm{p})-\bm{Q}(\x-\bm{\mu}_\theta)$, let $\bm{P}_{\x}=\bm{A}_{\x}^{-1}$ be given by equation \eqref{eq:hessian} of the main paper or by \eqref{eq:s-spectral}, and let $c_\gamma=2\gamma-\gamma^2$. The logarithm of the proposal density \eqref{eq:gimala} is, up to a constant,
\begin{equation*}
\log q(\y\mid\x)=\tfrac{1}{2}\log|\bm{P}_{\x}|-\frac{1}{2c_\gamma}(\y-\bm{m}_{\x})'\bm{P}_{\x}(\y-\bm{m}_{\x}),\qquad\bm{m}_{\x}=\x+\gamma\bm{P}_{\x}^{-1}\bm{G}(\x).
\end{equation*}
The steps of one iteration are summarized in Algorithm \ref{alg:gimala}.

\begin{algorithm}[ht]
\caption{One iteration of GI-MALA for $\pi(\x\mid\theta,\bm{d})$ \citep{titsias2026gaussian}.}
\label{alg:gimala}
\begin{algorithmic}
\State $1$. With the current $\x$ and $\theta$, form $\bm{P}_{\x}$. For \eqref{eq:hessian} compute its sparse Cholesky factor $\bm{L}_{\x}$, $\bm{\Pi}\bm{P}_{\x}\bm{\Pi}'=\bm{L}_{\x}\bm{L}_{\x}'$, with a fill-reducing permutation $\bm{\Pi}$ computed once; for \eqref{eq:s-spectral} compute the eigenvalues of its two blocks from equation \eqref{eq:eig}.
\State $2$. Compute $\bm{m}_{\x}=\x+\gamma\bm{P}_{\x}^{-1}\bm{G}(\x)$ and propose $\y=\bm{m}_{\x}+c_\gamma^{1/2}\bm{\varepsilon}$, where $\bm{\varepsilon}\sim\N(\bm{0},\bm{P}_{\x}^{-1})$ is obtained as $\bm{\Pi}'\bm{L}_{\x}'^{-1}\bm{\varepsilon}_0$, $\bm{\varepsilon}_0\sim\N(\bm{0},\bm{I}_{2m})$, or by an inverse two-dimensional discrete cosine transform.
\State $3$. Form $\bm{P}_{\y}$, its factor and $\bm{m}_{\y}=\y+\gamma\bm{P}_{\y}^{-1}\bm{G}(\y)$.
\State $4$. Accept $\y$ with probability $\min\{1,\exp(\Lambda)\}$, where
$\Lambda=\log\pi(\y\mid\theta,\bm{d})-\log\pi(\x\mid\theta,\bm{d})+\log q(\x\mid\y)-\log q(\y\mid\x)$.
\State $5$. During the burn-in period only, set $\gamma\leftarrow\gamma\{1+0.05(a-0.8)\}$, with $a=\min\{1,\exp(\Lambda)\}$, and truncate $\gamma$ to the interval $[10^{-6},1.99]$. The initial value is $\gamma=\min\{1,2/(2m)^{1/2}\}$, where $2m$ is the dimension of the latent field, as in the reference code of \citet{titsias2026gaussian}.
\end{algorithmic}
\end{algorithm}

For the exact preconditioner the log-determinant is $\log|\bm{P}_{\x}|=2\sum_i\log(\bm{L}_{\x})_{ii}$, and the quadratic form is computed as $\|\bm{L}_{\x}'\bm{\Pi}(\y-\bm{m}_{\x})\|^2$. For the isotropic preconditioner, the eigenvalues of the level block are $\tau_\ell\{\rho_\ell\lambda^{(A)}_i+(2-\rho_\ell)\lambda^{(T)}_j\}+2\bar w_{\x}$ and those of the gap block $\tau_g\{\rho_g\lambda^{(A)}_i+(2-\rho_g)(\lambda^{(T)}_j+\kappa_g)\}+\bar w_{\x}/2$, so that all the operations of Algorithm \ref{alg:gimala} reduce to forward and inverse two-dimensional cosine transforms and elementwise operations. We checked our implementation of GI-MALA against the reference code of \citet{titsias2026gaussian} in four ways. First, on a latent Gaussian model with a dense proper prior, it gives the same proposal and the same MH ratio, to about $10^{-12}$, as an R port of the MATLAB implementation of the GI-MALA step by these authors (Proposition 2 of their paper), for $\gamma\in\{0.3,1,1.6\}$. Second, the isotropic preconditioner \eqref{eq:s-spectral} coincides to machine precision with equation (26) of \citet{titsias2026gaussian} applied in the coordinates $(\x^F,\x^M)$ of the two sexes and mapped to $(\bm{\ell},\bm{g})$. Third, with the exact preconditioner every proposal is accepted when the target is Gaussian, as Gaussian invariance requires. Finally, the three samplers of Section \ref{sec:s-comp} agree on the posterior means for a small non-Gaussian target.

\subsection*{The auxiliary gradient-based sampler}
The benchmark sampler of \citet{titsias2018auxiliary}, used by \citet{alexopoulos2019bayesian}, proceeds as follows. Given the current state $\x$ and a step size $\epsilon>0$, an auxiliary vector is drawn from $\uu\sim\N(\x+(\epsilon/2)\nabla\log\pi(\bm{d}\mid\x),(\epsilon/2)\bm{I}_{2m})$, where $\nabla\log\pi(\bm{d}\mid\x)=\bm{J}'(\bm{d}-\bm{n}\circ\bm{p})$ is the gradient of the log-likelihood. A new state is then proposed from the Gaussian distribution with density proportional to $\N(\y;\uu,(\epsilon/2)\bm{I}_{2m})\pi(\y\mid\theta)$, that is with precision matrix $\bm{Q}+(2/\epsilon)\bm{I}_{2m}$ and mean $\{\bm{Q}+(2/\epsilon)\bm{I}_{2m}\}^{-1}\{(2/\epsilon)\uu+\bm{Q}\bm{\mu}_\theta\}$, which is diagonal in the cosine basis. The proposed value is accepted with probability $\min\{1,\exp(\Lambda)\}$, where
\begin{equation*}
\Lambda=\log\pi(\bm{d}\mid\y)-\log\pi(\bm{d}\mid\x)+f(\uu,\y)-f(\uu,\x),
\end{equation*}
with $f(\uu,\x)=\{\uu-\x-(\epsilon/4)\nabla\log\pi(\bm{d}\mid\x)\}'\nabla\log\pi(\bm{d}\mid\x)$.
As in \citet{alexopoulos2019bayesian}, $\epsilon$ is tuned during the burn-in period towards an acceptance rate of about $55\%$.

\subsection*{Checks of the moves of the level}
We checked the two moves of the level described in Section \ref{sec:s-fc} on small problems for which the target distribution can be computed exactly. For the translation of the age profile we took two ages and three years, held the rest of the state fixed, and replaced the prior precision $10^{-4}$ of $\bm{\alpha}$ by the value $1.5$, so that the moves of the two ages are coupled through the prior of $\bm{\alpha}$. The cumulative shifts of the two ages then have a bivariate target density, the product of the likelihoods of the two ages and of the prior density of $\bm{\alpha}$, which we evaluated by numerical integration on a grid of $241\times241$ points. Over $30{,}000$ sweeps of the move, the means of the two shifts agreed with the values obtained by integration to within four Monte Carlo standard errors, and $\sum_z\alpha_z=0$ held to machine precision. For the updates of $(\tau_\ell,\rho_\ell)$ we replaced the binomial likelihood by the Gaussian likelihood $\tilde{\bm{\eta}}\sim\N(\bm{\eta},\sigma^2\bm{I}_m)$, under which $\bm{\eta}$ can be integrated out and the marginal posterior density of $(\tau_\ell,\rho_\ell)$ given $\tilde{\bm{\eta}}$ is available in closed form in the cosine basis. A sampler that alternates the exact draw of $\bm{\eta}$ given $\tilde{\bm{\eta}}$, the centred updates of $\tau_\ell$ and $\rho_\ell$ and the non-centred move gave means of $(\log\tau_\ell,\psi_\ell)$ that agreed, to within four Monte Carlo standard errors, with those of a long random walk MH run on the exact marginal posterior.

\section{Computational comparison of the samplers}
\label{sec:s-comp}

We compare the efficiency of GI-MALA with the exact preconditioner \eqref{eq:hessian}, GI-MALA with the isotropic preconditioner \eqref{eq:s-spectral} and the auxiliary gradient-based sampler (aGrad) of \citet{titsias2018auxiliary}, which was used by \citet{alexopoulos2019bayesian}. The three samplers are applied to the full model and to the data of England and Wales for the years 1983--1992 and the ages $0$--$89$, so that the latent vector has dimension $2m=1{,}800$. Each sampler was run for $20{,}000$ iterations, the first third of which were used as burn-in period, during which the step sizes were adapted as described in Section \ref{sec:s-alg}, and every $13$th of the remaining iterations was retained, which gives $1{,}025$ samples. We measure the mixing of the samplers by the effective sample size (ESS). For $M$ samples with sample variance $\hat\sigma^2$ the ESS is $M\hat\sigma^2/\hat f_0$, where $\hat f_0$ is an estimate of the spectral density at frequency zero, as in \citet{alexopoulos2019bayesian}, and we compute it with the R package coda \citep{plummer2006coda}. Table \ref{tab:s-samplers} reports the minimum and the median ESS over the $1{,}800$ latent states, the minimum ESS per second over the latent states and the minimum ESS over the parameters of the model.

The three samplers were run one after another on an otherwise idle machine, with a single chain each and the same seed, and they use the same updates of the parameters, described in Section \ref{sec:s-fc}, including the translation of the age profile and the non-centred moves of the level and of the gap.

In terms of the minimum ESS per second over the latent states, GI-MALA with the exact preconditioner is about $10$ times more efficient than GI-MALA with the isotropic preconditioner and about $30$ times more efficient than aGrad. Its median ESS over the latent states equals the number of retained samples. The isotropic preconditioner fails because the curvature $n^s_{zt}p^s_{zt}(1-p^s_{zt})$ of the binomial likelihood varies by two orders of magnitude across ages. A single value $\bar w_{\x}$ overstates the curvature at young ages, where deaths are rare, and understates it at old ages, so that the step size has to be reduced until the proposal is acceptable for the worst scaled coordinates; after the burn-in period the step size of the isotropic version is $\gamma=0.0651$, against $\gamma=0.732$ for the exact preconditioner. The auxiliary gradient-based sampler also scales the likelihood term isotropically, through the single step size of its auxiliary variable, which may explain why it behaves similarly. The exact preconditioner also gives the largest minimum ESS over the parameters of the model, $217$ against $53$ for the isotropic preconditioner and $60$ for aGrad.

\begin{table}[ht]
\caption{\label{tab:s-samplers}Computational comparison of the samplers for the latent field: England and Wales, 1983--1992, ages $0$--$89$, full model, $20{,}000$ iterations of which a third were burn-in, and $1{,}025$ retained samples. The columns give the computing time, the acceptance rate, the step size $\gamma$ after the burn-in period, the minimum and the median ESS over the $1{,}800$ latent states, the minimum ESS per second over the latent states, and the minimum ESS over the parameters. One chain for each sampler, run on an otherwise idle machine.}
\centering
\resizebox{\textwidth}{!}{\begin{tabular}{lccccccc}
\toprule
Sampler & Time (s) & Acceptance & $\gamma$ & \multicolumn{2}{c}{ESS, latent} & ESS/s, latent & ESS, parameters\\
\cmidrule(lr){5-6}
 & & & & min & median & min & min\\
\midrule
GI-MALA, exact preconditioner & 168 & 0.79 & 0.732 & 353 & 1025 & 2.10 & 217\\
GI-MALA, isotropic preconditioner & 121 & 0.81 & 0.0651 & 26 & 182 & 0.22 & 53\\
aGrad \citep{titsias2018auxiliary} & 111 & 0.54 & -- & 8 & 79 & 0.07 & 60\\
\bottomrule
\end{tabular}
}
\end{table}

\section{Drawing from the predictive distribution}
\label{sec:s-forecast}

For the residual level, let $\tilde{\bm{K}}_\ell$ be $\bm{K}_\ell$ defined on the extended lattice with $T+k$ years. Since $\tilde{\bm{K}}_\ell$ only links neighbouring years, the block that links the past to the future is $\tilde{\bm{K}}_{\ell,21}=-(2-\rho_\ell)\,\bm{I}_A\otimes\bm{e}_1\bm{e}_T'$, where $\bm{e}_1\in\R^k$ and $\bm{e}_T\in\R^T$ are unit vectors, and the future block is
\begin{equation*}
\tilde{\bm{K}}_{\ell,22}=\rho_\ell\bm{R}_A\otimes\bm{I}_k+(2-\rho_\ell)\bm{I}_A\otimes\bm{F}_k,
\end{equation*}
where $\bm{F}_k$ is the $k\times k$ lower-right block of $\bm{R}_{T+k}$, a tridiagonal matrix with diagonal $(2,\ldots,2,1)$ and off-diagonal elements $-1$. After the transformation $\bm{V}_A'$ in the age direction, $\tilde{\bm{K}}_{\ell,22}$ becomes block diagonal with the tridiagonal blocks $\rho_\ell\lambda^{(A)}_i\bm{I}_k+(2-\rho_\ell)\bm{F}_k$, $i=0,\ldots,\omega$. For the gap the blocks are $\rho_g\lambda^{(A)}_i\bm{I}_k+(2-\rho_g)(\bm{F}_k+\kappa_g\bm{I}_k)$. For every sample of $(\x,\theta)$ from the posterior distribution we proceed as follows.
\begin{enumerate}
\item Draw $\phi\sim\Beta(a_\phi,b_\phi)$ and construct the future means $\mu^*_{\ell,z,T+h}=\alpha_z+\beta_z(T+h-\bar t)$ and $\mu^*_{g,z,T+h}=\gamma_z+\delta_zD_h$, with $D_h$ given by equation \eqref{eq:damped}.
\item Transform $\bm{\eta}_{\cdot T}$ and $\bm{\xi}_{\cdot T}$, the residual surfaces of the last year of the data, with $\bm{V}_A'$. For each $i$, solve the tridiagonal system for the conditional mean and draw from the conditional distribution \eqref{eq:condeta} through the Cholesky factor of the $k\times k$ tridiagonal block; transform back with $\bm{V}_A$.
\item Set $\bm{\ell}^*=\bm{\mu}^*_\ell+\bm{\eta}^*$, $\bm{g}^*=\bm{\mu}^*_g+\bm{\xi}^*$, $x^{F*}=\ell^*-g^*/2$ and $x^{M*}=\ell^*+g^*/2$, and invert the logit transformation to obtain $p^{F*}_{z,T+h}$ and $p^{M*}_{z,T+h}$ for all $z$ and $h$.
\item Compute the functionals of Section \ref{sec:econ} of the main paper from the future death probabilities. When the scores of Section \ref{sec:scores} are needed, draw the future numbers of deaths from $\mathrm{Bin}(n^s_{z,T+h},p^{s*}_{z,T+h})$.
\end{enumerate}
Each draw costs $O(Ak)$ operations after the cosine transforms of step 2.

\subsection*{The forecasting model and the forecast length}
The prior on $T$ years defined by equation \eqref{eq:Ql} of the main paper is not the marginal distribution of the same prior on $T+k$ years. Following \citet{alexopoulos2019bayesian}, we regard the prior on the extended lattice, conditional on the past, as the forecasting model. The forecasts are therefore defined by a finite-lattice rule, and their distribution at a fixed horizon $h$ can depend on the forecast length $k$. An alternative is to fit the model on the extended lattice and to treat the future cells as missing. This gives forecasts that are consistent with a single joint model, but it requires a separate fit for every forecast length $k$, and we do not pursue it here.

After the transformation $\bm{V}_A'$, the component $i$ of $\bm{\xi}^*$ has the tridiagonal precision matrix $\tau_g(2-\rho_g)(c^g_i\bm{I}_k+\bm{F}_k)$, with $c^g_i=\rho_g\lambda^{(A)}_i/(2-\rho_g)+\kappa_g$. The component $i$ of $\bm{\eta}^*$ has precision $\tau_\ell(2-\rho_\ell)(c^\ell_i\bm{I}_k+\bm{F}_k)$ with $c^\ell_i=\rho_\ell\lambda^{(A)}_i/(2-\rho_\ell)$. Both are linked to the past only through component $i$ of the last year of the data, and below $c_i$ stands for $c^g_i$ or $c^\ell_i$. Let $r(c)=1+c/2-(c+c^2/4)^{1/2}$, as in equation \eqref{eq:ar}, so that $r+1/r=2+c$. On an unbounded lattice, $k\to\infty$, the conditional distribution of such a component given the past is that of the first-order autoregression $v_{T+h}=r(c_i)v_{T+h-1}+\epsilon_{T+h}$ started from its value in year $T$, with innovation variance $r(c_i)/\{\tau(2-\rho)\}$, where $(\tau,\rho)$ is $(\tau_g,\rho_g)$ or $(\tau_\ell,\rho_\ell)$. Equivalently, the marginal distribution of the first $k$ future years has the precision matrix $\tau(2-\rho)(c_i\bm{I}_k+\bm{F}_k)$, except that its last diagonal element is $\tau(2-\rho)/r(c_i)$ instead of $\tau(2-\rho)(1+c_i)$. For $c_i=0$ the two coincide. This is the component of $\bm{\eta}$ that is constant across ages, a random walk in time, and its forecasts do not depend on $k$. For $c_i>0$ the last year of the finite lattice has a smaller precision. The conditional variance at horizon $h$, and the weight of the last year of the data in the conditional mean, are therefore larger when $h$ is close to $k$. The effect decays geometrically with $k-h$, and slowly when $c_i$ is small, as for the component of $\bm{\xi}$ that is constant across ages, for which $c^g_0=\kappa_g$. The top panel of Table \ref{tab:s-klength} gives the ratio of the conditional variance at horizon $h$ to its limit as $k\to\infty$, for $k=h$ and $k=h+5$; the ratio of the weights of the last year of the data is the same.

The forecast length is $k=\min(20,2019-T_0)$ in the evaluation, so $k=20$ for the origins up to 1999 and $k=h$ for one origin at each horizon $h<20$. It is $k=55$ in the application. To assess the effect on the evaluated quantities, we refitted the full model at two origins of the evaluation with its data, settings and seeds: England and Wales with $W=20$ and Denmark with $W=10$, both with $T_0=1999$. From the same posterior draws, we computed the forecasts of the aggregates of Section \ref{sec:scores} of the main paper with $k=h$, $k=20$ and $k=150$, each from four sets of about $1{,}000$ predictive draws. With $k=20$, as in the evaluation for these origins, the widths of the $95\%$ intervals at $h=1,5,10,15,20$ were within $5\%$ of those with $k=150$, which is within the Monte Carlo error, and the predictive means differed by at most $0.08$ predictive standard deviations. With $k=h$ (bottom panel of Table \ref{tab:s-klength}) the widths were within $6\%$. The largest differences in the means were for England and Wales at $h\leq5$: the predictive mean of the gap in $e_{65}$ was $0.02$ years lower at $h=1$ and $0.04$ years lower at $h=5$, about a quarter of a predictive standard deviation, and that of the transfer was lower by $0.03$ to $0.05$ percentage points, about $0.3$ standard deviations. For Denmark the differences were at most $0.03$ standard deviations. In the application $k=55$, and the quantities discussed in Section \ref{sec:econ} of the main paper are at horizons of at most $41$ years, apart from the oldest ages of the cohorts aged $65$ in 2040, which carry little weight. The same rule on an unbounded lattice is available in closed form, through the autoregressions above, and is cheaper to draw from, if forecasts that do not depend on $k$ are preferred.

\begin{table}[!htbp]
\centering
\caption{\label{tab:s-klength}Dependence of the forecasts on the forecast length $k$. Top: ratio of the conditional variance at horizon $h$ of a component of the residual surfaces with $c_i=c$ to its limit as $k\to\infty$, for $k=h$ and $k=h+5$; $c=0$ is the component of the level that is constant across ages, and $c=0.005$ is close to the posterior median of $\kappa_g$, that is to the component of the gap that is constant across ages. Bottom: ratio of the widths of the $95\%$ prediction intervals of the aggregates of the evaluation with $k=h$ to those with $k=150$, and, in parentheses, the difference of the predictive means in units of the predictive standard deviation with $k=150$, from refits of the full model at origin 1999 with the data, settings and seeds of the evaluation, with $\phi=0.9$.}
\resizebox{\textwidth}{!}{\begin{tabular}{ll*{5}{c}}
\toprule
 & & $h=1$ & $h=5$ & $h=10$ & $h=15$ & $h=20$\\
\midrule
\multicolumn{7}{l}{\emph{Ratio of the conditional variance at horizon $h$ to its limit as $k\to\infty$}}\\
$c=0$ & $k=h$ & 1.00 & 1.00 & 1.00 & 1.00 & 1.00\\
 & $k=h+5$ & 1.00 & 1.00 & 1.00 & 1.00 & 1.00\\
$c=0.005$ & $k=h$ & 1.07 & 1.32 & 1.57 & 1.74 & 1.83\\
 & $k=h+5$ & 1.04 & 1.19 & 1.31 & 1.38 & 1.42\\
$c=0.03$ & $k=h$ & 1.15 & 1.60 & 1.79 & 1.83 & 1.84\\
 & $k=h+5$ & 1.04 & 1.12 & 1.14 & 1.15 & 1.15\\
$c=0.3$ & $k=h$ & 1.32 & 1.58 & 1.58 & 1.58 & 1.58\\
 & $k=h+5$ & 1.00 & 1.00 & 1.00 & 1.00 & 1.00\\
\midrule
\multicolumn{7}{l}{\emph{Aggregates with $k=h$ against $k=150$, England and Wales, $W=20$}}\\
$e^F_{65}$ & & 0.98 (-0.01) & 0.99 (-0.03) & 0.97 (+0.01) & 0.97 (+0.02) & 0.97 (+0.01)\\
$e^M_{65}$ & & 0.97 (+0.18) & 0.95 (+0.13) & 0.94 (+0.07) & 0.94 (+0.05) & 0.98 (+0.04)\\
gap in $e_{65}$ & & 1.02 (-0.25) & 0.99 (-0.27) & 0.99 (-0.09) & 1.02 (-0.05) & 1.02 (-0.05)\\
$\ddot a^U_{65}$ & & 1.01 (+0.20) & 0.95 (+0.14) & 0.97 (+0.06) & 0.96 (+0.05) & 0.99 (+0.04)\\
transfer & & 1.00 (-0.29) & 0.95 (-0.27) & 0.97 (-0.14) & 0.99 (-0.10) & 0.98 (-0.08)\\
\midrule
\multicolumn{7}{l}{\emph{Aggregates with $k=h$ against $k=150$, Denmark, $W=10$}}\\
$e^F_{65}$ & & 1.00 (-0.01) & 1.00 (-0.01) & 1.01 (0.00) & 0.99 (0.00) & 1.02 (+0.01)\\
$e^M_{65}$ & & 0.99 (+0.01) & 1.01 (0.00) & 1.00 (0.00) & 0.99 (0.00) & 1.01 (+0.01)\\
gap in $e_{65}$ & & 0.99 (-0.03) & 0.98 (-0.02) & 1.02 (+0.01) & 1.01 (+0.01) & 1.03 (+0.01)\\
$\ddot a^U_{65}$ & & 1.00 (+0.02) & 1.00 (0.00) & 1.01 (0.00) & 0.99 (0.00) & 1.04 (+0.01)\\
transfer & & 1.02 (-0.03) & 0.99 (-0.01) & 0.99 (0.00) & 1.00 (+0.01) & 0.98 (-0.01)\\
\bottomrule
\end{tabular}
}
\end{table}

\section{Proof of Proposition \ref{prop:coherent}}
\label{sec:s-proof}

Let $\tilde{\bm{Q}}_g=\tau_g\tilde{\bm{K}}_g$ be the precision matrix of $(\bm{\xi}',\bm{\xi}^{*\prime})'$ on the extended lattice. Since $\bm{R}_A$ and $\bm{R}_{T+k}$ are positive semi-definite,
\begin{equation*}
\tilde{\bm{Q}}_g=\tau_g\left\{\rho_g\bm{R}_A\otimes\bm{I}_{T+k}+(2-\rho_g)\bm{I}_A\otimes\bm{R}_{T+k}\right\}+\tau_g(2-\rho_g)\kappa_g\bm{I}\succeq\tau_g(2-\rho_g)\kappa_g\bm{I},
\end{equation*}
where $\succeq$ denotes the ordering of symmetric matrices. Every principal submatrix inherits this bound, so $\tilde{\bm{Q}}_{g,22}\succeq\tau_g(2-\rho_g)\kappa_g\bm{I}$ and hence $\tilde{\bm{Q}}_{g,22}^{-1}\preceq\{\tau_g(2-\rho_g)\kappa_g\}^{-1}\bm{I}$. The conditional covariance matrix of $\bm{\xi}^*$ given $\bm{\xi}$ is $\tilde{\bm{Q}}_{g,22}^{-1}$, and its diagonal elements are bounded by the same constant, which gives the first inequality. For the conditional mean, $\E(\bm{\xi}^*\mid\bm{\xi},\theta)=-\tilde{\bm{Q}}_{g,22}^{-1}\tilde{\bm{Q}}_{g,21}\bm{\xi}$, and by Section \ref{sec:s-forecast} the vector $\tilde{\bm{Q}}_{g,21}\bm{\xi}$ is non-zero only in the first future year, where it equals $-\tau_g(2-\rho_g)\bm{\xi}_{\cdot T}$. Therefore
\begin{equation*}
\|\E(\bm{\xi}^*\mid\bm{\xi},\theta)\|\leq\|\tilde{\bm{Q}}_{g,22}^{-1}\|\,\tau_g(2-\rho_g)\|\bm{\xi}_{\cdot T}\|\leq\frac{\|\bm{\xi}_{\cdot T}\|}{\kappa_g}.
\end{equation*}
These bounds do not depend on $h$ or $k$. Given $(\x,\theta)$, the forecast gap is $g^*_{z,T+h}=\gamma_z+\delta_zD_h+\xi^*_{z,T+h}$, and $|D_h|\leq|T-\bar t|+\phi/(1-\phi)$ for every $h$, so its conditional mean and variance are bounded uniformly in $h$.

For the convergence of the mean, consider the component $i$ of the conditional mean in the cosine basis of ages. It solves a $k\times k$ tridiagonal system whose matrix $\bm{M}_i=\tau_g\{\rho_g\lambda^{(A)}_i\bm{I}_k+(2-\rho_g)(\bm{F}_k+\kappa_g\bm{I}_k)\}$ is symmetric, positive definite and strictly diagonally dominant, with margin at least $\tau_g(2-\rho_g)\kappa_g$, and whose right-hand side is non-zero only in its first element. The eigenvalues of $\bm{M}_i$ lie in an interval $[\lambda_{\min},\lambda_{\max}]$ with $\lambda_{\min}\geq\tau_g(2-\rho_g)\kappa_g$ and $\lambda_{\max}\leq\tau_g\{4\rho_g+(2-\rho_g)(4+\kappa_g)\}$, which do not depend on $k$. By the result of \citet{demko1984decay} on the inverses of band matrices, the elements of $\bm{M}_i^{-1}$ decay geometrically away from the diagonal, $|(\bm{M}_i^{-1})_{h1}|\leq C\varrho^{h-1}$, with $\varrho=\{(\lambda_{\max}/\lambda_{\min})^{1/2}-1\}/\{(\lambda_{\max}/\lambda_{\min})^{1/2}+1\}<1$, and a constant $C$ that depends only on $\lambda_{\min}$ and $\lambda_{\max}$. Hence $\E(\xi^*_{z,T+h}\mid\bm{\xi},\theta)\to0$ as $h\to\infty$, uniformly in $k\geq h$, and the mean of $g^*_{z,T+h}$ converges to $\gamma_z+\delta_z\{(T-\bar t)+\phi/(1-\phi)\}$. $\square$

\section{Stochastic clocks for the level and the gap}
\label{sec:s-clock}

To check whether the linear trends of the level and of the gap make the prediction intervals too narrow, we consider two variants in which these trends act on period indices, or clocks, whose speed varies from year to year.

\subsection*{A clock for the level}
In the first variant the improvement rates act on a period index, as in the model of \citet{lee1992modeling}, rather than on calendar time:
\begin{equation}\label{eq:s-clock}
\mu_{\ell,zt}=\alpha_z+\beta_zs_t,\qquad s_t=(t-\bar t)+\zeta_t,
\end{equation}
where the period effect $\bm{\zeta}$, common to all ages and to both sexes, follows a second-order random walk with standard deviation $\sigma_\zeta$ and structure matrix $\bm{S}_T$, subject to $\one{T}'\bm{\zeta}=\bm{c}'\bm{\zeta}=0$ with $\bm{c}$ as in Section \ref{sec:s-fc}. The constraints prevent $\bm{\zeta}$ from being absorbed by $\bm{\alpha}$ or rescaling $\bm{\beta}$, and make its prior proper on a subspace of dimension $T-2$. Since $\bm{c}'\bm{\zeta}=0$, the clock $s_t$ runs on average at the speed of calendar time, so that $\beta_z$ remains the average annual rate of improvement, and $\sigma_\zeta$ is the standard deviation of the annual changes of its speed $1+\zeta_t-\zeta_{t-1}$; $\sigma_\zeta=0$ gives the linear drift of the main paper. For $\sigma_\zeta$ we use the penalized complexity prior of \citet{simpson2017penalising}, an exponential distribution with $P(\sigma_\zeta>0.1)=0.05$, which shrinks the variant towards the linear drift.

The MCMC algorithm is extended by two steps. Given the other parameters, $\bm{\zeta}=\bm{U}\bm{w}$, where the columns of $\bm{U}$ form an orthonormal basis of the constrained subspace and $\bm{w}$ has a Gaussian full conditional distribution with precision matrix $\bm{U}'\bm{P}_\zeta\bm{U}$, $\bm{P}_\zeta=\tau_\ell\{\rho_\ell(\bm{\beta}'\bm{R}_A\bm{\beta})\bm{I}_T+(2-\rho_\ell)(\bm{\beta}'\bm{\beta})\bm{R}_T\}+\sigma_\zeta^{-2}\bm{S}_T$, and $\sigma_\zeta$ is updated by a random walk MH step on $\log\sigma_\zeta$. The full conditional distributions of $\bm{\alpha}$ and $\bm{\beta}$ keep their form, with $\bm{c}$ replaced by $\bm{s}=\bm{c}+\bm{\zeta}$. For the forecasts, $\bm{\zeta}$ is continued by the recursion of the random walk, so that the clock keeps the speed of the last year of the data, with a variance that grows as $h^3$. Since the term $\beta_z\zeta_{T+h}$ is common to all ages, it adds to the uncertainty of life expectancies and annuity factors a component that does not cancel over ages. The gap does not depend on $\bm{\zeta}$, so that Proposition \ref{prop:coherent} still holds.

Fitted at every origin of the evaluation with $W=20$, the variant has a mean CRPS within $3\%$ of that of the full model up to $h=5$ and higher by $4\%$ to $10\%$ at $h\geq10$, with no significant difference (Table \ref{tab:s-variants}). Its intervals are wider, so that its log score and coverage are better at long horizons. For men at $h=20$ its $80\%$ intervals of the deaths cover $0.44$ of the cells, against $0.38$ for the full model, and its $95\%$ intervals of $e_{65}$ and of the period annuity factor at age $65$ cover $0.57$ and $0.43$, against $0.39$ and $0.24$, with an interval score for $e_{65}$ of $20.68$ against $24.95$. A stochastic trend thus improves the calibration of the aggregates for men at long horizons, but their coverage remains well below the nominal level. For the gap and the transfer implied by unisex pricing (Section \ref{sec:s-joint}) the interval scores of the variant are within $5\%$ of those of the full model, with no significant difference, while the coverage of the unisex factor at $h=20$ rises from $0.35$ to $0.51$ with $W=20$, again through the level.

\subsection*{A clock for the gap}
In the second variant the term $t-\bar t$ in the mean of the gap \eqref{eq:gap} is replaced by a clock $s^g_t=(t-\bar t)+\nu_t$, so that $\mu_{g,zt}=\gamma_z+\delta_zs^g_t$, where $\bm{\nu}$ follows a second-order random walk with standard deviation $\sigma_\nu$, under the same constraints and the same penalized complexity prior as $\bm{\zeta}$, $P(\sigma_\nu>0.1)=0.05$. The trend of the gap keeps its age pattern, while its speed $v_t=1+\nu_t-\nu_{t-1}$ varies over time. Given the other parameters, $\bm{\nu}$ has a Gaussian full conditional distribution and is drawn in the constrained basis as $\bm{\zeta}$, and $\sigma_\nu$ is updated by a random walk MH step on $\log\sigma_\nu$. In the forecasts the speed continues as a random walk and its contributions are damped as in \eqref{eq:damped}, so that $D_h=s^g_T+\sum_{j=1}^{h}\phi^jv_{T+j}$. For $\phi<1$ the mean and variance of the forecast gap remain bounded, so that Proposition \ref{prop:coherent} still holds, and for $\phi=1$ the variance of $D_h$ grows as $h^3$.

The specification of this variant, the measures on which both clocks are scored on the joint quantities of Section \ref{sec:s-joint}, and the rule that all these results are reported were fixed before any of the scores was computed. Fitted at every origin, the variant has a mean CRPS within $2\%$ of that of the full model (Table \ref{tab:s-variants}), and interval scores for $e_{65}$ and the annuity factor within $4\%$. For the gap and the transfer its interval scores are $2\%$ to $9\%$ lower with $W=20$, not significantly, and the coverage at $h=20$ rises from $0.15$ to $0.23$ for the gap and from $0.12$ to $0.17$ for the transfer (Tables \ref{tab:s-gap20} and \ref{tab:s-joint20}); with $W=10$ there is no gain. These small gains come from the real-time choice of $\phi=1$, made at $47\%$ and $41\%$ of the origins with $W=10$ and $W=20$, against $34\%$ and $24\%$ for the full model, rather than from better centred forecasts, since the gap is still over-predicted at $h=20$ with $W=20$ by $1.20$ years, against $1.26$. The data say little about the clock: the posterior median of $\sigma_\nu$ is $0.024$, against a prior median of $0.023$, and its split $\hat R$ statistic exceeds $1.05$ in $16\%$ of the fits with $W=20$. Neither clock therefore removes the long-horizon under-coverage of Section \ref{sec:oos} of the main paper, which comes from a bias common to all the models rather than from too little flexibility in the trends.

\section{Details of the forecast evaluation}
\label{sec:s-eval}

\subsection*{Real-time choice of the damping parameter}
At origin $T_0$ we select the value of $\phi$ with the largest total log score over all the earlier forecasts whose target years had been observed by $T_0$, that is over the forecasts made at origins $T_0'$ for horizons $h$ with $T_0'+h\leq T_0$, summed over sexes and ages. The value $\phi=1$, which gives $D_h=(T-\bar t)+h$, is included as the limiting case of a trend that continues. It corresponds to a linear trend in the gap, so the resulting forecasts are not coherent in the sense of Section \ref{sec:coherence} of the main paper unless $\bm{\delta}=\bm{0}$. For the full model it was selected at $34\%$ of the origins with $W=10$ and $24\%$ with $W=20$: with $W=10$ at $74\%$ of the origins for Denmark, $38\%$ for England and Wales, $29\%$ for Italy, $21\%$ for the Netherlands and $6\%$ for New Zealand, and with $W=20$ at $47\%$ for England and Wales and New Zealand, $24\%$ for Italy, and never for Denmark and the Netherlands. Drawing $\phi$ from the prior $\Beta(18,2)$ at every origin instead changes the mean CRPS of the full model by at most $6\%$, and the coverage of the $80\%$ intervals of the deaths and of the $95\%$ intervals of $e_{65}$ by at most $0.04$, at every horizon and in both windows. The chosen values are concentrated at the ends of the grid: $\phi=0.5$ at $41\%$ of the origins and $\phi=1$ at $29\%$.

\subsection*{Scoring rules}
The CRPS of the predictive distribution $F$ of the death probability, evaluated at the observed rate $q=d/n$, is $\mathrm{CRPS}(F,q)=\E_F|P-q|-\tfrac{1}{2}\E_F|P-P'|$, where $P$ and $P'$ are independent with distribution $F$, and we estimate it from the samples $p^{(i)}$. The interval score of \citet[equation 43]{gneiting2007strictly} rewards narrow intervals and penalizes, in proportion to the significance level, the observed rates that fall outside them. The proportion of observed rates that fall in the $95\%$ intervals of $p$ falls short of the nominal level even for calibrated forecasts, since $q$ differs from $p$ by binomial variation, and the shortfall is largest at short horizons, where the uncertainty about $p$ is small; for this reason we measure the coverage on the scale of the deaths, through the randomized PIT. Since the PIT values of different ages in the same target year are dependent, we use their histograms as a diagnostic rather than as the basis of a formal test. The log score of the counts gives large weight to the ages with many deaths, while the CRPS of the probabilities gives large weight to the old ages where the probabilities are high. The life expectancy $e_{65}$ of the evaluation is computed from the death probabilities at the ages $65$--$89$, with the closure of equation \eqref{eq:e} of the main paper applied at age $89$, since the fits of the evaluation use the ages $0$--$89$, and the annuity factor of the evaluation stops at age $89$ (see below). The observed values of these quantities are computed with the same functions and ages from the empirical probabilities $q=d/n$ of the target year. Every model, including the double-gap model, which is fitted to values of $e_{65}$ computed in the same way, is scored against them with the same definitions.

\subsection*{Tests of equal predictive accuracy}
For two competing models $1$ and $2$, a horizon $h$ and a score $S$, let $\Delta_{T_0}=\bar S_1(T_0)-\bar S_2(T_0)$ be the difference of the scores of the forecasts made at origin $T_0$ for one sex, averaged over ages and over the five populations, and let $\bar\Delta$ be the mean of the $n_o=n_o(h)$ differences. We test the hypothesis of equal expected scores with the statistic of \citet{diebold1995comparing},
\begin{equation*}
\mathrm{DM}=\frac{\bar\Delta}{(\hat V/n_o)^{1/2}},\qquad\hat V=\hat c_0+2\sum_{l=1}^{h-1}\left(1-\frac{l}{h}\right)\hat c_l,
\end{equation*}
where $\hat c_l$ is the sample autocovariance of the differences at lag $l$. The truncation at lag $h-1$ reflects the fact that the forecast errors at horizon $h$ of successive origins overlap, and are therefore serially correlated up to order $h-1$. Since the number of origins is small, we use the correction of \citet{harvey1997testing}, which multiplies $\mathrm{DM}$ by $\{(n_o+1-2h+h(h-1)/n_o)/n_o\}^{1/2}$ and compares the result with the Student $t$ distribution with $n_o-1$ degrees of freedom. As stressed by \citet{diebold2015comparing}, these tests compare the forecasts rather than the models that produced them, and with $n_o$ between $20$ and $34$ their power is limited, so we interpret them together with the average scores. We do not compute the statistic at $h=20$, where the $15$ origins are too few for the estimate $\hat V$ with $h-1=19$ autocovariances.

\subsection*{Competing models}
We fit the Lee-Carter (LC) model \citep{lee1992modeling} to each sex separately, with a binomial likelihood and the logit link, which was found appropriate by \citet{currie2016fitting} and was used for the comparisons of \citet{alexopoulos2019bayesian}. We use the R package StMoMo \citep{villegas2018stmomo}, with the initial exposures $n^s_{zt}$, and the period index is forecast as a random walk with drift. The uncertainty about its parameters is taken into account with the semiparametric bootstrap of \citet{brouhns2005bootstrapping}: we draw $200$ bootstrap samples and simulate $5$ paths of the period index for each of them, which gives $1{,}000$ samples from the predictive distribution. For Denmark with $W=10$ a bootstrap refit failed at two origins, and the affected draws, $0.2\%$ to $0.5\%$ of the $1{,}000$, were dropped.

The coherent model of \citet{li2005coherent} is applied on the logit scale, so that $x^s_{zt}=a^s_z+B_zK_t+b^s_zk^s_t$. The common factor $B_zK_t$ is obtained from an LC model fitted to the deaths and exposures of the two sexes combined, and $a^s_z$, $b^s_z$ and $k^s_t$ from an LC model fitted to each sex with $B_zK_t$ as an offset. Both fits are by maximum likelihood, with the binomial version of the unidimensional Newton method of \citet{brouhns2002poisson}. The common index $K_t$ is forecast as a random walk with drift and each index $k^s_t$ as a stationary first-order autoregression with zero mean, so that the forecasts of the two sexes do not diverge. The uncertainty about the parameters is taken into account with the same bootstrap as for the LC model, with $200$ bootstrap samples and $5$ simulated paths for each. As in the standard implementations of this model and of the product-ratio method, the forecasts start from the fitted rates of the last year of the window. For the aggregates we also report versions with the jump-off correction of \citet{lee2001evaluating}, which start from the observed rates: for each bootstrap fit, the forecast logits of the Li-Lee model are shifted by the difference between the observed logits of the death probabilities of the last year and their fitted values, and the simulated central rates of the product-ratio method are multiplied by the ratio of the observed to the fitted rates of the last year, with no correction where no deaths were observed. The corrected versions use the same random numbers as the uncorrected ones. Since they carry the sampling variation of one year into every forecast, they forecast single death probabilities less accurately: at $h=1$ the mean CRPS of the Li-Lee model rises from $1.07$--$1.23$ to $1.18$--$1.25$ times ours, and that of the product-ratio method from $1.06$--$1.24$ to $1.29$--$1.42$ times ours. Figure \ref{fig:eval} and Tables \ref{tab:s-scores20-f}--\ref{tab:s-dm10} therefore use the uncorrected versions.

For the product-ratio method of \citet{hyndman2013coherent} we use the implementation in the R package demography \citep{demography}. As in the examples of the package, the central death rates are first smoothed with the function \texttt{smooth.demogdata}, and the function \texttt{coherentfdm} is then applied with its default numbers of components, reduced to $T-1$ when the training window is too short for them; we simulate $1{,}000$ sample paths. The forecast central death rates $m^s_{zt}$ are converted to death probabilities by $p^s_{zt}=m^s_{zt}/(1+m^s_{zt}/2)$, which is consistent with the relation $n^s_{zt}\approx N^s_{zt}+d^s_{zt}/2$ between the initial and the central exposures of Section \ref{sec:data} of the main paper.

The single-sex GMRF models are run for $20{,}000$ iterations for each sex, with the first third as burn-in. For the two-sex model with the 2019-type level the largest split $\hat R$ statistic over the parameters was at most $1.22$ over the fits of the evaluation. Besides this model, we fitted four variants of our model at every origin: the common drift with the age profile, the clocks for the level and for the gap of Section \ref{sec:s-clock}, and the constant gap ($\bm{\delta}=\bm{0}$), with and without the age profile.

\subsection*{The double-gap model}
For the double-gap model of \citet{pascariu2018double} we use the function \texttt{DoubleGap} of the R package MortalityGaps \citep{pascariu2025mortalitygaps}, version 1.0.7, with $95\%$ prediction intervals from $1{,}000$ simulations. The model is fitted to the values of $e_{65}$, computed from the deaths and exposures at the ages $65$--$89$ with the closure at age $89$, of $42$ national populations of the HMD; sub-national series are excluded, and so is Belgium, whose file could not be read. The record female $e_{65}$ in each year is the maximum over these populations, computed from the data up to the forecast origin only. At each origin the model is fitted twice: to all the years from 1950, or from the first year available if later, to $T_0$, and to the training window of the other models. Countries with fewer than three years in the fitting period are dropped, since the model of the sex gap uses two lags, and since the prediction function of the package requires at least two forecast years, the forecasts for $h=1$ are taken from a two-year forecast. In the application of Section \ref{sec:econresults} of the main paper $e_{65}$ is computed from the ages up to $99$, with the closure at age $99$.

\subsection*{The sex gap in life expectancy}
The rolling evaluation stored the forecasts of $e_{65}$ for each sex separately. To score the gap $e^F_{65}-e^M_{65}$ we refitted the full model and the two-sex model with the 2019-type level at every origin, with the data, settings and random seeds of the evaluation, which reproduced the stored forecasts of $e^F_{65}$ and $e^M_{65}$ exactly, and computed the $95\%$ prediction interval of the gap from the joint posterior predictive samples, with $e_{65}$ computed as above and $\phi$ chosen in real time by the log score of the deaths. For the double-gap model the interval is that of its forecast of the sex gap. The single-sex GMRF models and the LC model forecast the two sexes independently, so that their predictive distribution of the gap is that of the difference of two independent variables. We approximate it by a normal distribution whose mean is the difference of the predictive medians and whose variance is the sum of the variances $(u-l)^2/3.92^2$ implied by the marginal $95\%$ intervals $(l,u)$, and we label these results ``approx.''. For the LC model the interval scores of Table \ref{tab:s-gap20} come instead from samples of the two sexes paired independently (see below), and only its mean errors in Table \ref{tab:s-gap-err} use the approximation. The same approximation applied to the marginal forecasts of the two-sex model, which pairs the two sexes as if they were independent, shows the effect of ignoring their dependence. The interval score is that of the $95\%$ interval, $(u-l)+40\{(l-y)_++(y-u)_+\}$ for the observed gap $y$, and the Diebold-Mariano tests are computed as above, with the interval score of the gap, averaged over the populations, in place of the CRPS.

\subsection*{Annuity factors and the joint quantities}
The annuity factor of the evaluation is the period annuity-due at $i=2\%$ at age $65$ in the target year, computed from the death probabilities at the ages $65$--$89$ with no payments beyond age $89$, and is scored for every model from the stored forecasts. For the unisex factor $\ddot a^U_{65}(0.4)=0.4\,\ddot a^F_{65}+0.6\,\ddot a^M_{65}$, the relative transfer $(\ddot a^U_{65}-\ddot a^M_{65})/\ddot a^M_{65}$ and the gap in $e_{65}$, which need joint samples of the two sexes, we refitted at every origin, with the data, settings and seeds of the evaluation, the full model, its two clock variants, the two-sex model with the 2019-type level, and the Li-Lee, product-ratio and LC models; the refits reproduced the stored scores of the annuity factor exactly. The samples of the two sexes of the LC model are paired independently, draw by draw, so that its intervals of the joint quantities, including the gap in Table \ref{tab:s-gap20}, are exact. The interval scores, coverage and Diebold-Mariano tests are computed as for the gap.

\section{Additional results}
\label{sec:s-results}

\subsection*{Posterior summaries}
Tables \ref{tab:s-posterior} and \ref{tab:s-posterior-recent} give the posterior summaries of the four versions of the model of Section \ref{sec:posterior} of the main paper for England and Wales, for the years 1983--1992 and 2000--2019. For each version and period we ran four chains of $20{,}000$ iterations, discarded the first third of each chain and kept every $13$th iteration, which gives $4{,}100$ samples; the split $\hat R$ statistic was at most $1.010$ for 1983--1992 and $1.013$ for 2000--2019, and the ESS at least $817$ and $416$. The two periods agree: without $\bm{\alpha}$ the posterior median of $\rho_\ell$ is close to zero, and with $\bm{\alpha}$ it is about $1.4$ for 1983--1992 and $1.8$ for 2000--2019. With the damped-trend gap the residual surface $\bm{\xi}$ reverts to zero faster than with a constant gap, as the lower values of $r(\kappa_g)$ show, since part of the persistence of the gap is explained by its trend.

\begin{table}[ht]
\caption{\label{tab:s-posterior}Posterior medians and $95\%$ credible intervals (in parentheses) of the parameters of four versions of the model, England and Wales, 1983--1992, ages $0$--$89$, from four chains with $1{,}025$ samples each. The last column is the two-sex model with the 2019-type level. The last row gives the range of the posterior medians of $\rho_\ell$ over the $15$ rolling ten-year windows from 1980--1989 to 1994--2003, from the fits of the forecast evaluation to the refreshed data.}
\centering
\resizebox{\textwidth}{!}{\begin{tabular}{lcccc}
\toprule
 & Without $\bm{\alpha}$, constant gap & With $\bm{\alpha}$, constant gap & With $\bm{\alpha}$, damped gap & Without $\bm{\alpha}$, damped gap, common drift\\
\midrule
$\rho_\ell$ & 0.00240 (0.00170, 0.00334) & 1.40 (1.16, 1.59) & 1.39 (1.16, 1.59) & 0.00284 (0.00200, 0.00393)\\
$\tau_\ell$ & 489 (416, 573) & 543 (451, 653) & 540 (451, 648) & 412 (355, 481)\\
$\rho_g$ & 1.82 (1.60, 1.93) & 1.82 (1.60, 1.92) & 1.28 (0.567, 1.76) & 1.28 (0.574, 1.75)\\
$\kappa_g$ & 0.00414 (0.000317, 0.0289) & 0.00368 (0.000318, 0.0260) & 0.0118 (0.000601, 0.540) & 0.0122 (0.000595, 0.426)\\
$r(\kappa_g)$ & 0.938 (0.844, 0.982) & 0.941 (0.851, 0.982) & 0.897 (0.487, 0.976) & 0.895 (0.526, 0.976)\\
$\tau_g$ & 2760 (1760, 4440) & 2770 (1750, 4390) & 4510 (2600, 7990) & 4540 (2580, 8110)\\
$\kappa_\beta/10^5$ & 4.55 (1.92, 9.07) & 4.87 (2.22, 9.42) & 4.84 (2.25, 9.66) & --\\
$\kappa_\gamma/10^3$ & 3.92 (2.32, 6.53) & 3.94 (2.31, 6.46) & 3.92 (2.35, 6.49) & 4.30 (2.51, 7.10)\\
$\kappa_\delta/10^5$ & -- & -- & 5.17 (2.44, 9.91) & 5.01 (2.31, 9.60)\\
$b\times10^2$ (common drift) & -- & -- & -- & -1.69 (-1.95, -1.42)\\
\midrule
$\rho_\ell$, 15 rolling windows & 0.00202--0.00267 & 1.16--1.52 & 1.17--1.51 & 0.0023--0.00322\\
\bottomrule
\end{tabular}
}
\end{table}

\begin{table}[ht]
\caption{\label{tab:s-posterior-recent}Posterior medians and $95\%$ credible intervals (in parentheses) of the parameters of the four versions of the model, England and Wales, 2000--2019, ages $0$--$89$, from four chains with $1{,}025$ samples each. The last column is the two-sex model with the 2019-type level.}
\centering
\resizebox{\textwidth}{!}{\begin{tabular}{lcccc}
\toprule
 & Without $\bm{\alpha}$, constant gap & With $\bm{\alpha}$, constant gap & With $\bm{\alpha}$, damped gap & Without $\bm{\alpha}$, damped gap, common drift\\
\midrule
$\rho_\ell$ & 0.000896 (0.000646, 0.00121) & 1.81 (1.72, 1.88) & 1.81 (1.73, 1.88) & 0.00100 (0.000719, 0.00136)\\
$\tau_\ell$ & 623 (553, 702) & 1060 (893, 1250) & 1060 (894, 1250) & 559 (500, 627)\\
$\rho_g$ & 1.74 (1.49, 1.89) & 1.66 (1.36, 1.84) & 1.55 (1.07, 1.83) & 1.71 (1.30, 1.91)\\
$\kappa_g$ & 0.00216 (0.000243, 0.0118) & 0.00191 (0.000216, 0.00979) & 0.00582 (0.000429, 0.0536) & 0.00636 (0.000461, 0.0537)\\
$r(\kappa_g)$ & 0.955 (0.897, 0.985) & 0.957 (0.906, 0.985) & 0.927 (0.794, 0.979) & 0.923 (0.794, 0.979)\\
$\tau_g$ & 2620 (1820, 4060) & 2540 (1810, 3790) & 3760 (2410, 6240) & 3980 (2480, 6860)\\
$\kappa_\beta/10^5$ & 6.75 (3.30, 12.3) & 9.81 (5.90, 16.0) & 9.98 (5.87, 16.2) & --\\
$\kappa_\gamma/10^3$ & 5.21 (3.08, 8.23) & 5.27 (3.13, 8.32) & 5.10 (3.08, 8.20) & 5.52 (3.29, 8.97)\\
$\kappa_\delta/10^5$ & -- & -- & 9.68 (5.40, 15.9) & 10.6 (6.37, 17.3)\\
$b\times10^2$ (common drift) & -- & -- & -- & -1.85 (-2.00, -1.70)\\
\bottomrule
\end{tabular}
}
\end{table}

\subsection*{Profile and trend of the gap}
\begin{figure}[ht]
\centering
\includegraphics[width=0.9\textwidth]{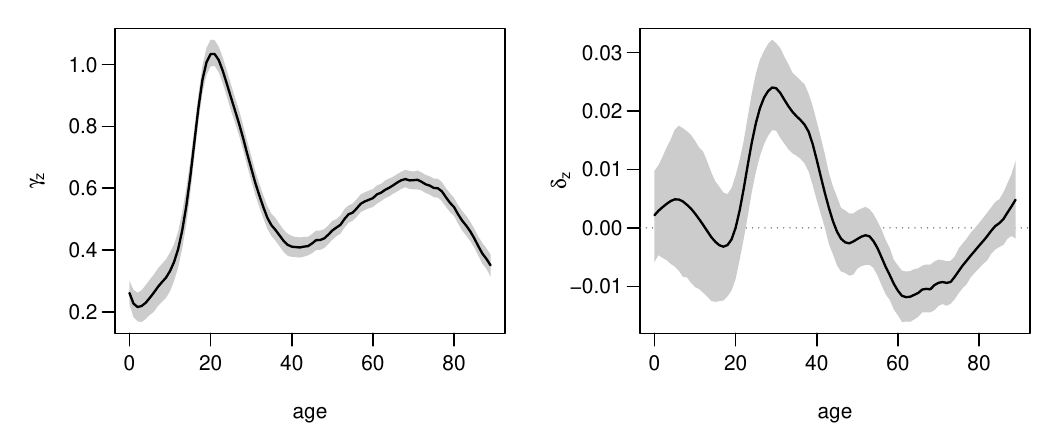}
\caption{\label{fig:s-profiles}Posterior means (lines) and $95\%$ credible bands (shaded) of the profile $\gamma_z$ and the trend $\delta_z$ of the gap, full model, England and Wales, 1983--1992.}
\end{figure}

Figure \ref{fig:s-profiles} shows the profile $\gamma_z$ and the trend $\delta_z$ of the gap under the full model for 1983--1992. The profile has its maximum around age $20$, where the excess mortality of young men is largest, and a second peak around age $70$. The trend is negative between the ages of about $55$ and $80$, where its $95\%$ band excludes zero, and positive between about $20$ and $45$.

\subsection*{Application to England and Wales}
For the application of Section \ref{sec:econresults} of the main paper we ran four chains of $10{,}000$ iterations of the full model, with a burn-in of one third and thinning $13$, which gives $2{,}048$ samples; the largest split $\hat R$ over the parameters was $1.013$ and the smallest ESS $294$. Under the two-sex model the predictive medians and $95\%$ intervals of $e_{65}$ in 2050 are $24.91$ $(23.43,26.34)$ years for women and $23.25$ $(21.75,24.71)$ years for men. The median of the gap declines from $2.01$ years in 2030 to $1.68$ years in 2050, with predictive standard deviations $0.13$ and $0.24$. Under the single-sex models the medians are $1.99$ and $1.28$ years, with standard deviations $0.53$ and $1.04$, and the $95\%$ interval of the gap reaches zero in the early 2040s. For the cohorts aged $65$ in 2040 the $95\%$ interval of the cohort gap is $(1.16,2.19)$ under the two-sex model and $(-1.23,3.81)$ under the single-sex models. The double-gap model, fitted to the years 1950--2019 with $e_{65}$ computed from the ages up to $99$, forecasts a gap of $2.45$ $(-0.64,5.41)$ years in 2050, with intervals six to seven times wider than those of the two-sex model.

For the cohorts aged $65$ in 2040 the relative transfer implied by unisex pricing is $2.2\%$ $(1.5\%,2.8\%)$ under the two-sex model and $1.6\%$ $(-1.2\%,4.5\%)$ under the independent models, which thus allow for a transfer from women to men. The same pattern holds for $i\in\{1\%,3\%\}$ and $w\in\{0.3,0.4,0.5,0.6\}$, with intervals of the transfer about four times narrower under the two-sex model; for $i=2\%$ the predictive mean of the transfer ranges from $2.4\%$ for $w=0.3$ to $4.8\%$ for $w=0.6$. Table \ref{tab:s-annuity} gives the annuity factors of the two sexes for the cohorts aged $65$ in 2020.

For the comparison in Table \ref{tab:annuity} of the main paper, the Li-Lee, product-ratio and LC models were fitted to the same data, with the ages $0$--$99$ and forecasts to 2074; the LC and Li-Lee models use $200$ bootstrap samples with $5$ paths each, and the product-ratio method $1{,}000$ simulated paths. For the cohorts aged $65$ in 2040 the $95\%$ intervals of the transfer are $1.34$ percentage points wide under our model, $1.43$ under the Li-Lee model and $0.65$ under the product-ratio method, against $5.66$ and $5.14$ under the independent single-sex GMRF and LC models, and the predictive means are $2.2\%$, $2.8\%$ and $3.0\%$ for the three coherent models. In 2060, under the rule of constant expected duration, the $95\%$ interval of the difference between the expected durations of retirement of women and men is $(0.81,1.73)$ years under our model, $(1.20,2.16)$ under the Li-Lee model and $(1.62,2.03)$ under the product-ratio method, against $(-0.93,2.59)$ under the LC model by sex. Started from the observed rates of 2019, the Li-Lee and product-ratio models give a gap in 2050 of $2.04$ $(1.56,2.46)$ and $2.17$ $(1.94,2.41)$ years, a transfer for the cohorts aged $65$ in 2020 of $3.73\%$ $(3.18\%,4.27\%)$ and $3.86\%$ $(3.58\%,4.13\%)$, with correlations $0.96$ and $0.98$ between the annuity factors of the two sexes, and a retirement age in 2060 of $71.1$ $(69.7,72.3)$ and $71.1$ $(70.0,72.1)$ years, almost the same values as in Table \ref{tab:annuity}, because the fitted and observed rates of 2019 were close.

\begin{table}[ht]
\caption{\label{tab:s-annuity}Posterior predictive means and $95\%$ prediction intervals of the annuity factors $\ddot a^F_{65,t}$, $\ddot a^M_{65,t}$ and $\ddot a^U_{65,t}(w)$ and of the relative transfer implied by unisex pricing, for the two-sex model and for independent single-sex models. England and Wales, cohorts aged $65$ in $t=2020$, forecasts made in 2019, $i=2\%$ and $w=0.4$.}
\centering
\resizebox{\textwidth}{!}{\begin{tabular}{lcccc}
\toprule
Model & $\ddot a^F_{65,t}$ & $\ddot a^M_{65,t}$ & $\ddot a^U_{65,t}(w)$ & $(\ddot a^U_{65,t}-\ddot a^M_{65,t})/\ddot a^M_{65,t}$\\
\midrule
Two-sex GMRF (this paper) & 18.49 (17.91, 19.03) & 17.13 (16.56, 17.67) & 17.67 (17.11, 18.20) & 3.2\% (2.7\%, 3.6\%)\\
Independent single-sex GMRF & 18.46 (17.90, 19.01) & 17.17 (16.65, 17.72) & 17.68 (17.29, 18.09) & 3.0\% (1.2\%, 4.9\%)\\
\bottomrule
\end{tabular}
}
\end{table}

Table \ref{tab:s-retire} gives, for 2030, 2040 and 2060, the predictive probability that each retirement rule raises the retirement age by at least one year above its value in 2019, which is $R_0=66$ for the rule of constant expected duration and $63.26$ for the one-third rule, and the expected durations of retirement of women and men at the common retirement age, $e^F_{R_t,t}$ and $e^M_{R_t,t}$, interpolated linearly between integer ages, and their difference. The base age $R_0=66$ corresponds to $e_{66,2019}=19.40$ years. Under the rule of constant expected duration the single-sex models give the $95\%$ interval $(70.1,72.8)$ for the retirement age in 2060, against $(69.6,73.3)$ under the two-sex model, and under the one-third rule the intervals of the two-sex model are $(63.8,65.0)$ in 2030 and $(65.7,68.1)$ in 2060. Under the first rule the difference between the durations of retirement of women and men narrows over time under the two-sex model, while under the single-sex models its interval includes zero from 2040 onwards.

\begin{table}[ht]
\caption{\label{tab:s-retire}Retirement rules: predictive probability that the rule raises the retirement age $R_t$ by at least one year above its value $R_{t_0}$ in $t_0=2019$, and predictive medians and $95\%$ prediction intervals (in parentheses) of the expected durations of retirement of women and men at age $R_t$ and of their difference, for the two-sex model and for independent single-sex models. England and Wales, forecasts made in 2019 from the training years 2000--2019.}
\centering
\resizebox{\textwidth}{!}{\begin{tabular}{llcccccc}
\toprule
Rule & Model & $t$ & $\Pr(R_t\ge R_{t_0}+1)$ & $e^F_{R_t,t}$ & $e^M_{R_t,t}$ & $e^F_{R_t,t}-e^M_{R_t,t}$\\
\midrule
Constant expected duration & Two-sex & 2030 & 0.95 & 20.31 (20.18, 20.43) & 18.43 (18.30, 18.56) & 1.88 (1.62, 2.13)\\
 &  & 2040 & 1.00 & 20.20 (20.01, 20.35) & 18.54 (18.38, 18.75) & 1.65 (1.26, 1.97)\\
 &  & 2060 & 1.00 & 20.05 (19.79, 20.23) & 18.70 (18.50, 18.98) & 1.35 (0.81, 1.73)\\
 & Single-sex & 2030 & 0.99 & 20.30 (19.81, 20.80) & 18.44 (17.91, 18.97) & 1.85 (0.84, 2.90)\\
 &  & 2040 & 1.00 & 20.11 (19.39, 20.84) & 18.64 (17.85, 19.41) & 1.47 (-0.03, 2.99)\\
 &  & 2060 & 1.00 & 19.82 (18.72, 20.93) & 18.94 (17.74, 20.13) & 0.88 (-1.41, 3.19)\\
\midrule
One third of adult life & Two-sex & 2030 & 0.68 & 23.20 (22.91, 23.50) & 21.16 (20.84, 21.47) & 2.04 (1.77, 2.30)\\
 &  & 2040 & 0.99 & 23.54 (23.09, 23.98) & 21.74 (21.27, 22.21) & 1.82 (1.40, 2.14)\\
 &  & 2060 & 1.00 & 24.17 (23.49, 24.82) & 22.69 (22.02, 23.39) & 1.50 (0.91, 1.89)\\
 & Single-sex & 2030 & 0.76 & 23.18 (22.64, 23.76) & 21.17 (20.60, 21.74) & 2.01 (0.99, 3.08)\\
 &  & 2040 & 1.00 & 23.44 (22.60, 24.28) & 21.84 (21.02, 22.67) & 1.61 (0.07, 3.16)\\
 &  & 2060 & 1.00 & 23.92 (22.67, 25.23) & 22.95 (21.71, 24.29) & 0.98 (-1.39, 3.33)\\
\bottomrule
\end{tabular}
}
\end{table}

\subsection*{COVID-19}
Table \ref{tab:s-covid-check20} shows that none of the models anticipated the pandemic. The worst year is 2022 rather than 2020, because the forecasts continued the improvement observed before the pandemic while the excess mortality persisted. In 2023 and the following years, which are observed for Italy, the Netherlands and Denmark, the coverage partly recovers, but the mean PIT at the ages $65$--$89$ remains above $0.8$. The nine models behave alike, and their differences are small compared with the shock.

Table \ref{tab:s-covid-refit} gives the forecasts of $e_{65}$ in 2030 from the model refitted to the $20$ years that end with the last year available. For England and Wales, Italy, the Netherlands and Denmark the refits lower the forecasts by $0.6$ to $2.0$ years whichever treatment of 2020 and 2021 is used, so that the revision is due mostly to the mortality observed after 2021 and to the more recent training window; for New Zealand, whose data end in 2021, the forecasts move up slightly. Including the pandemic years widens the intervals, and in 2040 the intervals for England and Wales and for Italy are $25\%$ to $38\%$ wider with these years included than with them excluded. The heavy-tailed level gives intervals close to those obtained with the years excluded and, in all five populations, the highest medians of the three treatments. Its weights absorb the shock: for England and Wales, the Netherlands and Italy the smallest posterior median of the weights is that of the change from 2019 to 2020, $0.03$, $0.03$ and $0.06$, and those of the change from 2020 to 2021 are between $0.09$ and $0.17$, while the median of the posterior medians of the other weights is between $0.87$ and $1.03$. The heavy-tailed level also downweights earlier shocks, with a posterior median of $0.12$ for the change from 2016 to 2017 in Italy, which reflects the severe winter of 2016--2017, and $0.33$ for the change from 2017 to 2018 in England and Wales. For Denmark and New Zealand, where the excess mortality of 2020 was small, no weight of the changes between 2019 and 2022 has a posterior median below $0.3$. The forecasts of the gap hardly depend on the treatment, since the shock was common to the two sexes and is absorbed by the level.

For Italy, the Netherlands and Denmark we also refitted the model at origin 2022 and scored the forecasts on the following years (Table \ref{tab:s-covid-oos}). The heavy-tailed level has the lowest mean CRPS in five of the six combinations of population and sex, the exception being Danish men, and the best or tied best log score in five. These comparisons rest on one to three years of data, but they suggest that the heavy-tailed level is a sensible default for training windows that contain the pandemic years.

\begin{table}[ht]
\caption{\label{tab:s-covid-check20}Forecasts made at origin 2019 from training windows of $20$ years, evaluated on the years from 2020 to the last year available: empirical coverage of the $95\%$ predictive intervals of the numbers of deaths, obtained from the randomized PIT, at the ages $0$--$89$ and $65$--$89$, and mean PIT at the ages $65$--$89$, by model, sex and year. The populations are England and Wales (data to 2022), New Zealand (2021), Italy (2023), the Netherlands (2024) and Denmark (2025), with equal weights, and the column 2023+ pools the years from 2023 onwards. For calibrated forecasts the coverage is $0.95$ and the mean PIT is $0.5$.}
\centering
\resizebox{\textwidth}{!}{\begin{tabular}{l*{8}{c}}
\toprule
 & \multicolumn{4}{c}{Females} & \multicolumn{4}{c}{Males}\\
\cmidrule(lr){2-5}\cmidrule(lr){6-9}
Model & 2020 & 2021 & 2022 & 2023+ & 2020 & 2021 & 2022 & 2023+\\
\midrule
\multicolumn{9}{l}{\emph{Coverage of the $95\%$ intervals, ages 0--89}}\\
Two-sex GMRF (this paper) & 0.74 & 0.74 & 0.69 & 0.80 & 0.67 & 0.63 & 0.59 & 0.74\\
Two-sex, 2019-type level, common drift & 0.74 & 0.74 & 0.74 & 0.83 & 0.68 & 0.61 & 0.62 & 0.80\\
Two-sex, age profile, constant gap & 0.73 & 0.74 & 0.67 & 0.77 & 0.66 & 0.64 & 0.65 & 0.80\\
Two-sex, 2019-type level, constant gap & 0.73 & 0.72 & 0.69 & 0.80 & 0.68 & 0.64 & 0.68 & 0.83\\
Single-sex GMRF with age profile & 0.72 & 0.73 & 0.67 & 0.78 & 0.66 & 0.63 & 0.62 & 0.74\\
GMRF of \citet{alexopoulos2019bayesian}, by sex & 0.74 & 0.74 & 0.73 & 0.87 & 0.66 & 0.61 & 0.63 & 0.79\\
Lee-Carter, by sex & 0.70 & 0.74 & 0.70 & 0.83 & 0.64 & 0.58 & 0.51 & 0.73\\
Li-Lee & 0.72 & 0.71 & 0.64 & 0.78 & 0.66 & 0.63 & 0.66 & 0.84\\
Product-ratio & 0.68 & 0.68 & 0.61 & 0.74 & 0.66 & 0.64 & 0.66 & 0.81\\
\midrule
\multicolumn{9}{l}{\emph{Coverage of the $95\%$ intervals, ages 65--89}}\\
Two-sex GMRF (this paper) & 0.38 & 0.52 & 0.34 & 0.60 & 0.38 & 0.45 & 0.36 & 0.64\\
Two-sex, 2019-type level, common drift & 0.42 & 0.49 & 0.43 & 0.64 & 0.40 & 0.38 & 0.38 & 0.74\\
Two-sex, age profile, constant gap & 0.39 & 0.54 & 0.36 & 0.59 & 0.38 & 0.46 & 0.43 & 0.75\\
Two-sex, 2019-type level, constant gap & 0.39 & 0.50 & 0.34 & 0.64 & 0.40 & 0.44 & 0.51 & 0.84\\
Single-sex GMRF with age profile & 0.38 & 0.50 & 0.30 & 0.58 & 0.38 & 0.46 & 0.39 & 0.66\\
GMRF of \citet{alexopoulos2019bayesian}, by sex & 0.42 & 0.50 & 0.41 & 0.70 & 0.41 & 0.38 & 0.41 & 0.71\\
Lee-Carter, by sex & 0.36 & 0.45 & 0.37 & 0.63 & 0.35 & 0.34 & 0.18 & 0.55\\
Li-Lee & 0.40 & 0.42 & 0.25 & 0.55 & 0.37 & 0.41 & 0.46 & 0.86\\
Product-ratio & 0.35 & 0.40 & 0.22 & 0.44 & 0.36 & 0.46 & 0.50 & 0.80\\
\midrule
\multicolumn{9}{l}{\emph{Mean PIT, ages 65--89}}\\
Two-sex GMRF (this paper) & 0.74 & 0.81 & 0.94 & 0.83 & 0.80 & 0.85 & 0.96 & 0.82\\
Two-sex, 2019-type level, common drift & 0.75 & 0.83 & 0.95 & 0.91 & 0.81 & 0.87 & 0.96 & 0.90\\
Two-sex, age profile, constant gap & 0.75 & 0.82 & 0.95 & 0.84 & 0.78 & 0.83 & 0.95 & 0.80\\
Two-sex, 2019-type level, constant gap & 0.76 & 0.85 & 0.96 & 0.86 & 0.79 & 0.85 & 0.94 & 0.81\\
Single-sex GMRF with age profile & 0.75 & 0.82 & 0.95 & 0.84 & 0.79 & 0.84 & 0.95 & 0.82\\
GMRF of \citet{alexopoulos2019bayesian}, by sex & 0.76 & 0.84 & 0.96 & 0.90 & 0.80 & 0.86 & 0.96 & 0.91\\
Lee-Carter, by sex & 0.76 & 0.83 & 0.95 & 0.84 & 0.78 & 0.85 & 0.98 & 0.83\\
Li-Lee & 0.75 & 0.84 & 0.96 & 0.86 & 0.74 & 0.80 & 0.94 & 0.75\\
Product-ratio & 0.71 & 0.80 & 0.96 & 0.86 & 0.71 & 0.77 & 0.93 & 0.74\\
\bottomrule
\end{tabular}
}
\end{table}

\begin{table}[ht]
\caption{\label{tab:s-covid-refit}Posterior predictive medians and $95\%$ prediction intervals of the period life expectancy at age $65$ in 2030 of women and men and of the gap $e^F_{65}-e^M_{65}$, from the forecast made at origin 2019 and from the full model refitted to the $20$ years that end with the last year available (in parentheses after each population), with the years 2020 and 2021 included, excluded (treated as missing) or included with the heavy-tailed level.}
\centering
\resizebox{\textwidth}{!}{\begin{tabular}{llcccc}
\toprule
Population (origin) & & Origin 2019 & Included & Excluded & Heavy-tailed\\
\midrule
England and Wales (2022) & $e^F_{65}$ & 24.37 (23.19, 25.83) & 23.04 (21.37, 24.73) & 23.25 (22.00, 24.58) & 23.69 (22.38, 25.18)\\
 & $e^M_{65}$ & 21.57 (20.52, 22.73) & 20.09 (18.66, 21.66) & 20.29 (19.29, 21.47) & 20.67 (19.61, 21.80)\\
 & gap & 2.81 (2.35, 3.39) & 2.92 (2.39, 3.54) & 2.94 (2.55, 3.42) & 3.02 (2.42, 3.66)\\
\addlinespace
New Zealand (2021) & $e^F_{65}$ & 24.24 (22.67, 25.98) & 24.82 (23.21, 26.73) & 24.41 (22.71, 26.33) & 24.91 (23.28, 26.77)\\
 & $e^M_{65}$ & 21.84 (20.50, 23.44) & 22.08 (20.71, 23.80) & 21.87 (20.40, 23.61) & 22.16 (20.79, 23.72)\\
 & gap & 2.39 (1.63, 3.21) & 2.73 (2.12, 3.50) & 2.49 (1.87, 3.26) & 2.75 (2.06, 3.48)\\
\addlinespace
Denmark (2025) & $e^F_{65}$ & 24.16 (22.96, 25.60) & 23.44 (22.40, 24.48) & 23.39 (22.31, 24.51) & 23.47 (22.51, 24.51)\\
 & $e^M_{65}$ & 20.78 (19.82, 21.92) & 19.94 (19.16, 20.73) & 19.94 (19.08, 20.79) & 19.97 (19.26, 20.80)\\
 & gap & 3.39 (2.82, 4.04) & 3.48 (3.10, 3.89) & 3.44 (3.05, 3.88) & 3.48 (3.08, 3.92)\\
\addlinespace
Netherlands (2024) & $e^F_{65}$ & 24.25 (23.06, 25.55) & 22.22 (21.17, 23.34) & 22.32 (21.43, 23.26) & 22.88 (22.07, 23.74)\\
 & $e^M_{65}$ & 21.45 (20.45, 22.48) & 19.92 (19.00, 20.89) & 20.06 (19.30, 20.90) & 20.43 (19.77, 21.12)\\
 & gap & 2.83 (2.22, 3.51) & 2.30 (1.71, 2.94) & 2.27 (1.86, 2.72) & 2.43 (1.88, 3.05)\\
\addlinespace
Italy (2023) & $e^F_{65}$ & 25.60 (23.71, 27.73) & 24.06 (22.25, 26.26) & 24.12 (22.68, 25.92) & 24.78 (23.48, 26.21)\\
 & $e^M_{65}$ & 21.60 (20.03, 23.29) & 20.40 (18.79, 22.19) & 20.57 (19.32, 22.00) & 20.98 (19.87, 22.18)\\
 & gap & 3.97 (3.46, 4.60) & 3.68 (3.03, 4.47) & 3.55 (3.15, 4.05) & 3.83 (3.14, 4.49)\\
\bottomrule
\end{tabular}
}
\end{table}

\begin{table}[ht]
\caption{\label{tab:s-covid-oos}Out-of-sample performance of the full model refitted at origin 2022 to the years 2003--2022 with the years 2020 and 2021 included, excluded (treated as missing) or included with the heavy-tailed level, evaluated on the years from 2023 to the last year available: mean CRPS of the death probabilities, mean log score of the deaths (LS) and empirical coverage of the central $80\%$ predictive intervals of the deaths, obtained from the randomized PIT, by population and sex. Larger values of LS are better.}
\centering
\resizebox{\textwidth}{!}{\begin{tabular}{ll*{9}{c}}
\toprule
 & & \multicolumn{3}{c}{CRPS ($\times10^4$)} & \multicolumn{3}{c}{LS} & \multicolumn{3}{c}{Coverage, $80\%$}\\
\cmidrule(lr){3-5}\cmidrule(lr){6-8}\cmidrule(lr){9-11}
Population & Sex & Included & Excluded & Heavy-tailed & Included & Excluded & Heavy-tailed & Included & Excluded & Heavy-tailed\\
\midrule
Denmark (2023--2025) & F & 5.38 & 5.54 & 5.31 & -3.51 & -3.53 & -3.50 & 0.73 & 0.73 & 0.75\\
 & M & 6.97 & 6.87 & 6.99 & -3.71 & -3.73 & -3.71 & 0.79 & 0.77 & 0.80\\
Netherlands (2023--2024) & F & 2.76 & 2.90 & 2.66 & -4.20 & -4.29 & -4.17 & 0.79 & 0.75 & 0.77\\
 & M & 3.80 & 3.45 & 3.25 & -4.25 & -4.24 & -4.20 & 0.87 & 0.86 & 0.84\\
Italy (2023) & F & 6.09 & 6.39 & 5.46 & -5.27 & -5.33 & -5.22 & 0.63 & 0.61 & 0.59\\
 & M & 10.68 & 10.15 & 9.81 & -5.80 & -5.75 & -5.91 & 0.57 & 0.59 & 0.50\\
\bottomrule
\end{tabular}
}
\end{table}

\subsection*{Forecast evaluation: further results}
\begin{figure}[ht]
\centering
\includegraphics[width=\textwidth]{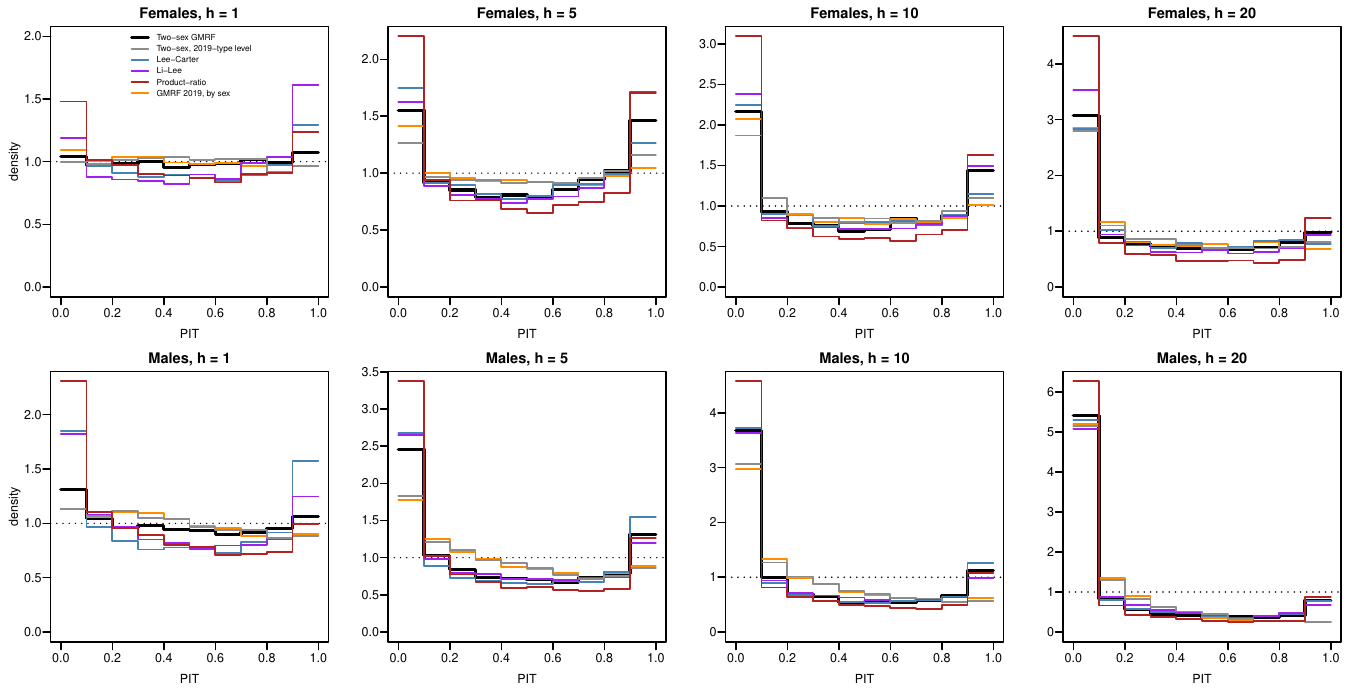}
\caption{\label{fig:s-pit}Histograms of the randomized PIT values of the observed numbers of deaths, by sex (rows) and horizon (columns), for training windows of $W=20$ years, pooled over the five populations: the two-sex GMRF model (black), the two-sex model with the 2019-type level (grey) and the competing models. The dotted line is the uniform density.}
\end{figure}

Tables \ref{tab:s-scores20-f} and \ref{tab:s-scores20-m} give the average scores of the competing models for training windows of $W=20$ years, Table \ref{tab:s-dm20} the Diebold-Mariano statistics for the CRPS of the two-sex model against each competing model, and Figure \ref{fig:s-pit} the PIT histograms; they are summarized in Section \ref{sec:oos} of the main paper. For women the 2019-type level is more accurate than our model at $h\geq10$, by $5\%$ to $15\%$, but not significantly. At $h=1$ the PIT values of the two-sex model are close to uniform; at $h=5$ both tails of the histograms are too heavy, and at $h\geq10$ all models have a large peak in the lowest bin, because they under-predicted the improvement of mortality between 1985 and 2019. With the age profile, the innovations of neighbouring ages are positively correlated, which is what calibrated intervals for aggregates such as $e_{65}$ require. Fitted to the training windows, the double-gap model has a higher interval score for $e_{65}$ than the two-sex model at $h\geq10$, except for men at $h\geq15$ with $W=20$.

Table \ref{tab:s-dm10} gives the Diebold-Mariano statistics for training windows of $W=10$ years; the average scores for $W=10$ are similar to those for $W=20$ and are not shown. Table \ref{tab:s-variants} gives the mean CRPS of the variants of the two-sex model relative to that of the full model, none of which changes the conclusions of the main paper for the death probabilities. For the aggregates the full model is not uniformly the best of our variants: with $W=20$, the variant with the age profile and a common drift has interval scores for the annuity factor at $h=20$ of $2.27$ for women and $13.18$ for men, against $4.42$ and $19.08$ for the full model, although the differences are not significant at $h\leq15$, and the clock for the level covers the annuity factor of men at $h=20$ in $0.43$ of the cases, against $0.24$.

\begin{table}[ht]
\caption{\label{tab:s-scores20-f}Out-of-sample performance of the competing models for women: mean log score of the deaths (LS, larger values are better), mean CRPS and mean interval score (IS) of the $95\%$ prediction intervals of the death probabilities, both evaluated at the observed rates, empirical coverage of the central $80\%$ predictive intervals of the numbers of deaths, obtained from the randomized PIT, and interval score and empirical coverage of the $95\%$ prediction intervals of the period life expectancy $e_{65}$, by horizon $h$. Training windows of $W=20$ years; averages over the ages $0$--$89$ and the forecast origins, pooled over the five populations with equal weights.}
\centering
\resizebox{0.95\textwidth}{!}{\begin{tabular}{llccccc}
\toprule
Measure & Model & $h=1$ & $h=5$ & $h=10$ & $h=15$ & $h=20$\\
\midrule
\multirow{7}{*}{LS} & Two-sex GMRF (this paper) & -4.26 & -4.73 & -5.19 & -5.60 & -5.77\\
 & Two-sex GMRF, 2019-type level, common drift & -4.28 & -4.61 & -4.90 & -5.11 & -5.27\\
 & GMRF of \citet{alexopoulos2019bayesian}, by sex & -4.31 & -4.62 & -4.94 & -5.18 & -5.27\\
 & Single-sex GMRF with age profile & -4.28 & -4.78 & -5.35 & -5.89 & -6.08\\
 & Lee-Carter, by sex & -4.49 & -4.94 & -5.66 & -6.56 & -7.13\\
 & Li-Lee & -4.51 & -4.86 & -5.38 & -5.94 & -6.40\\
 & Product-ratio & -4.39 & -5.11 & -6.43 & -8.18 & -10.36\\
\midrule
\multirow{7}{*}{CRPS ($\times10^4$)} & Two-sex GMRF (this paper) & 3.97 & 5.87 & 8.45 & 10.96 & 11.95\\
 & Two-sex GMRF, 2019-type level, common drift & 4.05 & 5.95 & 8.06 & 9.30 & 10.35\\
 & GMRF of \citet{alexopoulos2019bayesian}, by sex & 4.07 & 5.79 & 8.02 & 9.70 & 10.44\\
 & Single-sex GMRF with age profile & 4.02 & 6.22 & 9.22 & 11.80 & 12.27\\
 & Lee-Carter, by sex & 4.43 & 6.41 & 9.30 & 12.05 & 12.75\\
 & Li-Lee & 4.37 & 5.88 & 8.22 & 10.87 & 12.20\\
 & Product-ratio & 4.23 & 6.44 & 9.53 & 12.85 & 15.29\\
\midrule
\multirow{7}{*}{IS ($\times10^3$)} & Two-sex GMRF (this paper) & 4.49 & 6.42 & 10.46 & 13.75 & 14.54\\
 & Two-sex GMRF, 2019-type level, common drift & 4.75 & 5.52 & 7.38 & 9.00 & 9.73\\
 & GMRF of \citet{alexopoulos2019bayesian}, by sex & 4.81 & 5.68 & 8.43 & 10.50 & 10.54\\
 & Single-sex GMRF with age profile & 4.57 & 6.98 & 12.30 & 16.34 & 15.99\\
 & Lee-Carter, by sex & 6.46 & 7.77 & 13.30 & 18.42 & 18.23\\
 & Li-Lee & 6.26 & 6.96 & 11.29 & 16.30 & 17.88\\
 & Product-ratio & 6.21 & 10.59 & 19.22 & 29.94 & 37.41\\
\midrule
\multirow{7}{*}{Coverage, $80\%$} & Two-sex GMRF (this paper) & 0.79 & 0.70 & 0.64 & 0.59 & 0.60\\
 & Two-sex GMRF, 2019-type level, common drift & 0.80 & 0.76 & 0.70 & 0.66 & 0.64\\
 & GMRF of \citet{alexopoulos2019bayesian}, by sex & 0.79 & 0.75 & 0.69 & 0.65 & 0.65\\
 & Single-sex GMRF with age profile & 0.78 & 0.69 & 0.63 & 0.58 & 0.60\\
 & Lee-Carter, by sex & 0.72 & 0.70 & 0.66 & 0.63 & 0.64\\
 & Li-Lee & 0.72 & 0.67 & 0.61 & 0.57 & 0.55\\
 & Product-ratio & 0.73 & 0.61 & 0.53 & 0.46 & 0.43\\
\midrule
\multirow{9}{*}{$e_{65}$: IS} & Two-sex GMRF (this paper) & 1.58 & 2.68 & 4.88 & 7.16 & 7.10\\
 & Two-sex GMRF, 2019-type level, common drift & 3.14 & 6.41 & 8.86 & 9.37 & 10.28\\
 & GMRF of \citet{alexopoulos2019bayesian}, by sex & 3.41 & 6.76 & 10.81 & 13.65 & 13.63\\
 & Single-sex GMRF with age profile & 1.68 & 3.00 & 6.10 & 9.25 & 7.93\\
 & Lee-Carter, by sex & 1.87 & 3.70 & 8.07 & 12.90 & 10.85\\
 & Li-Lee & 1.91 & 2.76 & 5.70 & 9.62 & 9.21\\
 & Product-ratio & 1.90 & 5.06 & 11.41 & 19.69 & 24.95\\
 & Double-gap model, all years to $T_0$ & 1.46 & 2.28 & 3.42 & 3.99 & 4.39\\
 & Double-gap model, training window & 1.74 & 2.46 & 5.93 & 9.14 & 9.22\\
\midrule
\multirow{9}{*}{$e_{65}$: coverage, $95\%$} & Two-sex GMRF (this paper) & 0.86 & 0.87 & 0.83 & 0.76 & 0.84\\
 & Two-sex GMRF, 2019-type level, common drift & 0.57 & 0.53 & 0.58 & 0.63 & 0.65\\
 & GMRF of \citet{alexopoulos2019bayesian}, by sex & 0.54 & 0.46 & 0.48 & 0.55 & 0.56\\
 & Single-sex GMRF with age profile & 0.84 & 0.83 & 0.77 & 0.76 & 0.87\\
 & Lee-Carter, by sex & 0.82 & 0.84 & 0.76 & 0.74 & 0.87\\
 & Li-Lee & 0.82 & 0.85 & 0.80 & 0.75 & 0.81\\
 & Product-ratio & 0.78 & 0.61 & 0.59 & 0.42 & 0.39\\
 & Double-gap model, all years to $T_0$ & 0.91 & 0.96 & 0.95 & 0.98 & 0.99\\
 & Double-gap model, training window & 0.88 & 0.93 & 0.79 & 0.74 & 0.76\\
\bottomrule
\end{tabular}
}
\end{table}

\begin{table}[ht]
\caption{\label{tab:s-scores20-m}Out-of-sample performance of the competing models for men; measures as in Table \ref{tab:s-scores20-f}.}
\centering
\resizebox{0.95\textwidth}{!}{\begin{tabular}{llccccc}
\toprule
Measure & Model & $h=1$ & $h=5$ & $h=10$ & $h=15$ & $h=20$\\
\midrule
\multirow{7}{*}{LS} & Two-sex GMRF (this paper) & -4.61 & -5.57 & -6.76 & -8.23 & -9.43\\
 & Two-sex GMRF, 2019-type level, common drift & -4.57 & -5.07 & -5.56 & -6.13 & -6.54\\
 & GMRF of \citet{alexopoulos2019bayesian}, by sex & -4.59 & -5.07 & -5.46 & -5.90 & -6.35\\
 & Single-sex GMRF with age profile & -4.60 & -5.53 & -6.62 & -8.15 & -9.91\\
 & Lee-Carter, by sex & -5.09 & -6.30 & -8.35 & -11.99 & -18.86\\
 & Li-Lee & -4.88 & -5.72 & -7.03 & -9.24 & -11.90\\
 & Product-ratio & -4.87 & -6.71 & -10.88 & -17.71 & -26.14\\
\midrule
\multirow{7}{*}{CRPS ($\times10^4$)} & Two-sex GMRF (this paper) & 5.86 & 9.83 & 16.52 & 24.94 & 31.66\\
 & Two-sex GMRF, 2019-type level, common drift & 5.84 & 8.73 & 13.06 & 18.37 & 22.92\\
 & GMRF of \citet{alexopoulos2019bayesian}, by sex & 5.98 & 8.87 & 12.88 & 17.65 & 22.48\\
 & Single-sex GMRF with age profile & 5.85 & 9.75 & 16.67 & 26.42 & 36.49\\
 & Lee-Carter, by sex & 6.92 & 10.83 & 18.17 & 28.61 & 39.12\\
 & Li-Lee & 7.24 & 11.58 & 18.42 & 25.66 & 30.13\\
 & Product-ratio & 7.27 & 12.39 & 20.46 & 29.34 & 35.58\\
\midrule
\multirow{7}{*}{IS ($\times10^3$)} & Two-sex GMRF (this paper) & 6.51 & 11.53 & 23.35 & 40.18 & 51.60\\
 & Two-sex GMRF, 2019-type level, common drift & 6.54 & 8.65 & 14.02 & 21.65 & 27.68\\
 & GMRF of \citet{alexopoulos2019bayesian}, by sex & 6.53 & 8.51 & 12.40 & 18.84 & 25.83\\
 & Single-sex GMRF with age profile & 6.43 & 10.91 & 22.39 & 42.30 & 62.93\\
 & Lee-Carter, by sex & 12.27 & 18.43 & 36.13 & 65.62 & 97.27\\
 & Li-Lee & 10.27 & 16.90 & 31.91 & 48.82 & 57.29\\
 & Product-ratio & 11.71 & 24.92 & 49.82 & 79.91 & 100.42\\
\midrule
\multirow{7}{*}{Coverage, $80\%$} & Two-sex GMRF (this paper) & 0.76 & 0.62 & 0.52 & 0.43 & 0.38\\
 & Two-sex GMRF, 2019-type level, common drift & 0.80 & 0.73 & 0.64 & 0.52 & 0.46\\
 & GMRF of \citet{alexopoulos2019bayesian}, by sex & 0.80 & 0.73 & 0.64 & 0.53 & 0.46\\
 & Single-sex GMRF with age profile & 0.77 & 0.63 & 0.52 & 0.43 & 0.38\\
 & Lee-Carter, by sex & 0.66 & 0.58 & 0.50 & 0.42 & 0.39\\
 & Li-Lee & 0.69 & 0.61 & 0.54 & 0.46 & 0.42\\
 & Product-ratio & 0.67 & 0.54 & 0.44 & 0.33 & 0.29\\
\midrule
\multirow{9}{*}{$e_{65}$: IS} & Two-sex GMRF (this paper) & 1.23 & 3.96 & 10.59 & 19.88 & 24.95\\
 & Two-sex GMRF, 2019-type level, common drift & 2.44 & 6.57 & 13.33 & 24.02 & 33.24\\
 & GMRF of \citet{alexopoulos2019bayesian}, by sex & 2.57 & 6.97 & 13.29 & 23.52 & 34.34\\
 & Single-sex GMRF with age profile & 1.24 & 3.61 & 9.53 & 20.31 & 31.48\\
 & Lee-Carter, by sex & 1.81 & 4.72 & 13.17 & 30.04 & 49.94\\
 & Li-Lee & 1.92 & 5.51 & 13.53 & 22.62 & 26.30\\
 & Product-ratio & 2.86 & 9.30 & 21.88 & 39.56 & 52.74\\
 & Double-gap model, all years to $T_0$ & 1.28 & 2.84 & 6.39 & 9.00 & 9.80\\
 & Double-gap model, training window & 1.28 & 3.53 & 10.76 & 17.60 & 18.35\\
\midrule
\multirow{9}{*}{$e_{65}$: coverage, $95\%$} & Two-sex GMRF (this paper) & 0.86 & 0.73 & 0.62 & 0.50 & 0.39\\
 & Two-sex GMRF, 2019-type level, common drift & 0.54 & 0.47 & 0.38 & 0.30 & 0.35\\
 & GMRF of \citet{alexopoulos2019bayesian}, by sex & 0.51 & 0.43 & 0.38 & 0.31 & 0.28\\
 & Single-sex GMRF with age profile & 0.85 & 0.72 & 0.64 & 0.43 & 0.27\\
 & Lee-Carter, by sex & 0.73 & 0.66 & 0.48 & 0.29 & 0.20\\
 & Li-Lee & 0.76 & 0.74 & 0.63 & 0.51 & 0.51\\
 & Product-ratio & 0.64 & 0.52 & 0.38 & 0.26 & 0.17\\
 & Double-gap model, all years to $T_0$ & 0.94 & 0.89 & 0.78 & 0.72 & 0.69\\
 & Double-gap model, training window & 0.90 & 0.79 & 0.69 & 0.63 & 0.65\\
\bottomrule
\end{tabular}
}
\end{table}

\begin{table}[ht]
\caption{\label{tab:s-dm20}Diebold-Mariano statistics, with the correction of \citet{harvey1997testing}, for the difference between the mean CRPS of the two-sex GMRF model and that of each competing model, by sex and horizon, for training windows of $W=20$ years, pooled over the five populations. Negative values favour the two-sex model; $^{**}$ and $^{*}$ denote $p<0.01$ and $p<0.05$. The statistic is not computed at $h=20$.}
\centering
\small
\textit{Women}\\[2pt]
\resizebox{\textwidth}{!}{\begin{tabular}{lccccc}
\toprule
Competing model & $h=1$ & $h=5$ & $h=10$ & $h=15$ & $h=20$\\
\midrule
Two-sex GMRF, 2019-type level, common drift & -1.48 & -0.22 & 0.46 & 0.83 & --\\
GMRF of \citet{alexopoulos2019bayesian}, by sex & -1.87 & 0.31 & 0.88 & 1.30 & --\\
Single-sex GMRF with age profile & -2.75$^{**}$ & -3.30$^{**}$ & -3.64$^{**}$ & -0.99 & --\\
Lee-Carter, by sex & -10.23$^{**}$ & -3.19$^{**}$ & -4.95$^{**}$ & -2.44$^{*}$ & --\\
Li-Lee & -7.15$^{**}$ & -0.04 & 1.04 & 0.28 & --\\
Product-ratio & -3.35$^{**}$ & -2.73$^{*}$ & -3.88$^{**}$ & -5.22$^{**}$ & --\\
\bottomrule
\end{tabular}
}\\[8pt]
\textit{Men}\\[2pt]
\resizebox{\textwidth}{!}{\begin{tabular}{lccccc}
\toprule
Competing model & $h=1$ & $h=5$ & $h=10$ & $h=15$ & $h=20$\\
\midrule
Two-sex GMRF, 2019-type level, common drift & 0.38 & 2.30$^{*}$ & 3.89$^{**}$ & 6.47$^{**}$ & --\\
GMRF of \citet{alexopoulos2019bayesian}, by sex & -1.34 & 1.52 & 2.82$^{**}$ & 3.68$^{**}$ & --\\
Single-sex GMRF with age profile & 0.60 & 0.55 & -0.20 & -0.37 & --\\
Lee-Carter, by sex & -9.82$^{**}$ & -2.80$^{**}$ & -2.98$^{**}$ & -1.18 & --\\
Li-Lee & -9.31$^{**}$ & -3.45$^{**}$ & -2.43$^{*}$ & -0.21 & --\\
Product-ratio & -7.03$^{**}$ & -3.02$^{**}$ & -2.97$^{**}$ & -1.25 & --\\
\bottomrule
\end{tabular}
}
\end{table}

\begin{table}[ht]
\caption{\label{tab:s-dm10}Diebold-Mariano statistics for the CRPS, as in Table \ref{tab:s-dm20}, for training windows of $W=10$ years.}
\centering
\small
\textit{Women}\\[2pt]
\resizebox{\textwidth}{!}{\begin{tabular}{lccccc}
\toprule
Competing model & $h=1$ & $h=5$ & $h=10$ & $h=15$ & $h=20$\\
\midrule
Two-sex GMRF, 2019-type level, common drift & -2.60$^{*}$ & -0.79 & -0.33 & 0.57 & --\\
GMRF of \citet{alexopoulos2019bayesian}, by sex & -3.28$^{**}$ & 0.34 & 0.05 & 0.64 & --\\
Single-sex GMRF with age profile & -1.08 & -0.57 & -1.97 & -1.50 & --\\
Lee-Carter, by sex & -7.40$^{**}$ & -4.39$^{**}$ & -2.92$^{**}$ & -4.95$^{**}$ & --\\
Li-Lee & -3.92$^{**}$ & -0.76 & 0.88 & 1.61 & --\\
Product-ratio & -2.27$^{*}$ & -2.73$^{*}$ & -6.91$^{**}$ & -1.48 & --\\
\bottomrule
\end{tabular}
}\\[8pt]
\textit{Men}\\[2pt]
\resizebox{\textwidth}{!}{\begin{tabular}{lccccc}
\toprule
Competing model & $h=1$ & $h=5$ & $h=10$ & $h=15$ & $h=20$\\
\midrule
Two-sex GMRF, 2019-type level, common drift & -1.87 & 0.49 & 0.61 & 1.45 & --\\
GMRF of \citet{alexopoulos2019bayesian}, by sex & -3.52$^{**}$ & -0.87 & 0.17 & 1.10 & --\\
Single-sex GMRF with age profile & -1.52 & -0.16 & -0.49 & -0.18 & --\\
Lee-Carter, by sex & -7.43$^{**}$ & -6.75$^{**}$ & -4.45$^{**}$ & -1.47 & --\\
Li-Lee & -7.21$^{**}$ & -3.02$^{**}$ & -3.85$^{**}$ & -1.62 & --\\
Product-ratio & -6.25$^{**}$ & -3.62$^{**}$ & -5.16$^{**}$ & -7.10$^{**}$ & --\\
\bottomrule
\end{tabular}
}
\end{table}

\begin{table}[ht]
\caption{\label{tab:s-variants}Mean CRPS of variants of the two-sex model relative to that of the full model (age profile, age-specific drift, damped gap), by training window, sex and horizon, pooled over the five populations. Values above one favour the full model. The variant without the age profile and with a common drift is the two-sex model with the 2019-type level, and the clocks for the level and the gap are the variants of Section \ref{sec:s-clock}.}
\centering
\resizebox{\textwidth}{!}{\begin{tabular}{llcccccccccc}
\toprule
 & & \multicolumn{5}{c}{Females} & \multicolumn{5}{c}{Males}\\
\cmidrule(lr){3-7}\cmidrule(lr){8-12}
$W$ & Variant & $h=1$ & $h=5$ & $h=10$ & $h=15$ & $h=20$ & $h=1$ & $h=5$ & $h=10$ & $h=15$ & $h=20$\\
\midrule
10 & No age profile, common drift & 1.04 & 1.03 & 1.03 & 0.91 & 0.80 & 1.02 & 0.98 & 0.94 & 0.86 & 0.81\\
 & Age profile, common drift & 1.08 & 1.28 & 1.25 & 1.02 & 0.82 & 1.06 & 1.15 & 1.02 & 0.83 & 0.73\\
 & Clock for the level & 1.00 & 1.00 & 1.04 & 1.04 & 1.05 & 1.00 & 1.02 & 1.06 & 1.07 & 1.07\\
 & Clock for the gap & 1.00 & 1.00 & 1.00 & 1.00 & 1.00 & 1.00 & 1.01 & 1.01 & 1.01 & 1.00\\
 & Age profile, constant gap & 1.00 & 0.99 & 0.94 & 0.92 & 0.95 & 1.01 & 1.07 & 1.09 & 1.06 & 1.02\\
 & No age profile, age-specific drift, constant gap & 1.04 & 1.00 & 0.95 & 0.95 & 0.98 & 1.05 & 1.09 & 1.12 & 1.10 & 1.07\\
\midrule
20 & No age profile, common drift & 1.02 & 1.01 & 0.95 & 0.85 & 0.87 & 1.00 & 0.89 & 0.79 & 0.74 & 0.72\\
 & Age profile, common drift & 1.10 & 1.40 & 1.30 & 1.06 & 1.00 & 1.06 & 1.09 & 0.89 & 0.74 & 0.71\\
 & Clock for the level & 1.01 & 1.03 & 1.05 & 1.07 & 1.10 & 1.01 & 1.03 & 1.04 & 1.07 & 1.05\\
 & Clock for the gap & 1.00 & 0.99 & 0.99 & 0.98 & 0.98 & 1.00 & 1.00 & 1.00 & 1.00 & 1.01\\
 & Age profile, constant gap & 1.00 & 1.00 & 1.00 & 1.03 & 1.09 & 1.00 & 1.02 & 0.98 & 0.94 & 0.90\\
 & No age profile, age-specific drift, constant gap & 1.03 & 0.99 & 0.99 & 1.02 & 1.09 & 1.02 & 1.00 & 0.97 & 0.93 & 0.90\\
\bottomrule
\end{tabular}
}
\end{table}

\subsection*{Out-of-sample annuity factors, unisex factor and transfer}
\label{sec:s-joint}
The period annuity factor at age $65$ ranks the models as $e_{65}$ does. With $W=20$ its $95\%$ intervals at $h=1$, $10$ and $20$ contain the observed value in $0.84$, $0.74$ and $0.67$ of the cases for women and $0.86$, $0.55$ and $0.24$ for men under the two-sex model, in $0.87$, $0.78$ and $0.67$ and $0.79$, $0.54$ and $0.28$ under the Li-Lee model, and in $0.83$, $0.63$ and $0.68$ and $0.87$, $0.54$ and $0.23$ under the single-sex version of our level, the three models whose innovations are positively correlated across ages. The Li-Lee model has lower interval scores than ours for women up to $h=10$, and ours are lower for men at most horizons; the only significant differences are for men at $h=1$ against the uncorrected Li-Lee model, in our favour, and for women at $h=5$ with $W=20$ against the corrected one, in its favour. Against the two-sex model with the 2019-type level our interval scores are lower by $27\%$ to $54\%$ up to $h=15$, significantly at every horizon with $W=10$ and up to $h=5$ with $W=20$. The product-ratio method, with or without the jump-off correction, the two models with the 2019-type level and the LC model for men are clearly worse, and no model covers the annuity factor of men at $h=20$ in more than $0.31$ of the cases.

Table \ref{tab:s-joint20} gives the results for the unisex factor and the transfer with $W=20$, and Table \ref{tab:s-gap20} those for the gap; they are summarized in Section \ref{sec:oos} of the main paper, whose Table \ref{tab:joint} gives the interval scores of the gap and the transfer for both windows. With $W=10$ the pattern is the same, and our model covers better at long horizons: at $h=20$ its intervals contain the observed gap, unisex factor and transfer in $0.47$, $0.52$ and $0.39$ of the cases, against $0.15$, $0.35$ and $0.12$ with $W=20$, while those of the Li-Lee and product-ratio models, with or without the correction, contain the gap and the transfer in at most $0.13$ of the cases. With $W=10$ our interval scores for the gap and the transfer are lower than those of the uncorrected Li-Lee and product-ratio models by $65\%$ to $86\%$ up to $h=10$, all significantly, and those for the gap and the transfer at $h=1$ and for the gap at $h=5$ are significantly lower than those of the LC model.

With $W=20$ the mean errors of the median forecasts of the gap at $h=1$, $10$ and $20$ are $0.06$, $0.54$ and $1.26$ years for our model, $0.17$, $0.52$ and $0.95$ for the Li-Lee model, $0.05$, $0.43$ and $0.90$ for its corrected version, $0.19$, $0.52$ and $0.87$ for the product-ratio method, $0.13$, $0.45$ and $0.82$ for its corrected version and $0.07$, $0.59$ and $1.70$ for the LC model, and every model over-predicted the transfer, by at most $0.4$ percentage points at $h=1$ and by $2.2$ to $3.0$ at $h=20$. The jump-off correction thus removes most of the error of the Li-Lee model at $h=1$, but only part of that of the product-ratio method. The independent LC model covers the gap and the transfer best at long horizons because its intervals are wide; as for the double-gap model, this reflects their width rather than more accurate forecasts, and its interval scores at $h=1$ are higher than ours.

\begin{table}[!htbp]
\caption{\label{tab:s-joint20}Out-of-sample performance for the unisex annuity factor $\ddot a^U_{65}(0.4)$ and the relative transfer implied by unisex pricing (interval score in percentage points), from the joint samples of the two sexes: mean interval score and, in parentheses, empirical coverage of the $95\%$ prediction intervals, by horizon $h$, training windows of $W=20$ years, pooled over the five populations with equal weights. $^{**}$ and $^{*}$ mark interval scores that differ from those of the two-sex model (first row) with $p<0.01$ and $p<0.05$ in the Diebold-Mariano test with the correction of \citet{harvey1997testing}, which is not computed at $h=20$. The samples of the two sexes of the LC model are paired independently.}
\centering
\resizebox{\textwidth}{!}{\begin{tabular}{llccccc}
\toprule
Quantity & Model & $h=1$ & $h=5$ & $h=10$ & $h=15$ & $h=20$\\
\midrule
\multirow{9}{*}{Unisex factor} & Two-sex GMRF (this paper) & 0.55 (0.86) & 1.99 (0.72) & 4.90 (0.63) & 9.12 (0.47) & 11.85 (0.35)\\
 & Two-sex GMRF, clock for the level & 0.57 (0.86) & 1.94 (0.76) & 4.85 (0.66) & 8.48 (0.52) & 10.28 (0.51)\\
 & Two-sex GMRF, clock for the gap & 0.57 (0.88) & 2.03 (0.72) & 4.93 (0.65) & 9.13 (0.48) & 12.06 (0.33)\\
 & Two-sex GMRF, 2019-type level, common drift & 1.13$^{**}$ (0.53) & 3.55$^{**}$ (0.37) & 7.45$^{*}$ (0.28) & 13.06 (0.19) & 17.88 (0.13)\\
 & Li-Lee & 0.58 (0.85) & 2.14 (0.75) & 5.57 (0.66) & 10.42 (0.49) & 14.09 (0.40)\\
 & Li-Lee, jump-off & 0.49 (0.89) & 1.82 (0.79) & 5.23 (0.64) & 10.10 (0.49) & 13.88 (0.44)\\
 & Product-ratio & 1.06$^{**}$ (0.69) & 4.20$^{**}$ (0.51) & 10.49$^{**}$ (0.38) & 19.16$^{**}$ (0.20) & 26.31 (0.09)\\
 & Product-ratio, jump-off & 0.86$^{**}$ (0.74) & 3.85$^{*}$ (0.55) & 10.04$^{**}$ (0.38) & 18.68$^{**}$ (0.22) & 25.88 (0.09)\\
 & Lee-Carter, by sex & 0.91$^{**}$ (0.72) & 2.65 (0.61) & 6.56$^{*}$ (0.54) & 13.34 (0.31) & 20.94 (0.17)\\
\midrule
\multirow{9}{*}{Transfer (\%)} & Two-sex GMRF (this paper) & 1.40 (0.77) & 8.13 (0.49) & 23.07 (0.30) & 42.41 (0.22) & 60.76 (0.12)\\
 & Two-sex GMRF, clock for the level & 1.35 (0.81) & 7.90 (0.49) & 22.15 (0.33) & 40.77 (0.20) & 53.96 (0.16)\\
 & Two-sex GMRF, clock for the gap & 1.34 (0.79) & 7.71 (0.50) & 21.95 (0.33) & 40.19 (0.25) & 57.54 (0.17)\\
 & Two-sex GMRF, 2019-type level, common drift & 1.49 (0.77) & 8.54 (0.46) & 23.73 (0.25) & 43.62 (0.15) & 62.24 (0.09)\\
 & Li-Lee & 5.56$^{**}$ (0.50) & 14.55$^{*}$ (0.42) & 29.78 (0.33) & 46.82 (0.23) & 60.54 (0.19)\\
 & Li-Lee, jump-off & 1.50 (0.84) & 7.61 (0.59) & 21.78 (0.38) & 38.48 (0.27) & 53.07 (0.17)\\
 & Product-ratio & 5.84$^{**}$ (0.45) & 17.65$^{**}$ (0.30) & 35.90 (0.25) & 55.65 (0.15) & 71.38 (0.08)\\
 & Product-ratio, jump-off & 3.56$^{**}$ (0.61) & 14.05$^{*}$ (0.37) & 31.59 (0.26) & 51.34 (0.17) & 67.72 (0.08)\\
 & Lee-Carter, by sex & 1.64 (0.97) & 4.09$^{*}$ (0.89) & 11.07$^{*}$ (0.78) & 23.54 (0.69) & 43.93 (0.53)\\
\bottomrule
\end{tabular}
}
\end{table}

\subsection*{Forecast evaluation of the sex gap in life expectancy}
Table \ref{tab:s-gap20} gives the interval score and the coverage of the $95\%$ prediction intervals of the gap $e^F_{65}-e^M_{65}$ for $W=20$, computed as described in Section \ref{sec:s-eval}, with the significance of the Diebold-Mariano tests against the two-sex model, and Table \ref{tab:s-gap-err} the mean errors of the median forecasts for both windows. All the models over-predicted the gap at every horizon. The observed gap, computed from the ages $65$--$89$, widened in all five populations from 1950 to a maximum in 1981--1987, or in 2004 for Italy, and then narrowed: from 1986 to 2019 it fell from $4.2$ to $3.1$ years in England and Wales, from $5.0$ to $3.1$ in the Netherlands, from $4.4$ to $3.0$ in New Zealand and from $4.2$ to $3.4$ in Denmark, and it rose from $4.0$ to $4.1$ in Italy. The training windows of $W=20$ years that end in the late 1980s and early 1990s contain part of the widening, which explains why the two-sex model over-predicts the gap more, and covers it less often, with $W=20$ than with $W=10$. Coverage is lowest for the Netherlands, where it is zero at $h=20$ in both windows and from $h=10$ with $W=20$.

With $W=10$ and $h\leq5$ the two-sex model has a lower interval score for the gap than the two-sex model with the 2019-type level, the double-gap model, the LC model and the single-sex GMRF with the age profile, and about the same as the model of \citet{alexopoulos2019bayesian} by sex, which with $W=20$ is better at $h=5$ and $10$. From $h=10$ onwards the double-gap model and the independent models mostly have lower interval scores, significantly at $h=10$ with $W=20$, while against the two-sex model with the 2019-type level our model is better at every horizon. The mean $95\%$ intervals of the gap at $h=20$ are $2.15$ years wide for the two-sex model with $W=10$ and $1.81$ with $W=20$, against $4.47$ for the double-gap model fitted to all years and $2.86$ and $3.97$ for the double-gap model fitted to the windows; the double-gap intervals have almost the same width in every population.

The value of $\phi$ is chosen in real time on the log score of the deaths, not on the gap. With $\phi=1$ at every origin, the interval score of the gap at $h=20$ is $11.6$ and the coverage $0.61$ for $W=10$, against $12.9$ and $0.47$ with the real-time choice, but $35.2$ and $0.15$ for $W=20$, against $22.4$ and $0.15$; with $\phi$ drawn from its prior they are $11.1$ and $0.45$ for $W=10$ and $25.8$ and $0.21$ for $W=20$. No choice of $\phi$ therefore removes the under-coverage, which suggests that it comes from the trend of the gap estimated from the training window rather than from its damping. The two-sex model with the sexes paired independently has coverage close to one and low interval scores at long horizons. This is not evidence for independence: treating the sexes as independent widens the interval of the gap, which absorbs the common bias, at the cost of a much higher interval score at $h\leq5$ with $W=10$. The tables are produced by the scripts \texttt{scripts/gap\_summary.R} and \texttt{tables/make\_gap\_tables.R}.

\begin{table}[!htbp]
\caption{\label{tab:s-gap20}Out-of-sample performance for the sex gap in life expectancy at age $65$, $e^F_{65}-e^M_{65}$ (years): mean interval score and, in parentheses, empirical coverage of the $95\%$ prediction intervals, by horizon $h$, training windows of $W=20$ years, pooled over the five populations with equal weights; significance as in Table \ref{tab:s-joint20}. For the models marked ``approx.'' the interval of the gap is approximated from the marginal intervals of the two sexes as if they were independent, while the samples of the two sexes of the LC model are paired independently. The double-gap model fitted to all years does not depend on $W$.}
\centering
\resizebox{\textwidth}{!}{\begin{tabular}{lccccc}
\toprule
Model & $h=1$ & $h=5$ & $h=10$ & $h=15$ & $h=20$\\
\midrule
Two-sex GMRF (this paper) & 0.89 (0.80) & 2.88 (0.61) & 7.95 (0.43) & 14.34 (0.26) & 22.38 (0.15)\\
Two-sex GMRF, clock for the level & 0.91 (0.78) & 2.86 (0.59) & 7.78 (0.42) & 13.94 (0.28) & 21.39 (0.19)\\
Two-sex GMRF, clock for the gap & 0.87 (0.81) & 2.67 (0.61) & 7.80 (0.46) & 13.19 (0.35) & 20.29 (0.23)\\
Two-sex GMRF, 2019-type level, common drift & 1.00 (0.75) & 3.97$^{**}$ (0.53) & 10.12$^{**}$ (0.42) & 17.78 (0.20) & 27.71 (0.12)\\
Li-Lee & 3.28$^{**}$ (0.54) & 6.85$^{*}$ (0.43) & 12.52 (0.27) & 18.56 (0.22) & 23.93 (0.19)\\
Li-Lee, jump-off & 1.30$^{**}$ (0.76) & 3.50 (0.62) & 8.52 (0.42) & 14.41 (0.33) & 20.17 (0.23)\\
Product-ratio & 2.52$^{**}$ (0.57) & 6.92$^{**}$ (0.39) & 12.94 (0.29) & 19.24 (0.21) & 23.94 (0.24)\\
Product-ratio, jump-off & 1.82$^{**}$ (0.69) & 5.50$^{*}$ (0.46) & 11.02 (0.34) & 16.89 (0.24) & 22.07 (0.25)\\
Lee-Carter, by sex & 1.02 (0.99) & 2.22 (0.95) & 4.34$^{*}$ (0.86) & 8.95 (0.80) & 16.45 (0.72)\\
GMRF of \citet{alexopoulos2019bayesian}, by sex (approx.) & 0.75 (0.86) & 1.85$^{**}$ (0.77) & 5.39$^{**}$ (0.66) & 9.97 (0.49) & 17.27 (0.29)\\
Single-sex GMRF with age profile (approx.) & 1.06 (1.00) & 2.31 (0.98) & 4.81$^{*}$ (0.92) & 8.19 (0.89) & 12.99 (0.79)\\
Two-sex GMRF, sexes paired independently (approx.) & 1.04 (1.00) & 2.21 (1.00) & 3.28 (1.00) & 4.32 (0.99) & 5.45 (0.99)\\
Double-gap model, all years to $T_0$ & 1.00 (0.99) & 2.15 (1.00) & 3.06$^{*}$ (1.00) & 3.83 (1.00) & 4.47 (1.00)\\
Double-gap model, training window & 0.95 (0.98) & 1.92 (1.00) & 2.70$^{*}$ (0.99) & 3.34 (0.99) & 4.16 (0.96)\\
\bottomrule
\end{tabular}
}
\end{table}

\begin{table}[!htbp]
\caption{\label{tab:s-gap-err}Mean error of the predictive median of the sex gap in $e_{65}$ (forecast minus observed, years), by training window and horizon, pooled over the five populations. Positive values mean that the gap was over-predicted.}
\centering
\resizebox{\textwidth}{!}{\begin{tabular}{lcccccccccc}
\toprule
 & \multicolumn{5}{c}{$W=10$} & \multicolumn{5}{c}{$W=20$}\\
\cmidrule(lr){2-6}\cmidrule(lr){7-11}
Model & $h=1$ & $h=5$ & $h=10$ & $h=15$ & $h=20$ & $h=1$ & $h=5$ & $h=10$ & $h=15$ & $h=20$\\
\midrule
Two-sex GMRF (this paper) & 0.02 & 0.12 & 0.28 & 0.52 & 0.86 & 0.06 & 0.26 & 0.54 & 0.88 & 1.26\\
Two-sex GMRF, 2019-type level, common drift & 0.04 & 0.22 & 0.51 & 0.87 & 1.24 & 0.07 & 0.35 & 0.72 & 1.11 & 1.55\\
Double-gap model, all years to $T_0$ & 0.09 & 0.33 & 0.59 & 0.79 & 0.94 & 0.09 & 0.33 & 0.59 & 0.79 & 0.94\\
Double-gap model, training window & 0.04 & 0.21 & 0.41 & 0.61 & 0.78 & 0.07 & 0.28 & 0.53 & 0.74 & 0.89\\
Single-sex GMRF with age profile (approx.) & 0.01 & 0.08 & 0.23 & 0.53 & 0.94 & 0.05 & 0.25 & 0.60 & 1.09 & 1.72\\
GMRF of \citet{alexopoulos2019bayesian}, by sex (approx.) & 0.03 & 0.15 & 0.34 & 0.58 & 0.95 & 0.05 & 0.24 & 0.54 & 0.95 & 1.47\\
Lee-Carter, by sex (approx.) & 0.02 & 0.09 & 0.26 & 0.55 & 0.98 & 0.07 & 0.24 & 0.59 & 1.07 & 1.70\\
\bottomrule
\end{tabular}
}
\end{table}

\clearpage

\end{document}